\documentclass[11pt]{article}
\usepackage[margin=2.5cm]{geometry}
\usepackage[T1]{fontenc}
\usepackage{amsmath,amssymb,bm}
\usepackage{graphicx}
\usepackage{booktabs}
\usepackage{xcolor}
\usepackage{lineno}
\usepackage{setspace}
\usepackage[hidelinks]{hyperref}
\hypersetup{pdftitle={Bridging classically selected and quantum-sampled configuration interaction through spin projection and orbital optimization},pdfauthor={Nikhil Kodali, Soham Bhandary, Debasmita Bhoumik, Dhinakaran Vinayagamurthy, Phani Motamarri}}

\newcommand{\mEh}{\,m$E_\mathrm{h}$}
\newcommand{\Eh}{\,$E_\mathrm{h}$}
\newcommand{\FeS}[2]{[#1Fe-#2S]}
\newcommand{\Su}{\mathcal S_\uparrow}
\newcommand{\Sd}{\mathcal S_\downarrow}
\newcommand{\EP}{E_\mathrm{P}}
\newcommand{\EtwoP}{E^{(2)}_\mathrm{P}}

\title{Bridging classically selected and quantum-sampled configuration interaction through spin projection and orbital optimization}
\author{Nikhil Kodali$^{1,*}$, Soham Bhandary$^{2,1}$, Debasmita Bhoumik$^{3}$,\\ 
Dhinakaran Vinayagamurthy$^{3}$, Phani Motamarri$^{1,*}$\\[2mm]
\small $^1$Department of Computational and Data Sciences, Indian Institute of Science, Bengaluru 560012, India\\
\small $^2$TCS Research, Tata Consultancy Services, India\\
\small $^3$IBM Research\\
\small $^*$Corresponding authors: nikhilkodali@iisc.ac.in, phanim@iisc.ac.in
}
\date{}



\begin{document}
\maketitle

\begin{abstract}
Selected configuration interaction (SCI) approximates molecular electronic wavefunctions in a subset of Slater determinants, chosen classically or drawn from quantum measurements. A central challenge in SCI is achieving high accuracy within computationally tractable determinant spaces. While considerable effort has focused on improving determinant selection, a complementary approach is to improve the accuracy achievable with a given number of determinants. To this end, we introduce PrOSCI, a spin-projected, orbital-optimized SCI method that selects the important determinants from given occupation strings, alternates selection with orbital updates, adds a closed-form second-order correction to the spin-projected energy and extrapolates that energy to zero correction. Across seven representative molecular Hamiltonians, orbital optimization gives up to 4.2$\times$ lower errors in the variational energy. For iron--sulfur clusters, spin projection with the proposed correction gives up to 19$\times$ lower errors than those of the Epstein--Nesbet-corrected variational energy. Extrapolations reproduce exact [2Fe-2S] and N$_2$ energies within 0.06 millihartree. Combined with PrOSCI, heat-bath CI and TrimCI reach up to 11$\times$ and 64$\times$ lower errors in the second-order-corrected energy than in stand-alone runs. For [4Fe-4S] with $3\times10^6$ determinants, the extrapolated energy of PrOSCI lies 3.1 millihartree above the near-exact density matrix renormalization group estimate. Its second-order-corrected energy has a 1.4$\times$ lower error than that of stand-alone TrimCI from localized orbitals with the same number of determinants and 2.8$\times$ lower than that of stand-alone heat-bath CI with $9.7\times10^6$ determinants. With strings sampled from local unitary cluster Jastrow circuits on an IBM Nighthawk quantum processor, PrOSCI matches these accuracies within 0.1 millihartree.
\end{abstract}

\section*{Introduction}

Accurate electronic energies of transition-metal clusters, molecules with stretched bonds and extended $\pi$ systems are hard to compute because their ground states spread over many Slater determinants and single-reference methods fail. For such problems, near-exact energies in active spaces of a few dozen orbitals are commonly obtained with the density matrix renormalization group (DMRG)\cite{Sharma2014,OlivaresAmaya2015,Zhai2026}, full configuration interaction quantum Monte Carlo (FCIQMC)\cite{Booth2009,Cleland2012} or selected configuration interaction (SCI)\cite{Eriksen2020}. SCI approximates the ground state in a subspace of $D$ determinants chosen by an importance criterion. Unlike DMRG, it does not depend on a one-dimensional ordering of the orbitals\cite{OlivaresAmaya2015}, and unlike FCIQMC, its variational energy is an upper bound without statistical error\cite{Tubman2016}. Its wavefunction is an explicit list of determinants and coefficients, from which reduced density matrices and orbital gradients follow directly, so SCI also serves as the solver in orbital-optimized calculations with large active spaces\cite{Smith2017,Levine2020}. The price is that the number of determinants SCI needs for a given accuracy grows rapidly with the number of orbitals and the strength of correlation, so the accuracy obtained from a given $D$ decides how far the method reaches. We focus on SCI and on its quantum-computing counterpart, sample-based quantum diagonalization (SQD)\cite{Kanno2026,RobledoMoreno2025,Yu2025SKQD,Piccinelli2025}, which diagonalizes the Hamiltonian in the same kind of subspace on a classical computer but builds the subspace from bitstrings measured on a quantum processor. Improvements in how such a subspace is processed therefore apply equally to measured subspaces, and SCI with the same number of determinants is the benchmark against which these subspaces are compared\cite{Reinholdt2025,Zhang2026TrimCI,Weaving2025}. In both approaches, however, the determinants alone do not set the accuracy, and assessing their role requires holding the rest of the calculation fixed.

To see what else enters the calculation, consider classical SCI first. SCI codes differ in how they select the $D$ determinants. CIPSI (configuration interaction with perturbative selection, made iteratively) ranks candidates by their second-order energy contributions\cite{Huron1973}, whereas heat-bath configuration interaction (heat-bath CI), implemented in the Dice code, screens products of Hamiltonian matrix elements and coefficients\cite{Holmes2016,Sharma2017,Li2018Dice}. Adaptive schemes, among them TrimCI, also remove the least important determinants as the space grows\cite{Tubman2016,Schriber2016,Zhang2020iCIPT2,Zhang2026TrimCI}. Because $D$ is far smaller than the dimension of the full CI space, SCI then supplements the variational energy in the selected space with a second-order perturbative (PT2) correction. It also repeats the calculation with increasing $D$ and extrapolates the energy, as a function of the PT2 correction, to zero correction\cite{Holmes2017,Burton2024}. Beyond the selection criterion and $D$, the accuracy depends on three further choices: the orbitals, the treatment of spin and the correction against which the energy is extrapolated. Some SCI implementations optimize the orbitals between selection steps\cite{Smith2017,Levine2020,Yao2021,Damour2021}, and spin purity can be imposed through spin-adapted bases or spin-complete determinant sets\cite{Garniron2019,Zhang2020iCIPT2,Chilkuri2021}. On iron--sulfur cubanes, spin state and orbitals alone change SCI energies by many millihartree\cite{MejutoZaera2022}.

The treatment of spin is particularly demanding when calculations use broken-symmetry determinants, which can represent opposing local magnetic moments on the metal ions of antiferromagnetically coupled clusters but mix components of different total spin. Iron--sulfur clusters, which carry electrons in respiration and photosynthesis and form the cofactors of nitrogenase, are the leading example. The spins of their iron ions couple through the sulfide bridges into many nearly degenerate states that single-reference methods cannot order reliably\cite{Sharma2014,Li2019,LiManni2021,Kjonstad2026}. A selected state built from such determinants mixes these spin states. Projecting it onto the target total spin with L\"owdin's projector\cite{Lowdin1955} isolates the component of interest, whose energy is the spin-projected energy. The usual Epstein--Nesbet PT2 correction, however, estimates the energy missing from the unprojected state, not from its spin-projected component, so it can neither correct the spin-projected energy nor serve as the variable of its extrapolation. Spin-projected perturbation theories have been formulated for single-determinant and matrix-product-state references: projected M{\o}ller--Plesset theory\cite{Schlegel1986,KnowlesHandy1988}, second-order perturbation theory on projected Hartree--Fock\cite{JimenezHoyos2012,Tsuchimochi2019} and the perturbation theory proposed by Li and Chan for spin-projected matrix product states\cite{LiChan2017}. To our knowledge, no second-order correction to the spin-projected energy has been formulated for selected determinant states.

\begin{figure}[p]
\centering
\includegraphics[width=\textwidth]{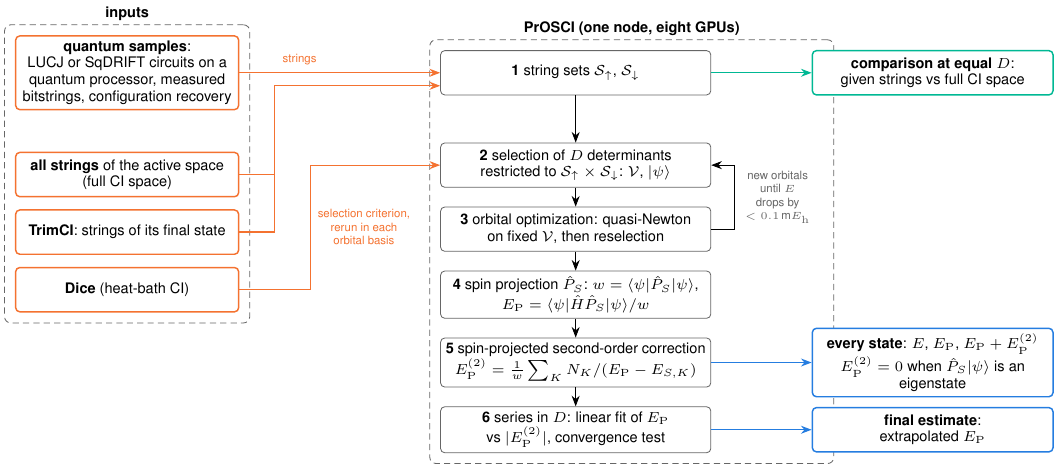}
\caption{\textbf{Steps of spin-projected, orbital-optimized selected configuration interaction (PrOSCI).} PrOSCI (central dashed box) runs on one node with eight GPUs. Its input (orange boxes, left) is a pair of string sets, the spin-up strings $\Su$ and the spin-down strings $\Sd$ (1). These are quantum samples, all strings of the active space (the full CI space) or the strings of the final state of another SCI code (in this work TrimCI). Quantum samples are the strings of bitstrings measured on local unitary cluster Jastrow (LUCJ) or SqDRIFT circuits on a quantum processor, after configuration recovery. Alternatively, another SCI code (in this work Dice, a heat-bath CI code) supplies its selection criterion, which enters at step (2) and is rerun in each orbital basis. The final state of TrimCI can also enter directly at step (4). PrOSCI selects $D$ determinants inside the product space $\Su\times\Sd$, which gives the determinant set $\mathcal{V}$ and the variational state $|\psi\rangle$ (2). One macroiteration optimizes the orbitals for the fixed set $\mathcal{V}$ with a quasi-Newton method and then reselects $D$ determinants in the new orbitals (3). Macroiterations repeat until one lowers the variational energy by less than 0.1\mEh{}. The spin projector $\hat{P}_S$ projects $|\psi\rangle$ onto total spin $S$, giving the weight $w$ and the spin-projected energy $\EP$ (4). PrOSCI then evaluates the spin-projected second-order correction $\EtwoP$ of Eq.~(\ref{eq:e2p}) (5). This correction vanishes when $\hat{P}_S|\psi\rangle$ is an eigenstate of $\hat{H}$. For every state, PrOSCI reports the variational energy $E$, the spin-projected energy $\EP$ and the corrected energy $\EP+\EtwoP$ (upper blue box). A series of states with increasing $D$ gives the final estimate (lower blue box) once the series passes the convergence test (6). This estimate is the spin-projected energy extrapolated to $\EtwoP=0$ by a linear fit of $\EP$ against $|\EtwoP|$. The teal box branches from the string sets (1): running PrOSCI at the same $D$ on the given string sets and in the full CI space gives the comparison at equal $D$.}
\label{fig:workflow}
\end{figure}

Here we formulate such a correction and build a selected configuration interaction method around it, spin-projected, orbital-optimized selected configuration interaction (PrOSCI). PrOSCI alternates selection with orbital optimization, projects the selected state onto the target total spin, adds the correction to the spin-projected energy and can be restricted to any given sets of spin-up and spin-down occupation strings (Fig.~\ref{fig:workflow}). Our first contribution is this correction. The usual Epstein--Nesbet correction sums second-order energy contributions over determinants outside the selected space. This suffices for the selected state, which is an eigenvector of the Hamiltonian in that space and can therefore be improved only by determinants outside it. Spin projection, however, mixes determinants that share their orbital occupations (a spatial configuration). It thereby adds determinants that were not selected to configurations that the selected state already occupies, with amplitudes set by the projection rather than by diagonalization. The spin-projected state can therefore also be improved within these configurations, and our correction sums second-order contributions over all spatial configurations, including them, as in perturbative DMRG\cite{Guo2018} and second-order projected Hartree--Fock\cite{Tsuchimochi2019}. Its energy denominators are averaged over each spatial configuration\cite{Davidson1979}. When its energy denominators are negative, the correction vanishes if and only if the spin-projected state is an exact eigenstate. As is standard in SCI, we therefore compute the spin-projected energy and the correction for selected states of increasing $D$ and extrapolate the energy to zero correction. Because the correction is closed-form and requires no solution of linear equations, it can be evaluated for selected states of up to about $10^8$ determinants.

The string sets to which PrOSCI can be restricted arise naturally in quantum-selected CI and SQD, where the occupation strings come from measurements on a quantum processor\cite{Kanno2026,RobledoMoreno2025}. Each measured bitstring encodes a pair of spin-up and spin-down occupation strings, and because hardware noise produces strings with the wrong electron number, configuration recovery corrects them before the Hamiltonian is diagonalized on a classical computer\cite{RobledoMoreno2025}. Recent work has extended this approach in two ways. Sample-based Krylov quantum diagonalization\cite{Yu2025SKQD} and its randomized form, SqDRIFT\cite{Piccinelli2025}, sample from time-evolution circuits and add convergence guarantees under assumptions on the ground state. Other variants adapt the spin treatment or select determinants within the sampled strings\cite{Barison2026,Agarwal2026}. Sample-based methods have been applied to demanding targets such as the \FeS{4}{4} cluster, with up to $3\times10^{10}$ determinants in SQD\cite{Shirakawa2027,Kumar2026} and $2.25\times10^8$ in an iterative sample-based scheme\cite{Yoo2026}. Despite this progress, how quantum-sampled determinants compare with classically selected ones remains unsettled. One study found that sampled spaces needed more determinants than classically selected ones for the same accuracy\cite{Reinholdt2025}, and another that classical SCI matched the energies of sampled spaces with far fewer determinants\cite{Zhang2026TrimCI}, whereas a third found sampled spaces comparable to spaces selected by heat-bath CI\cite{Weaving2025}. Random strings can also reproduce SQD benchmarks when $D$ is not held fixed\cite{vanRossum2026}, so comparisons are meaningful only at equal $D$.

Even at equal $D$, quantum-sampled and classically selected determinants are rarely processed in the same way. SQD studies usually diagonalize in the product space of all pairs of sampled spin-up and spin-down strings\cite{RobledoMoreno2025} and keep that space fixed when the orbitals are optimized\cite{Liepuoniute2025}. Spin is imposed through a penalty term\cite{RobledoMoreno2025} or by adding the determinants needed for spin purity\cite{Barison2026}, and the energy is extrapolated against its variance\cite{RobledoMoreno2025} or against $D$\cite{Kumar2026}. SCI studies instead select individual determinants, reselect them after each orbital update and extrapolate in the PT2 correction. The differences reported in these studies can therefore reflect how the determinants were processed, not only which were used. Our second contribution is a benchmark that extends earlier comparisons at equal size\cite{Reinholdt2025,vanRossum2026} by applying the same calculation to measured strings and to all strings of the active space. Rather than diagonalizing in this product space, PrOSCI selects $D$ determinants among its pairs. The calculations on measured strings and on all strings start from the same determinant and use identical selection, orbital optimization, spin projection and correction. We also combine PrOSCI with two SCI codes, using the heat-bath selection of Dice and the final state and strings of TrimCI, and compare the results with the stand-alone runs of these codes.

We apply PrOSCI to seven representative molecular Hamiltonians in three groups: antiferromagnetically coupled iron--sulfur clusters (\FeS{2}{2}, \FeS{4}{4}), multiple bonds (N$_2$ at equilibrium and stretched geometries, and Cr$_2$) and delocalized $\pi$ systems (coronene, heptacene). At fixed $D$ on all seven, orbital optimization lowers the error in the variational energy, the spin-projected energy has a smaller error than the variational energy, and the spin-projected energy with the correction has a smaller error still. On the five systems other than the iron--sulfur clusters, whose selected states are nearly spin-pure, the spin-projected energy with this correction agrees within 0.15\mEh{} with the variational energy plus its Epstein--Nesbet correction. When the extrapolation passes a convergence test, it reproduces the full CI energies of \FeS{2}{2} and N$_2$ within 0.022\mEh. Combined with PrOSCI, Dice and TrimCI reach lower errors in the variational energy and equal or lower errors in the corrected energy than in their stand-alone runs. For strings sampled from local unitary cluster Jastrow (LUCJ) circuits on an IBM quantum processor in at most three measurement rounds, the corrected energies of PrOSCI lie at most 0.15\mEh{} above those computed with all strings of the active space at equal $D$.

\section*{Results}

\subsection*{Spin-projected, orbital-optimized selected configuration interaction}
A Slater determinant is specified by a pair of occupation strings, one for each spin. PrOSCI takes a set $\Su$ of spin-up strings and a set $\Sd$ of spin-down strings, such as all strings of the active space, quantum samples after configuration recovery, or the strings of TrimCI's final state. The candidate determinants are all pairs of a string from $\Su$ and a string from $\Sd$, that is, the product $\Su\times\Sd$. Because the two sets are kept separate, a candidate can pair strings that never occurred together, for example a spin-up and a spin-down string from different measured bitstrings. PrOSCI selects $D$ of these determinants by their contributions to the Epstein--Nesbet correction (the criterion of CIPSI), and diagonalizing the Hamiltonian among the selected determinants gives the variational energy $E$.

PrOSCI then optimizes the orbitals for this fixed set of determinants with a quasi-Newton method. One such optimization, followed by reselection of $D$ determinants in the new orbitals, forms one macroiteration, and macroiterations are repeated until one of them lowers $E$ by less than 0.1\mEh. After the last macroiteration, PrOSCI projects the selected state onto total spin $S$, which gives the spin-projected energy, and adds to it the spin-projected second-order correction defined in the next subsection. Finally, it extrapolates the spin-projected energies of states with increasing $D$ to zero correction (Fig.~\ref{fig:workflow}). Throughout, $D$ counts the selected determinants before spin projection. The string sets restrict only the selection: the spin-projected correction and the Epstein--Nesbet correction of the variational energy both sum over the full CI space, with screening where stated (Methods).

Unless stated otherwise, $\Su$ and $\Sd$ contain all strings of the active space, so that selection can reach every determinant that shares the spatial symmetry of the starting determinant (selection in the full CI space). We compare this default calculation with variants of PrOSCI and with other SCI codes. The same calculation kept in the starting orbitals isolates the effect of orbital optimization. The other SCI codes enter the comparison in two forms, inside PrOSCI and on their own. Inside PrOSCI, TrimCI provides its final state or the strings of that state, and Dice provides its selection step, which PrOSCI reruns in every macroiteration (PrOSCI with Dice selection). A code run on its own, with its own correction (and, for Dice, its own extrapolation), is called stand-alone. Stand-alone Dice keeps the starting orbitals, whereas stand-alone TrimCI optimizes the orbitals with its own method (core-optimized orbitals\cite{ZhangOtten2026COO}). Except where stated in Methods, all calculations start from the same orbitals and are compared at equal or comparable $D$.

Throughout the paper, every error in m$E_\mathrm h$ is the signed deviation $\Delta X$ of a named energy $X$ from the most accurate available energy of its system, positive when $X$ lies above it. These energies are $E_\mathrm{FCI}$ for \FeS{2}{2} and N$_2$, the semistochastic heat-bath CI energy $E_\mathrm{SHCI}$ for Cr$_2$, $E_\mathrm{FCIQMC}$ for coronene, and $E_\mathrm{DMRG}$ for heptacene and \FeS{4}{4} (Table~\ref{tab:steps}, Methods). The \FeS{4}{4} value of $E_\mathrm{DMRG}$ is uncertain by about $\pm2$\mEh\cite{Zhai2026}. The energy $X$ is the variational energy $E$, the spin-projected energy $\EP$, a corrected energy or an extrapolated energy. The corrected energies are $E+E^{(2)}$, where $E^{(2)}$ is the Epstein--Nesbet correction, and $\EP+\EtwoP$, where $\EtwoP$ is the spin-projected correction defined in the next subsection.

\subsection*{Second-order correction for the spin-projected state}
The Epstein--Nesbet correction $E^{(2)}$ estimates the energy missing from the selected state, not from its spin projection, so it does not apply to $\EP$. We therefore construct a correction for the spin-projected state. Because $\hat S^2$ conserves the occupation of each spatial orbital, spin projection mixes only determinants of the same spatial configuration, that is, the same pattern of empty, singly and doubly occupied orbitals. The spin-projected state can therefore contain determinants that were not selected but share a spatial configuration with a selected determinant, and the correction has to include them. We call a configuration that contains a selected determinant a selected configuration.

Let $\psi$ be the normalized selected state and $\hat P_S$ the L\"owdin projector onto total spin $S$. The spin-$S$ weight of $\psi$ is $w=\langle\psi|\hat P_S|\psi\rangle$, the normalized spin-projected state is $\Phi=\hat P_S\psi/\sqrt w$, with energy $\EP=\langle\Phi|\hat H|\Phi\rangle$, and $\tilde\sigma=(\hat H-\EP)\psi$ is the shifted residual, which uses $\EP$ in place of the variational energy $E$. Let $\hat\Pi_K$ project onto the determinants of spatial configuration $K$. We define the spin-projected second-order correction, an estimate of Epstein--Nesbet type, as
\begin{equation}
\EtwoP=\frac1w\sum_K\frac{N_K}{\EP-E_{S,K}},\qquad\sigma_\mathrm P^2=\frac1w\sum_KN_K,\qquad N_K=\|\hat P_S\hat\Pi_K\tilde\sigma\|^2 ,
\label{eq:e2p}
\end{equation}
where $E_{S,K}$ is the mean diagonal energy of the spin-$S$ configuration state functions of $K$. Since $\hat P_S$ commutes with $\hat H$ and with every $\hat\Pi_K$, $N_K=w\|\hat\Pi_K(\hat H-\EP)\Phi\|^2$. Hence every $N_K$ vanishes when $\Phi$ is an eigenstate, and $\sigma_\mathrm P^2$, the same sum without energy denominators, is the energy variance of $\Phi$. The residual $(\hat H-E)\psi$ of the selected state vanishes on the selected determinants, so the Epstein--Nesbet sum can be restricted to determinants outside the selected space. The residual $(\hat H-\EP)\Phi$ of the spin-projected state need not vanish on the selected configurations, so the sum in Eq.~(\ref{eq:e2p}) runs over \emph{all} configurations.

\begin{figure}[p]
\centering
\includegraphics[width=\textwidth]{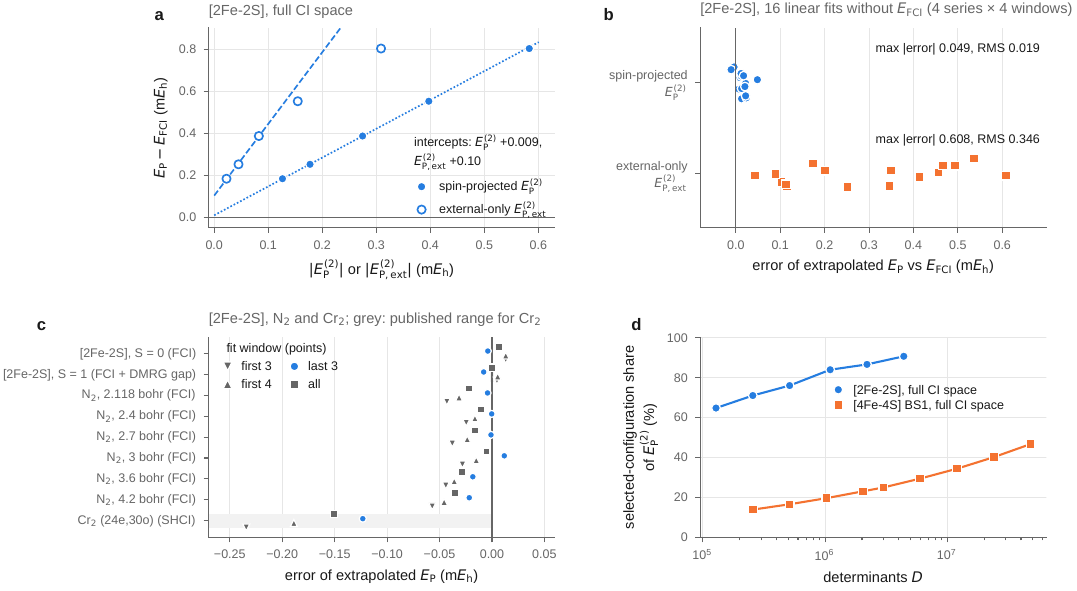}
\caption{\textbf{The spin-projected second-order correction as an extrapolation variable.} \textbf{a}, \FeS{2}{2} in the full CI space, PrOSCI with orbital optimization at $D$ only, for $D=6.4\times10^4$ to $1.1\times10^6$ with an unscreened residual ($\epsilon=0$). Filled circles show $\Delta\EP=\EP-E_\mathrm{FCI}$ versus $|\EtwoP|$. The dotted line is a linear fit to the last three states (largest $D$). Its value at $\EtwoP=0$, the extrapolated $\EP$, lies 0.009\mEh{} above $E_\mathrm{FCI}$. Open circles show the same states versus $|E^{(2)}_\mathrm{P,ext}|$, where the external-only correction $E^{(2)}_\mathrm{P,ext}$ omits the part of $\EtwoP$ from selected configurations (those that contain a selected determinant). A linear fit to the same three states (dashed line) gives an extrapolated $\EP$ 0.10\mEh{} above $E_\mathrm{FCI}$ at $E^{(2)}_\mathrm{P,ext}=0$. \textbf{b}, Errors against $E_\mathrm{FCI}$ of $\EP$ extrapolated linearly in $|\EtwoP|$ (spin-projected correction) and in $|E^{(2)}_\mathrm{P,ext}|$ (external-only correction), 16 extrapolations each. They come from four \FeS{2}{2} series, each fitted over four windows chosen without using $E_\mathrm{FCI}$: the first three, first four, last three and all states (Methods). The four series are PrOSCI with orbital optimization at $D$ only, PrOSCI with orbital optimization first at $D/4$ and then at $D$ (as in Table~\ref{tab:steps}), PrOSCI without orbital optimization, and PrOSCI with Dice selection. The numbers in the panel are the maximum absolute error and the root-mean-square (RMS) error of each set of 16. \textbf{c}, Error in $\EP$ extrapolated in $|\EtwoP|$ over the same four windows, for PrOSCI in the full CI space with orbital optimization first at $D/4$ and then at $D$, against $E_\mathrm{FCI}$ (\FeS{2}{2}), the published full CI energies (N$_2$, all six bond lengths) and $E_\mathrm{SHCI}$ (Cr$_2$). The \FeS{2}{2} triplet (row $S=1$) is compared with $E_\mathrm{FCI}$ of the singlet plus the DMRG singlet--triplet gap ($1.367\pm0.002$\mEh). Grey band: range of published estimates for Cr$_2$, from $E_\mathrm{SHCI}$ to 0.27\mEh{} below it. \textbf{d}, Share of $\EtwoP$ that the external-only correction omits, that is, the part from selected configurations, as a function of $D$, for the \FeS{2}{2} series of panel \textbf{c} and the BS1 series of \FeS{4}{4} in the full CI space.}
\label{fig:pt2}
\end{figure}

Within the selected configurations, $\tilde\sigma$ has two parts. On the selected determinants it equals $(E-\EP)\psi$, a small term. On the unselected determinants of these configurations it equals the ordinary residual $(\hat H-E)\psi$. This second part would also enter the ordinary Epstein--Nesbet correction, and it supplies most of the contribution of the selected configurations. Selected configurations carry 65--91\% of $\EtwoP$ on \FeS{2}{2} and 14--47\% on \FeS{4}{4}, a share that grows with $D$ (Fig.~\ref{fig:pt2}d). Restricting the sum in Eq.~(\ref{eq:e2p}) to configurations without a selected determinant, by analogy with the Epstein--Nesbet correction, gives the external-only correction $E^{(2)}_\mathrm{P,ext}$. This correction omits both parts of $\tilde\sigma$ on the selected configurations, and its vanishing does not imply that $\Phi$ is an eigenstate.

PrOSCI extrapolates $\EP$ to zero correction. For this, the correction should vanish at an eigenstate and nowhere else, and it should measure the remaining energy error. Two properties of $\EtwoP$ give it both features (Methods). First, if every denominator $\EP-E_{S,K}$ with $N_K>0$ is negative, $\EtwoP$ evaluated without screening vanishes if and only if $\Phi$ is an eigenstate. This sign condition holds for every series of Supplementary Table~7, where a series is the set of nested states of one selection run. Second, for a spin-pure Ritz vector (an eigenvector of $\hat H$ within the selected space), $\EtwoP$ reduces to an Epstein--Nesbet correction whose denominators are averaged over the spin-$S$ configuration state functions of each configuration. The variance $\sigma_\mathrm P^2$ shares the first property. Unlike the variance, $\EtwoP$ divides each $N_K$ by an energy denominator, and these denominators turn the residual into an estimate of the remaining energy error.

We tested whether $\EtwoP$ measures the remaining energy error in practice, that is, whether $\EP$ is linear in $|\EtwoP|$, on systems with exact or accurately known energies. To test the sensitivity to the choice of fit window, we extrapolated each series from four fit windows, sets of consecutive states chosen without reference to the exact energies (Supplementary Table~4). On four \FeS{2}{2} series of nested states, all 16 extrapolated spin-projected energies lie within 0.049\mEh{} of $E_\mathrm{FCI}$. Extrapolating $\EP$ in the external-only correction instead gives errors against $E_\mathrm{FCI}$ of up to 0.61\mEh{} (Fig.~\ref{fig:pt2}a,b). At six N$_2$ bond lengths, the extrapolated spin-projected energies from every fit window lie within 0.06\mEh{} of $E_\mathrm{FCI}$. On Cr$_2$ they lie 0.12--0.23\mEh{} below $E_\mathrm{SHCI}$, inside the range of published estimates, which extend from $E_\mathrm{SHCI}$ to 0.27\mEh{} below it (Fig.~\ref{fig:pt2}c). The extrapolation is also accurate for a spin gap. The \FeS{2}{2} singlet--triplet gap from the extrapolated $\EP$ lies within 0.008\mEh{} of our spin-adapted DMRG gap ($1.367\pm0.002$\mEh)\cite{Sharma2012,Zhai2023block2}, whereas the gap from $E$ extrapolated in $E^{(2)}$ differs from it by 0.33\mEh{} (Supplementary Table~5).

We also compared other extrapolation forms fitted to the same series (Supplementary Table~5). Renormalized PT2\cite{Garniron2019} applied to $\EP$ gives extrapolated energies within 0.01\mEh{} of those of the linear fit in $|\EtwoP|$ on every series in that table. On the nearly spin-pure N$_2$ states, extrapolating $E$ in $E^{(2)}$ also gives energies within 0.001\mEh{} of this fit. The forms differ where spin projection matters. On the \FeS{2}{2} series of Fig.~\ref{fig:pt2}a, the errors against $E_\mathrm{FCI}$ are 0.26\mEh{} for $E$ extrapolated in $E^{(2)}$, 0.10\mEh{} for $\EP$ extrapolated in the external-only correction and 0.009\mEh{} for $\EP$ extrapolated in $|\EtwoP|$. On the \FeS{2}{2} and N$_2$ series of that table, the largest errors in the extrapolated energies against $E_\mathrm{FCI}$ are 0.08\mEh{} for fits against the variance\cite{Kashima2001}, 1.04\mEh{} for power laws in $D$ and 0.66\mEh{} for Gaussians in $\ln D$\cite{Kumar2026}.

\subsection*{Contribution of each step of PrOSCI}
We now follow the steps of PrOSCI in order. Restricting selection to given strings matters only when they are a proper subset of all strings of the active space, so we test this first step with quantum samples, described in a later subsection. We apply configuration recovery to the samples of the first measurement round and select determinants among them in the starting orbitals. On every system, the resulting variational energies lie 0.01--3.5\mEh{} above those of selection in the full CI space in the same orbitals and at the same $D$ (Table~\ref{tab:quantum}, $\Delta E_1$). Diagonalization in the product space of the most frequent of these strings, as in most SQD studies, instead leaves errors $\Delta E$ of 29--131\mEh{} in the variational energy. This product space has a smaller $D$ than the selections, by up to 1.2$\times$ on the iron--sulfur clusters and the $\pi$ systems and by 4--8$\times$ on N$_2$ and Cr$_2$, where only part of the product space shares the spatial symmetry of the starting determinant (Methods). For the remaining steps, from orbital optimization onward, Table~\ref{tab:steps} follows PrOSCI in the full CI space at fixed $D$.

Orbital optimization, the second step, lowers the variational error on every system, by 1.9--4.2$\times$ outside the $\pi$ systems (Table~\ref{tab:steps}). The relative gain is largest for stretched N$_2$ ($\Delta E$ from 1.82 to 0.43\mEh), \FeS{4}{4} (from 37.9 to 14.5\mEh) and Cr$_2$ (from 13.8 to 6.06\mEh). N$_2$ and Cr$_2$ start from canonical orbitals, which describe the separating N atoms of stretched N$_2$ and the multiply bonded 3d shells of Cr$_2$ poorly, and the \FeS{4}{4} starting orbitals come from one broken-symmetry determinant. On the $\pi$ systems the relative gain is smaller, 1.1$\times$ on coronene and 1.6$\times$ on heptacene (where $\Delta E$ falls from 33.9 to 21.8\mEh), because their split-localized starting orbitals already contain much of the improvement. From canonical restricted Hartree--Fock (RHF) orbitals, the same optimization ends on both $\pi$ systems with about twice the variational error reached from the split-localized orbitals (Methods).

Spin projection, the third step, matters even for closed-shell molecules. Selection adds open-shell determinants without all their spin partners, so the selected state $\psi$ is not an eigenstate of total spin. Because $[\hat H,\hat P_S]=0$, the variational and spin-projected energies satisfy $E-\EP=(1-w)(E_\perp-\EP)$, where $E_\perp$ is the energy of the component of $\psi$ with total spin other than $S$. The lowering $E-\EP$ from spin projection therefore grows with the spin contamination $1-w$ and with the energy difference $E_\perp-\EP$. On the iron--sulfur clusters the contamination is large ($w=0.45$ on \FeS{2}{2} and 0.12 on \FeS{4}{4}). The contaminating component, however, consists of low-lying states of other total spin, with $E_\perp$ only 2--4\mEh{} above $\EP$. Spin projection removes 86\% of the variational error left after orbital optimization on \FeS{2}{2} (from $\Delta E=1.23$ to $\Delta\EP=0.17$\mEh), and on \FeS{4}{4} it gives a $\Delta\EP$ 3.4\mEh{} below $\Delta E$. On the other five systems $w\ge0.999$, but $E_\perp$ lies more than 1\Eh{} above $\EP$, so $\Delta\EP$ still lies 0.05 (N$_2$ at equilibrium) to 1.1\mEh{} (heptacene) below $\Delta E$.

The fourth step adds the spin-projected correction, whose advantage over the Epstein--Nesbet correction is largest where spin projection matters most, on the iron--sulfur clusters. For a broken-symmetry state, the Epstein--Nesbet correction $E^{(2)}$ corrects the variational energy $E$ of the spin-contaminated state, so $E+E^{(2)}$ misses the energy recovered by spin projection. On \FeS{2}{2} this corrected energy has the error $\Delta(E+E^{(2)})=1.01$\mEh, whereas the spin-projected correction gives $\Delta(\EP+\EtwoP)=0.054$\mEh. On \FeS{4}{4} the same two errors are 10.5 and 7.8\mEh. For the nearly spin-pure states of the other five systems, $\Delta(E+E^{(2)})$ and $\Delta(\EP+\EtwoP)$ agree within 0.15\mEh. The external-only correction, by contrast, leaves $\Delta(\EP+E^{(2)}_\mathrm{P,ext})$ larger than $\Delta(\EP+\EtwoP)$ by 1.0\mEh{} on Cr$_2$, 0.55\mEh{} on coronene and 1.2\mEh{} on heptacene.

The last step, extrapolation, fits $\EP$ against $|\EtwoP|$ over a series of states with increasing $D$ and extrapolates to zero correction. Wherever this series is linear, extrapolation removes most of the remaining error in the corrected energy. We call a series converged only when its local slope $d\EP/d|\EtwoP|$ is stable and its three- and five-point extrapolations agree and stop changing (Methods). The PrOSCI series pass this convergence test at their largest size on five of the seven systems. Their extrapolated spin-projected energies lie within 0.022\mEh{} of $E_\mathrm{FCI}$ on \FeS{2}{2} and N$_2$ at both geometries, 0.12\mEh{} below $E_\mathrm{SHCI}$ on Cr$_2$ and 0.84\mEh{} below $E_\mathrm{FCIQMC}$ on coronene (discussed with prior work below). The \FeS{4}{4} series do not pass the test up to $4.8\times10^7$ determinants ($9.6\times10^7$ for one extended series), and the heptacene series does not pass it up to $4\times10^6$ determinants. These are the largest sizes we ran on one node, and we report these series as not converged. Heptacene shows why the test is needed. There, the extrapolated energies of the unconverged PrOSCI series and of stand-alone Dice lie 0.54 and 0.50\mEh{} below $E_\mathrm{DMRG}$. Because $E_\mathrm{DMRG}$ is a variational energy converged in bond dimension and reproduced by an independent DMRG calculation (Methods), both extrapolations overshoot. Passing the test does not prove convergence, because the test is only an empirical stability check: the \FeS{4}{4} series of Table~\ref{tab:steps} passed it at $3\times10^6$ determinants, and its extrapolated spin-projected energy then rose by about 0.5\mEh{} at larger $D$.

Orbital optimization matters for extrapolation mainly on \FeS{4}{4}. Without it the \FeS{4}{4} series is not linear anywhere up to $4.8\times10^7$ determinants. With it the series is much closer to linear, in line with the smoother convergence reported for orbital-optimized CIPSI\cite{Damour2021}. On \FeS{2}{2}, N$_2$ and Cr$_2$, extrapolation in $|\EtwoP|$ is accurate even without orbital optimization: the extrapolated spin-projected energies lie within 0.14\mEh{} of $E_\mathrm{FCI}$ (\FeS{2}{2}, N$_2$) or $E_\mathrm{SHCI}$ (Cr$_2$, Supplementary Table~2).

\begin{table}[t]
\caption{\textbf{What each step of PrOSCI contributes.} PrOSCI in the full configuration-interaction space at fixed $D$ on all seven Hamiltonians, grouped by type of system. The first columns follow orbital optimization and spin projection at fixed $D$, the next three compare alternative corrections of the optimized state, and the last gives the energy extrapolated from a series of states of increasing $D$. All energies are given as errors in m$E_\mathrm h$ against the energy in the Reference column (Methods). $\Delta E$: error in the variational energy in the starting orbitals (start, which are split-localized natural orbitals of a broken-symmetry unrestricted Hartree--Fock determinant for the iron--sulfur clusters, split-localized restricted Hartree--Fock orbitals for the $\pi$ systems and canonical ones for N$_2$ and Cr$_2$) and after orbital optimization (opt.). $w$: singlet weight of the optimized state. $\Delta\EP$: error in the spin-projected energy of the optimized state. $\Delta(E+E^{(2)})$: error in the variational energy with the Epstein--Nesbet correction. $\Delta(\EP+\text{correction})$: error in $\EP$ plus the external-only correction $E^{(2)}_\mathrm{P,ext}$, summed only over configurations that contain no selected determinant, or plus the spin-projected correction $\EtwoP$ of Eq.~(\ref{eq:e2p}). Extrap.: error in $\EP$ extrapolated linearly in $|\EtwoP|$ (three-point fit, Methods) over a series in the optimized orbitals (\FeS{4}{4}: from the BS1 determinant, one of three broken-symmetry spin-coupling patterns of the iron ions\cite{Noodleman1981,Zhai2026}). $^a$~Not converged: the series does not pass the convergence test (Methods) up to its largest size on one node, $4.8\times10^7$ determinants for \FeS{4}{4} and $4\times10^6$ for heptacene. At that size its three-point extrapolation still changes by $+0.10$ (\FeS{4}{4}) and $+0.06$\mEh{} (heptacene) per doubling of $D$. The \FeS{4}{4} series passed the test earlier, at $3\times10^6$ determinants, where its extrapolated $\EP$ lay $+3.13$\mEh{} from $E_\mathrm{DMRG}$, and its extrapolation rose at larger $D$.}
\label{tab:steps}
\centering\footnotesize\setlength{\tabcolsep}{2pt}
\begin{tabular}{llrrrrrrrrr}
\toprule
 & & & \multicolumn{2}{c}{$\Delta E$} & & & & \multicolumn{2}{c}{$\Delta(\EP+\text{correction})$} & \\
\cmidrule(lr){4-5}\cmidrule(lr){9-10}
System & Reference & $D$ & start & opt. & $w$ & $\Delta\EP$ & $\Delta(E+E^{(2)})$ & $E^{(2)}_\mathrm{P,ext}$ & $\EtwoP$ & Extrap. \\
\midrule
\multicolumn{11}{l}{\textit{Antiferromagnetically coupled iron--sulfur clusters}} \\
\FeS{2}{2} (30e,20o) & $E_\mathrm{FCI}$ & $1.1\times10^{6}$ & 2.424 & 1.234 & 0.452 & 0.170 & 1.006 & 0.151 & 0.054 & $-0.004$ \\
\FeS{4}{4} (54e,36o) & $E_\mathrm{DMRG}$ & $3\times10^{6}$ & 37.93 & 14.48 & 0.119 & 11.05 & 10.51 & 8.618 & 7.808 & +3.64$^a$ \\
\addlinespace
\multicolumn{11}{l}{\textit{Multiple bonds}} \\
N$_2$, 2.118~bohr (10e,26o) & $E_\mathrm{FCI}$ & $10^{6}$ & 0.789 & 0.411 & 1.0000 & 0.360 & $-0.017$ & 0.074 & $-0.011$ & $-0.004$ \\
N$_2$, 4.2~bohr (10e,26o) & $E_\mathrm{FCI}$ & $10^{6}$ & 1.822 & 0.432 & 1.0000 & 0.359 & 0.026 & 0.129 & 0.028 & $-0.022$ \\
Cr$_2$ (24e,30o) & $E_\mathrm{SHCI}$ & $3\times10^{6}$ & 13.76 & 6.056 & 0.9998 & 5.449 & 0.238 & 1.384 & 0.338 & $-0.123$ \\
\addlinespace
\multicolumn{11}{l}{\textit{Delocalized $\pi$ systems}} \\
Coronene (24e,24o) & $E_\mathrm{FCIQMC}$ & $10^{6}$ & 7.312 & 6.728 & 0.9998 & 6.386 & 2.284 & 2.918 & 2.368 & $-0.837$ \\
Heptacene (30e,30o) & $E_\mathrm{DMRG}$ & $10^{6}$ & 33.92 & 21.82 & 0.9992 & 20.77 & 11.35 & 12.65 & 11.49 & $-0.541$$^a$ \\
 
\bottomrule
\end{tabular}
\end{table}

\subsection*{Dice and TrimCI combined with PrOSCI}
\begin{figure}[p]
\centering
\includegraphics[width=\textwidth]{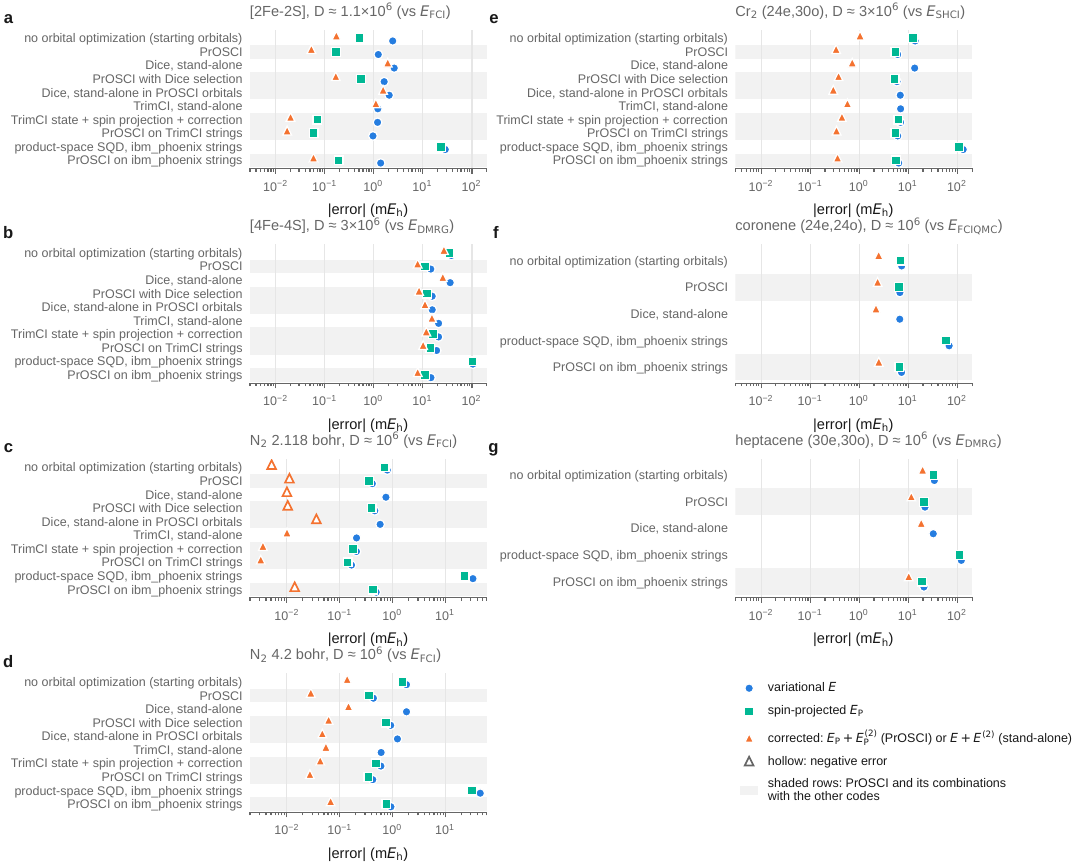}
\caption{\textbf{SCI methods stand-alone and combined with PrOSCI, at comparable numbers of determinants.} Each row shows, on a log scale, the absolute errors of one calculation at the $D$ stated in the panel title, for the variational energy $E$, the spin-projected energy $\EP$ and the corrected energy. The corrected energy is $\EP+\EtwoP$ in the rows that use spin projection and the code's own $E+E^{(2)}$ in the stand-alone rows. Stand-alone rows show no $\EP$, and product-space SQD rows show no corrected energy. Hollow markers denote negative errors. Each stand-alone Dice row uses the selection threshold $\epsilon_1$ whose number of determinants is nearest to $D$ ($8.4\times10^5$ to $4.9\times10^6$ determinants, Supplementary Table~1). The last two rows of each panel are product-space SQD on the \texttt{ibm\_phoenix} strings (at 4--8$\times$ smaller $D$ on N$_2$ and Cr$_2$) and PrOSCI on the \texttt{ibm\_phoenix} LUCJ strings of all measurement rounds (Table~\ref{tab:quantum}). The first row, ``no orbital optimization'', is the PrOSCI calculation of the second row run in the starting orbitals (its $\Delta E$ is the `start' column of Table~\ref{tab:steps}). Shaded rows are PrOSCI and its combinations with the other codes. \textbf{a}, \FeS{2}{2}, against $E_\mathrm{FCI}$. \textbf{b}, \FeS{4}{4}, against $E_\mathrm{DMRG}=-327.248$\Eh{} (uncertain by about $\pm2$\mEh). \textbf{c, d}, N$_2$ at 2.118 and 4.2~bohr, against the published full CI energies ($E_\mathrm{FCI}$). \textbf{e}, Cr$_2$ (24e,30o), against $E_\mathrm{SHCI}$. \textbf{f}, coronene (24e,24o), against $E_\mathrm{FCIQMC}$. \textbf{g}, heptacene (30e,30o), against $E_\mathrm{DMRG}$ computed here. On coronene and heptacene, the calculations besides those on the \texttt{ibm\_phoenix} strings are PrOSCI (with and without orbital optimization) and stand-alone Dice (at $1.4\times10^6$ determinants).}
\label{fig:engines}
\end{figure}

Because orbital optimization, spin projection and the spin-projected correction act on any selected state, they can also be combined with existing SCI codes, here Dice and TrimCI (Fig.~\ref{fig:engines}). We tested three such combinations, each against a stand-alone run of the same code. First, PrOSCI with Dice selection reruns Dice's heat-bath selection in every macroiteration. On \FeS{2}{2}, stretched N$_2$, Cr$_2$ and \FeS{4}{4}, this combination gives 1.6--2.3$\times$ lower errors in the variational energy than stand-alone Dice. The errors in the corrected energy, $E+E^{(2)}$ for stand-alone Dice and $\EP+\EtwoP$ for PrOSCI with Dice selection, are 1.9--11$\times$ lower. Both reductions hold even though stand-alone Dice uses up to 1.6$\times$ as many determinants. Stand-alone Dice rerun in the final orbitals of this combination recovers more than half of the combination's gain in the variational energy, and on Cr$_2$ and stretched N$_2$ it even reaches a lower error in the corrected energy (Fig.~\ref{fig:engines}).

Second, spin projection and the spin-projected correction can be applied directly to the final state of TrimCI, which optimizes its own orbitals and gives the lowest variational energies among the stand-alone codes. Applied to this state, they lower the error in TrimCI's corrected energy from $\Delta(E+E^{(2)})=1.10$ to $\Delta(\EP+\EtwoP)=0.020$\mEh{} on \FeS{2}{2} and from 15.3 to 11.7\mEh{} on \FeS{4}{4}. For TrimCI started from localized orbitals, the same two errors on \FeS{4}{4} are 11.1 and 8.4\mEh{} (Methods). Third, PrOSCI reselects determinants among the strings of TrimCI's final state. This combination gives a lower $\Delta E$ than stand-alone TrimCI on all five systems on which TrimCI was run, and on \FeS{2}{2} it lowers the error in the corrected energy to $\Delta(\EP+\EtwoP)=0.017$\mEh.

Compared with the best stand-alone code on each system, PrOSCI with its own selection gives a 1.4$\times$ (\FeS{4}{4}, against TrimCI from localized orbitals) to 21$\times$ (\FeS{2}{2}) lower error in the corrected energy on every system except N$_2$ at equilibrium and coronene. On N$_2$ at equilibrium, the corrected energies of PrOSCI and of both stand-alone codes lie within 0.011\mEh{} of $E_\mathrm{FCI}$. On coronene, stand-alone Dice with 1.4$\times$ as many determinants as PrOSCI reaches $\Delta(E+E^{(2)})=2.19$\mEh, against $\Delta(\EP+\EtwoP)=2.37$\mEh{} for PrOSCI.

A lower error matters in practice when it comes at an affordable cost. We therefore also measured the wall time, in node-hours, that each calculation needs to reach a fixed error (Fig.~\ref{fig:cost}). When PrOSCI uses its own selection, the steps it adds to the selection (orbital optimization, spin projection and the spin-projected correction) take little time. PrOSCI with Dice selection, which reruns Dice's selection in every macroiteration, instead costs up to 7$\times$ as much as the whole stand-alone Dice calculation (\FeS{2}{2}, Supplementary Table~1). On \FeS{2}{2} and stretched N$_2$, PrOSCI is the fastest calculation to bring the error in the variational energy below 1.6\mEh{} (chemical accuracy). On \FeS{2}{2}, N$_2$ and Cr$_2$, PrOSCI brings the error in its corrected energy below the same threshold within 0.014 node-hours of the fastest calculation. On \FeS{4}{4}, where no calculation reaches chemical accuracy, PrOSCI at $D=3\times10^6$ gives $\Delta E=14.5$\mEh{} and $\Delta(\EP+\EtwoP)=7.8$\mEh{} in 0.084 node-hours. The largest stand-alone Dice run ($9.7\times10^6$ determinants, 1.6 node-hours) still has $\Delta E=30.6$\mEh{} and $\Delta(E+E^{(2)})=21.6$\mEh, each higher than the corresponding error of PrOSCI at $D/16$ (0.057 node-hours).

\subsection*{Selection among quantum samples}
Strings sampled on a quantum processor are a subset of all strings. The natural comparison for PrOSCI on sampled strings is therefore PrOSCI in the full CI space at the same $D$, which applies the same selection with every string available. We measured LUCJ circuits\cite{Motta2023} (Methods) on the IBM processor \texttt{ibm\_phoenix} for all seven Hamiltonians (Table~\ref{tab:quantum}). After each measurement round, we compute the share $f$ of the Epstein--Nesbet correction $E^{(2)}$ carried by determinants whose spin-up and spin-down strings both lie among the sampled strings. This share indicates how much of the remaining correction the sampled strings can reach. If $f<0.95$, the circuits are measured again in the optimized orbitals, up to three rounds in all. The two calculations start from the same determinant and are optimized in the same way: each round restarts orbital optimization, and the calculation in the full CI space restarts it equally often.

In the four Hamiltonians on which $f$ reached 0.95 (\FeS{2}{2}, \FeS{4}{4} and N$_2$ at both bond lengths), the energies $E$, $\EP$ and $\EP+\EtwoP$ on sampled strings lie within 0.1\mEh{} of their values in the full CI space. On \FeS{2}{2}, where the recovered strings cover 96--98\% of all strings, one round suffices, and these energies differ by at most 0.03\mEh, each less than its spread over configuration-recovery seeds (Supplementary Table~6). \FeS{4}{4} is the most demanding case, because each round covers only about 2\% of the strings. After two rounds $f$ reaches 0.95, and the differences are 0.06--0.09\mEh, slightly larger than their spread over configuration-recovery seeds in round 1 (up to 0.06\mEh, Supplementary Table~6). Such a small share of the strings suffices because selection needs only the strings of the important determinants.

On Cr$_2$, coronene and heptacene, $f$ stays below 0.95 (0.89, 0.83 and 0.79 after three rounds). After the third round, the calculations on sampled strings for Cr$_2$ and coronene lie 0.28 and 0.52\mEh{} higher in $E$ and 0.04 and 0.14\mEh{} higher in the corrected energy than PrOSCI in the full CI space. On heptacene, the calculation on sampled strings ends 1.1\mEh{} lower in $E$ and 1.3\mEh{} lower in the corrected energy. This difference lies in the orbitals, not in the strings. In the final orbitals of the calculation on sampled strings, selection in the full CI space gives $\Delta E=19.7$\mEh, a variational energy 2.2\mEh{} below that of PrOSCI in the full CI space (Methods).

We also measured SqDRIFT circuits\cite{Piccinelli2025}, which sample strings from randomized time evolution under the Hamiltonian (Methods), with as many shots per round as LUCJ. The first SqDRIFT round is measured in the same orbitals as the first LUCJ round. Each later round is measured in the optimized orbitals of the previous round and starts from the determinants of largest weight in its final state. On every Hamiltonian, the first SqDRIFT round gives a smaller share $f$ than the first LUCJ round (0.12--0.52 against 0.44--0.98), and $f$ stays below 0.95 after three rounds (0.45--0.88). After the third round, $E$ on SqDRIFT strings lies 0.01\mEh{} (N$_2$ at equilibrium) to 2.1\mEh{} (Cr$_2$) above $E$ after the last LUCJ round (Supplementary Table~10). Compared with PrOSCI in the full CI space, $E$ on SqDRIFT strings lies 0.03 to 2.3\mEh{} higher, except on heptacene, where it lies 0.32\mEh{} lower, as after the LUCJ rounds. The corrected energy on SqDRIFT strings lies at most 0.45\mEh{} higher on every system. In total, the SqDRIFT rounds used about twice the processor time of the LUCJ rounds (Methods).

\begin{table}[p]
\footnotesize
\caption{\textbf{Quantum samples on all seven Hamiltonians.} All energies are given as errors in m$E_\mathrm h$ against the energy named in each block header. Rows marked `(published)' take the energies reported in the cited papers and give their errors against the same energy as the other rows of the block. The extrapolated DMRG energy of Ref.~\cite{Kumar2026} lies 3.2\mEh{} above $E_\mathrm{DMRG}$. All other rows were computed here with our code. Rounds: number of measurement rounds. $\Delta E_1$: error in the variational energy of the first selection, in the starting orbitals of round 1 (for sampled strings, after configuration recovery). Product-space SQD has a single stage, and its $\Delta E$ and $\Delta\EP$ are the errors of the variational and spin-projected energies in the product space. Corrected: $\Delta(\EP+\EtwoP)$. SQD: sample-based quantum diagonalization. HI-VQE: handover-iterative variational quantum eigensolver, an iterative sample-based scheme. SqDRIFT: SQD with randomized time-evolution circuits. LUCJ: local unitary cluster Jastrow circuits. RHF, BS-UHF: restricted and broken-symmetry unrestricted Hartree--Fock references of the circuits. Product-space SQD diagonalizes in the product of the most frequent recovered strings of the first round, a simplified form of the procedure of Ref.~\cite{RobledoMoreno2025}. Its $D$ counts only the determinants of the product space that share the spatial symmetry of the starting determinant. PrOSCI on sampled strings (PrOSCI rows below a processor name): selection among the strings of all rounds up to the stated one, followed by orbital optimization, with errors in the final orbitals of that round. $f$: share of the Epstein--Nesbet correction $E^{(2)}$ carried by determinants built from sampled strings, after the last round. A further round is measured if $f<0.95$, up to three rounds. Full CI space: PrOSCI from the same starting determinant as the calculation on sampled strings above it, with orbital optimization restarted once per measurement round. These errors therefore differ from those of Table~\ref{tab:steps}, whose calculations start from the RHF or broken-symmetry UHF determinant and optimize the orbitals first at $D/4$ and then at $D$. Rows labeled `series' give the largest state of the series of Table~\ref{tab:steps}. `PrOSCI, RHF start': PrOSCI in the full CI space from the RHF orbitals and determinant of the \texttt{ibm\_torino} circuits. $^a$~Error of $E+E^{(2)}$ instead of $\EP+\EtwoP$. Round-by-round results: Supplementary Table~10.}
\label{tab:quantum}
\centering\scriptsize\setlength{\tabcolsep}{3pt}
\begin{tabular}{llcrrrrrr}
\toprule
Strings & Method & Rounds & $D$ & $\Delta E_1$ & $\Delta E$ & $\Delta\EP$ & Corrected & $f$ \\
\midrule
\multicolumn{9}{l}{\textit{\FeS{2}{2} (30e,20o), vs $E_\mathrm{FCI}$}} \\
\texttt{ibm\_torino}, LUCJ (RHF)\cite{RobledoMoreno2025} & SQD (published) & -- & $5.6\times10^{7}$ & -- & 151.9 & -- & -- & -- \\
 & PrOSCI & 1 & $1.1\times10^{6}$ & 94.87 & 0.614 & 0.470 & 0.185 & -- \\
Full CI space & PrOSCI, RHF start & 1 & $1.1\times10^{6}$ & 94.82 & 0.633 & 0.476 & 0.189 & -- \\
\texttt{ibm\_phoenix}, LUCJ & product-space SQD & 1 & $9.8\times10^{5}$ & -- & 28.55 & 23.44 & -- & -- \\
 & PrOSCI & 1 & $1.1\times10^{6}$ & 2.436 & 1.380 & 0.192 & 0.059 & 0.98 \\
Full CI space & PrOSCI & 1 & $1.1\times10^{6}$ & 2.428 & 1.352 & 0.184 & 0.057 & -- \\
\addlinespace
\multicolumn{9}{l}{\textit{\FeS{4}{4} (54e,36o), vs $E_\mathrm{DMRG}$}} \\
\texttt{ibm\_kobe}, LUCJ\cite{Yoo2026} & HI-VQE (published) & -- & $2.25\times10^{8}$ & -- & 72.3 & -- & 55.2$^a$ & -- \\
\texttt{ibm\_kingston}, LUCJ (BS-UHF)\cite{Kumar2026} & SQD (published) & -- & $3\times10^{10}$ & -- & 12.92 & -- & -- & -- \\
\texttt{ibm\_phoenix}, LUCJ & product-space SQD & 1 & $2.9\times10^{6}$ & -- & 104.1 & 102.6 & -- & -- \\
 & PrOSCI & 2 & $3\times10^{6}$ & 39.83 & 14.59 & 11.14 & 7.846 & 0.95 \\
Full CI space & PrOSCI & 2 & $3\times10^{6}$ & 39.61 & 14.50 & 11.05 & 7.785 & -- \\
Full CI space & PrOSCI, BS1 series & -- & $4.8\times10^{7}$ & -- & 9.279 & 6.249 & 5.091 & -- \\
\addlinespace
\multicolumn{9}{l}{\textit{N$_2$, 2.118~bohr (10e,26o), vs $E_\mathrm{FCI}$}} \\
\texttt{ibm\_phoenix}, LUCJ & product-space SQD & 1 & $2.4\times10^{5}$ & -- & 32.84 & 22.90 & -- & -- \\
 & PrOSCI & 2 & $10^{6}$ & 0.820 & 0.486 & 0.425 & $-0.014$ & 0.99 \\
Full CI space & PrOSCI & 2 & $10^{6}$ & 0.790 & 0.467 & 0.410 & $-0.013$ & -- \\
\addlinespace
\multicolumn{9}{l}{\textit{N$_2$, 4.2~bohr (10e,26o), vs $E_\mathrm{FCI}$}} \\
\texttt{ibm\_phoenix}, LUCJ & product-space SQD & 1 & $2.5\times10^{5}$ & -- & 45.14 & 31.41 & -- & -- \\
 & PrOSCI & 3 & $10^{6}$ & 1.911 & 0.925 & 0.756 & 0.067 & 0.97 \\
Full CI space & PrOSCI & 3 & $10^{6}$ & 1.819 & 0.906 & 0.749 & 0.066 & -- \\
 
\bottomrule
\end{tabular}
\end{table}

\begin{table}[!t]
\footnotesize
\noindent Table 2 (continued).\par\medskip
\centering\scriptsize\setlength{\tabcolsep}{3pt}
\begin{tabular}{llcrrrrrr}
\toprule
Strings & Method & Rounds & $D$ & $\Delta E_1$ & $\Delta E$ & $\Delta\EP$ & Corrected & $f$ \\
\midrule
\multicolumn{9}{l}{\textit{Cr$_2$ (24e,30o), vs $E_\mathrm{SHCI}$}} \\
\texttt{ibm\_phoenix}, LUCJ & product-space SQD & 1 & $3.9\times10^{5}$ & -- & 131.1 & 108.9 & -- & -- \\
 & PrOSCI & 3 & $3\times10^{6}$ & 15.66 & 6.367 & 5.576 & 0.361 & 0.89 \\
Full CI space & PrOSCI & 3 & $3\times10^{6}$ & 13.76 & 6.090 & 5.483 & 0.326 & -- \\
\addlinespace
\multicolumn{9}{l}{\textit{Coronene (24e,24o), vs $E_\mathrm{FCIQMC}$}} \\
IBM processor, SqDRIFT\cite{Piccinelli2025} & SQD (published) & -- & $10^{7}$ & -- & $\approx$20 & -- & -- & -- \\
\texttt{ibm\_phoenix}, LUCJ & product-space SQD & 1 & $8.3\times10^{5}$ & -- & 67.82 & 59.14 & -- & -- \\
 & PrOSCI & 3 & $10^{6}$ & 10.05 & 7.264 & 6.588 & 2.507 & 0.83 \\
Full CI space & PrOSCI & 3 & $10^{6}$ & 7.310 & 6.746 & 6.394 & 2.363 & -- \\
Full CI space & PrOSCI, series & -- & $2\times10^{6}$ & -- & 5.063 & 4.746 & 1.648 & -- \\
\addlinespace
\multicolumn{9}{l}{\textit{Heptacene (30e,30o), vs $E_\mathrm{DMRG}$}} \\
\texttt{ibm\_phoenix}, LUCJ & product-space SQD & 1 & $8.5\times10^{5}$ & -- & 120.2 & 111.4 & -- & -- \\
 & PrOSCI & 3 & $10^{6}$ & 37.43 & 20.82 & 19.05 & 10.21 & 0.79 \\
Full CI space & PrOSCI & 3 & $10^{6}$ & 33.92 & 21.89 & 20.83 & 11.47 & -- \\
 
\bottomrule
\end{tabular}
\end{table}

\subsection*{Comparison with prior work}
Published samples and energies for the Hamiltonians studied here allow a direct comparison with earlier work. On the strings that Ref.~\cite{RobledoMoreno2025} measured on the IBM processor \texttt{ibm\_torino}, PrOSCI started from RHF orbitals lowers $\Delta E$ on \FeS{2}{2} from the reported 151.9 to 0.61\mEh, with 51$\times$ fewer determinants than the original calculation. PrOSCI in the full CI space from the same RHF orbitals reaches $\Delta E=0.63$\mEh. From RHF orbitals, orbital optimization ends at a lower $\Delta E$ but a higher $\Delta\EP$ than from broken-symmetry orbitals ($\Delta\EP=0.48$ against 0.18\mEh, Table~\ref{tab:quantum}). On \FeS{4}{4}, PrOSCI on the strings of the same study lowers $\Delta E$ from the reported 603 to 355\mEh{} (Supplementary Note~10). The selected state has singlet weight $w=0.02$, and spin projection raises its energy ($\Delta\EP=537$\mEh), so the singlet component of the state is a poor approximation to the ground state. We attribute the large error to the RHF reference of that study's circuits. Their strings do not lead to the broken-symmetry spin-coupling patterns that dominate the ground state.

With broken-symmetry references, which this cluster needs, published SQD reaches $\Delta E=12.92$\mEh{} in a product space of $3\times10^{10}$ determinants\cite{Kumar2026}. The PrOSCI series from the BS1 determinant (the broken-symmetry determinant of one of three spin-coupling patterns of the iron ions, Table~\ref{tab:steps}) reaches the same variational error with $5.9\times10^6$ selected determinants (Supplementary Fig.~1). This comparison is between an orbital-optimized selected space and a product space, not between quantum samples and selection in the full CI space. At $4.8\times10^7$ determinants the same series reaches $\Delta E=9.28$\mEh. Published TrimCI with core-optimized orbitals in the same spin-coupling pattern reaches $\Delta E=9.11$\mEh{} at $10^8$ determinants and 5.84\mEh{} at $5.1\times10^9$ determinants\cite{ZhangOtten2026COO}. The extrapolated spin-projected energy of our series, which is not converged (Table~\ref{tab:steps}), lies 3.64\mEh{} above $E_\mathrm{DMRG}$, and the published TrimCI extrapolation lies 3.9\mEh{} above it. The two are close, and both lie above the lowest variational DMRG energy, which lies 0.96\mEh{} above $E_\mathrm{DMRG}$ (Supplementary Note~10).

On coronene, we compare with the SqDRIFT study\cite{Piccinelli2025}, which used SQD with randomized time-evolution circuits. PrOSCI in the full CI space reaches $\Delta E=5.06$\mEh{} at $2\times10^6$ determinants. Heat-bath CI in that study reaches a similar error only with 20 to 33 times as many determinants ($\Delta E\approx5.4$ and 4.4\mEh{} at $4.0\times10^7$ and $6.6\times10^7$ determinants, read from its Fig.~5b). On our LUCJ samples from \texttt{ibm\_phoenix}, PrOSCI reaches $\Delta E=7.26$\mEh{} at $10^6$ determinants ($\Delta E_1=10.05$\mEh{} after the first selection, Table~\ref{tab:quantum}), and on our SqDRIFT samples it reaches $\Delta E=8.13$\mEh{} after three rounds (Supplementary Table~10). In the hardware data of the SqDRIFT study, the best of its four circuit sets reaches $\Delta E\approx20$\mEh{} at $10^7$ determinants selected from the product space of its samples (read from its Fig.~5a). The extrapolated spin-projected energies of PrOSCI in the full CI space, with and without orbital optimization, and the extrapolated energy of stand-alone Dice all lie below $E_\mathrm{FCIQMC}$ (by 0.84, 0.71 and 0.70\mEh). Because $E_\mathrm{FCIQMC}$ is published to the nearest millihartree and without an error estimate, we cannot tell whether this difference lies in the extrapolations, in $E_\mathrm{FCIQMC}$ or in our reconstruction of the Hamiltonian (Methods).

\section*{Discussion}
The spin-projected correction matters most for the broken-symmetry states of the iron--sulfur clusters, for which the usual Epstein--Nesbet correction refers to the unprojected state. On these clusters, adding the spin-projected correction to the spin-projected energy gives corrected energies with 19$\times$ (\FeS{2}{2}) and 1.3$\times$ (\FeS{4}{4}) lower errors than adding the Epstein--Nesbet correction to the variational energy. For nearly spin-pure states the two corrected energies agree within 0.15\mEh, so the spin-projected correction can be used on every system. Unlike spin-adapted selection or the addition of missing spin partners\cite{Garniron2019,Zhang2020iCIPT2,Chilkuri2021,Barison2026}, spin projection after variation requires no change to the selection or to the eigensolver.

Extrapolation in the spin-projected correction reproduces $E_\mathrm{FCI}$ within 0.022\mEh{} at the largest sizes wherever $E_\mathrm{FCI}$ is known, and within 0.06\mEh{} for each of the four fit windows tested. The configurations already present in the selected state matter for this extrapolation: the external-only correction, which omits them, gives extrapolated spin-projected energies of \FeS{2}{2} with errors of up to 0.61\mEh, against at most 0.049\mEh{} for the spin-projected correction. Orbital optimization lowers the variational error on every system, in line with earlier orbital-optimized SCI studies\cite{Smith2017,Levine2020,Yao2021,Damour2021,MejutoZaera2022}. Combined with PrOSCI, Dice and TrimCI also reach lower variational errors than in their stand-alone runs. PrOSCI with its own selection gives a more accurate corrected energy than the stand-alone codes on every system except N$_2$ at equilibrium, where the three corrected energies lie within 0.011\mEh{} of $E_\mathrm{FCI}$, and coronene, where stand-alone Dice with more determinants is slightly more accurate.

For LUCJ strings measured on \texttt{ibm\_phoenix} in at most three rounds, the corrected energies of PrOSCI lie at most 0.15\mEh{} above those of PrOSCI in the full CI space at equal $D$ on all seven systems, and for SqDRIFT strings after three rounds at most 0.45\mEh{} above. Wherever $f$ reached 0.95, the variational, spin-projected and corrected energies of the two calculations agree within 0.1\mEh. These numbers are differences between the two calculations. Table~\ref{tab:quantum} and Supplementary Table~10 give the error of each against $E_\mathrm{FCI}$, $E_\mathrm{SHCI}$, $E_\mathrm{FCIQMC}$ or $E_\mathrm{DMRG}$. Diagonalization in the product space of the first-round strings instead leaves errors of 29--131\mEh{} in the variational energy, at up to 1.2$\times$ smaller $D$ on the iron--sulfur clusters and the $\pi$ systems and at 4--8$\times$ smaller $D$ on N$_2$ and Cr$_2$. From the published \texttt{ibm\_torino} samples, PrOSCI also obtains lower variational energies than those reported. Earlier disagreements about the value of sampled determinants\cite{Reinholdt2025,Zhang2026TrimCI,Weaving2025,vanRossum2026} may reflect not so much the samples themselves as how their strings were used (product space or selection, fixed or optimized orbitals) and at which $D$ they were compared. Quantum samples are therefore best compared with selection in the full CI space within the same calculation and at equal $D$, as done here for LUCJ and SqDRIFT circuits. The same comparison can be made for other circuits, such as Krylov circuits\cite{Yu2025SKQD}.

Our hardware tests, however, cover only two kinds of circuit (LUCJ and SqDRIFT) on one processor. Our calculations also revealed three limitations of the method itself. First, the convergence test is an empirical stability check, and the \FeS{4}{4} series passed it before its extrapolated energy rose at larger $D$. This series and the heptacene series end unconverged. Second, several nearly degenerate spin-coupling patterns compete for the \FeS{4}{4} ground state\cite{Zhai2026}, but in our calculations selection from one broken-symmetry determinant did not recover the determinants needed to couple different patterns. Spaces selected from two patterns shared no determinant, and their union gave the energy of the better space alone (Supplementary Note~10). Third, orbital optimization finds a local minimum that depends on the starting orbitals and on the path of the optimization. Canonical starting orbitals roughly double the variational error on the $\pi$ systems compared with split-localized ones, and on heptacene the calculation on sampled strings reached orbitals in which selection in the full CI space gives a variational energy 2.2\mEh{} below that of our calculation in the full CI space (Methods).

Clusters as large as the iron--molybdenum cofactor of nitrogenase\cite{Reiher2017,Li2019FeMoco} sharpen these limitations. The singlet weight of the selected broken-symmetry state is 0.45 for \FeS{2}{2} but only 0.12 for \FeS{4}{4}, and the cost of the spin-projected correction grows with the number of open shells per configuration. For such clusters our implementation also can no longer store every string of the active space. A set of candidate strings, from quantum measurements or from another SCI method, then becomes necessary rather than optional. These strings should be compared at equal $D$ with a selection that does not enumerate every string, such as heat-bath CI.


\section*{Methods}

\subsection*{Hamiltonians and references}
\FeS{2}{2}: $[\mathrm{Fe_2S_2(SCH_3)_4}]^{2-}$ in the CAS(30e,20o) active space of Li and Chan\cite{LiChan2017}, with 15,504 strings per spin and $2.40\times10^8$ determinants. The exact energy from full diagonalization is $E_\mathrm{FCI}=-116.6056090144$\Eh. To test the singlet--triplet gap, the lowest triplet state is also computed, with determinants selected in the sector $M_S=1$ of $\hat S_z$ (16 spin-up and 14 spin-down electrons, $1.88\times10^8$ determinants). For the triplet, the reference comes from spin-adapted DMRG with block2\cite{Zhai2023block2} at bond dimensions 500 to 2,000. At bond dimension 2,000, the error in the DMRG singlet energy relative to $E_\mathrm{FCI}$ is $+0.0008$\mEh{} (discarded weight $1.8\times10^{-7}$). Calibrating the DMRG triplet energies with the singlet's error per discarded weight, or with the singlet's extrapolation overshoot scaled by the ratio of discarded weights, places the DMRG-based estimate of the triplet energy 1.366 to 1.367\mEh{} above $E_\mathrm{FCI}$. The resulting singlet--triplet gap is $1.367\pm0.002$\mEh{} (Supplementary Note~9).

N$_2$: the cc-pVDZ Hamiltonians of Chan, K\'allay and Gauss\cite{Chan2004}, with the two 1s core orbitals frozen, canonical RHF orbitals and bond lengths $R=2.118$, 2.4, 2.7, 3.0, 3.6 and 4.2~bohr (26 orbitals, 65,780 strings per spin, $4.3\times10^9$ determinants). The references, $E_\mathrm{FCI}$, are the full CI energies of these Hamiltonians listed in Ref.~\cite{Chan2004} (for example $-109.278339$ and $-108.966950$\Eh{} at 2.118 and 4.2~bohr, respectively). Our RHF energies agree with the published RHF energies to all six decimals given there.

Cr$_2$: non-relativistic Hamiltonian in the Ahlrichs SV basis at $R=1.5$~\AA{}, with 12 RHF core orbitals frozen and a (24e,30o) active space ($8.65\times10^7$ strings per spin). The reference is $E_\mathrm{SHCI}=-2086.420934(5)$\Eh, the SHCI energy computed with the same frozen core\cite{Li2020Cr2}. Published DMRG, iterative CI with selection and PT2 (iCIPT2), adaptive sampling CI (ASCI) and FCIQMC estimates for this Hamiltonian lie between $E_\mathrm{SHCI}$ and 0.27\mEh{} below $E_\mathrm{SHCI}$\cite{OlivaresAmaya2015,Sharma2012,Zhang2020iCIPT2,Tubman2020,Booth2014}. Our RHF and coupled-cluster singles and doubles with perturbative triples (CCSD(T)) energies match the published values to 0.001\mEh.

\FeS{4}{4}: $[\mathrm{Fe_4S_4(SCH_3)_4}]^{2-}$ in the CAS(54e,36o) space of Ref.~\cite{LiChan2017}, with $9.41\times10^7$ strings per spin. \FeS{4}{4} errors are quoted against $E_\mathrm{DMRG}=-327.248$\Eh, which lies within the range of the DMRG extrapolations reported in Ref.~\cite{Zhai2026}. That study treats three spin-coupling patterns, the broken-symmetry solutions BS1, BS2 and BS3 (labeled as in Ref.~\cite{Zhai2026}), in which the iron pairs (1,2), (1,3) and (1,4), respectively, couple ferromagnetically. At bond dimension 20,000, the lowest variational DMRG energies of that study lie $+3.27$ (BS1), $+1.15$ (BS2) and $+0.96$\mEh{} (BS3) above $E_\mathrm{DMRG}$. In the spin-adapted DMRG of that study, the BS2 and BS3 starts converge to the same state, which mixes the two patterns and lies below the BS1 state. The extrapolated energies depend on which DMRG variant is used and lie $+1.3$ to $+3.7$ (BS1), $-0.8$ to $+2.5$ (BS2) and $-2.0$ to $-0.5$\mEh{} (BS3) relative to $E_\mathrm{DMRG}$. The reference is therefore uncertain by about $\pm2$\mEh{} and depends on the spin-coupling pattern. For this reason, no \FeS{4}{4} error is called converged.

Coronene: the Hamiltonian of the SqDRIFT study\cite{Piccinelli2025}, in a (24e,24o) $\pi$ space with 2,704,156 strings per spin. We built it from the geometry given there with the cc-pVDZ basis and RHF orbitals, chose the $\pi$ space by atomic valence active space (AVAS) projection\cite{Sayfutyarova2017} onto the carbon $2p_z$ orbitals and expressed the integrals in canonical RHF orbitals. Our RHF, CI singles and doubles (CISD), CCSD and CCSD(T) energies agree within 0.6\mEh{} with the three-decimal values of the SqDRIFT study. Errors are quoted against the FCIQMC energy of that study\cite{Piccinelli2025}, $E_\mathrm{FCIQMC}=-916.290$\Eh. The calculations start from split-localized orbitals of the same $\pi$ space (see below).

Heptacene: the same construction (cc-pVDZ, RHF, AVAS onto carbon $2p_z$, integrals in canonical RHF orbitals) for the (30e,30o) $\pi$ space ($1.55\times10^8$ strings per spin) of an idealized planar geometry with regular hexagons, C--C bonds of 1.40~\AA{} and C--H bonds of 1.08~\AA{}. No energy has been reported for this Hamiltonian: earlier heptacene $\pi$-space calculations use other geometries, bases or orbitals\cite{Hachmann2007,Legeza2025OO,Santona2026VIME,Nakagawa2026QSCIDMRG}. We therefore computed our own reference, $E_\mathrm{DMRG}=-1146.9719410$\Eh{}, with spin-adapted DMRG in block2\cite{Zhai2023block2}. This calculation used Pipek--Mezey localized orbitals\cite{PipekMezey1989} of the same $\pi$ space, in block2's Fiedler ordering. The localization is a rotation within the $\pi$ space: the projector onto the space is unchanged to $10^{-15}$. The core energy of the localized-orbital integrals agrees with that of the canonical integrals to $5\times10^{-8}$\Eh, the level to which the RHF calculation was converged.

The DMRG calculation proceeded in stages of increasing bond dimension. The first stage, at bond dimension 500, started from a random matrix product state and used four sweeps, with noise $10^{-5}$ in the first two. Each later stage continued from the previous state with three sweeps, with noise $10^{-6}$ in the first. The Davidson tolerance was $10^{-8}$. The variational energies at bond dimensions 1,000 and 1,500 agree to $2\times10^{-7}$\Eh, and the largest discarded weight at 1,500 is $2.5\times10^{-9}$. We therefore stopped at bond dimension 1,500 and take its variational energy as $E_\mathrm{DMRG}$. An independent calculation used block2's genetic-algorithm ordering, a different random starting state and no stage at 500: eight sweeps at bond dimension 1,000, then up to four sweeps at each of 2,000 and 3,000. Its energy lies $2\times10^{-7}$\Eh{} above $E_\mathrm{DMRG}$ at bond dimension 1,000 and $3.5\times10^{-8}$\Eh{} below $E_\mathrm{DMRG}$ at both 2,000 and 3,000, where the discarded weights are below $10^{-16}$.

The references of the systems are $E_\mathrm{FCI}$ for \FeS{2}{2}, the published full CI energies for N$_2$ (also written $E_\mathrm{FCI}$), $E_\mathrm{SHCI}$ for Cr$_2$, the FCIQMC energy $E_\mathrm{FCIQMC}$ of the SqDRIFT study for coronene, and $E_\mathrm{DMRG}$ for \FeS{4}{4} and heptacene. Every number in m$E_\mathrm h$ is the signed error $\Delta X$ of a named energy $X$ against the reference of its system, for example $\Delta X=X-E_\mathrm{FCI}$ for \FeS{2}{2}, unless it is called a change, gain or difference between two of our own energies. The energies $X$ are the variational energy $E$, $E+E^{(2)}$ with the Epstein--Nesbet PT2 correction $E^{(2)}$, the spin-projected energy $\EP$, and $\EP+\EtwoP$ with the spin-projected second-order correction $\EtwoP$ of Eq.~(\ref{eq:e2p}). An extrapolated energy is quoted in the same way, as its signed error against the reference of its system. Improvement factors ($N\times$ lower) compare absolute errors $|\Delta X|$. Total energies are given in $E_\mathrm h$.

\subsection*{Starting orbitals and string sets}
\textit{Starting orbitals.} For \FeS{4}{4} the starting orbitals are split-localized natural orbitals of a BS3 unrestricted Hartree--Fock (UHF) solution ($-327.088874$\Eh)\cite{Pulay1988}. These are the natural orbitals of the spin-summed density of that solution, localized separately within the blocks of strongly, partially and weakly occupied orbitals. For \FeS{2}{2} the starting orbitals are constructed analogously. N$_2$ and Cr$_2$ use canonical restricted Hartree--Fock (RHF) orbitals. Coronene and heptacene use split-localized RHF orbitals, in which the occupied and the virtual RHF orbitals are localized separately by the Edmiston--Ruedenberg criterion\cite{Edmiston1963}, so that the RHF determinant is unchanged. This choice of starting orbitals for coronene and heptacene is discussed under Orbital optimization below. All calculations, stand-alone and with PrOSCI, start from these orbitals. The exceptions are the calculations on the published \texttt{ibm\_torino} strings and their comparison in the full CI space, which start from the RHF orbitals of the circuits that produced those strings, and the TrimCI runs started from the localized orbitals of the published TrimCI study (Benchmark protocol).

\textit{Quantum circuits.} Each LUCJ circuit\cite{Motta2023} run in this work has one layer and is built from the unrestricted CCSD amplitudes of a UHF determinant (PySCF\cite{pyscf}, ffsim\cite{ffsim}). The opposite-spin Jastrow matrix is added to the same-spin Jastrow matrix of each spin, so that no gates remain between the spin-up and spin-down registers. For \FeS{4}{4} the Jastrow and orbital-rotation layers act on nine occupied and nine virtual orbitals chosen by a singular-value decomposition of the CCSD amplitudes. Each circuit ends with an orbital rotation that takes the state to the measurement basis.

For the iron--sulfur clusters the UHF determinant is that of a broken-symmetry reference, one for \FeS{2}{2} and six for \FeS{4}{4}. The six \FeS{4}{4} references are UHF solutions started from determinants taken from a $3.45\times10^5$-determinant selected CI state, and they differ in the placement of the extra electrons on the iron sites. They were chosen so that none is related to another by a global spin flip, because spin projection generates the spin-flipped partners. Each of the six references gets its own circuit, and the shots are divided among the six circuits according to the weights of the reference determinants in the selected CI state. For N$_2$, Cr$_2$, coronene and heptacene the UHF determinant is the lowest-energy solution among UHF calculations started from the RHF density and from up to eight spin-broken guesses, each calculation followed through its internal instabilities. Circuit details are given in Supplementary Note~2.

\textit{Hardware.} The LUCJ circuits were run on \texttt{ibm\_phoenix}, an IBM Nighthawk processor with 120 qubits on a square lattice. They were executed with the SamplerV2 primitive, XX dynamical decoupling, measurement twirling and the processor's default repetition delay of 1~$\mu$s. Each circuit was compiled with ffsim's transpiler for square lattices on the qubit layout with the lowest estimated error. The exception is \FeS{4}{4}, whose six circuits all used the layout of the best of them. For \FeS{2}{2}, one circuit on 40 qubits (1,092 controlled-Z gates, two-qubit depth 80) was measured with $10^6$ shots per measurement round, and selection was run to $D=1.1\times10^6$. For \FeS{4}{4}, the six circuits on 72 qubits (2,872--2,897 controlled-Z gates, two-qubit depth 104--108) received $5\times10^6$ shots per round in total, and selection was run to $D=3\times10^6$. For N$_2$ at both bond lengths, Cr$_2$, coronene and heptacene, each Hamiltonian used one circuit, on 52 qubits for N$_2$, 48 for coronene and 60 for Cr$_2$ and heptacene. Each round took $10^6$ shots for N$_2$ and coronene and $5\times10^6$ shots for Cr$_2$ and heptacene, submitted in batches of $10^6$. In round 1, in the starting orbitals, these circuits contain 1,594 and 1,716 controlled-Z gates for N$_2$ at the two bond lengths, 1,772 for coronene, 2,614 for Cr$_2$ and 2,716 for heptacene, at two-qubit depth 98--118. In the optimized orbitals of later rounds, the N$_2$ circuits contain 1,712 and 1,744 controlled-Z gates and the Cr$_2$ circuit 2,628, and the other circuits keep their gate counts. The values of $D$ for these Hamiltonians are given in Table~\ref{tab:quantum}. SqDRIFT circuits were run on the same processor with the same primitive and options, in three measurement rounds per Hamiltonian. The first round was measured in the orbital basis of the first LUCJ round, and each later round in the optimized orbitals of the previous SqDRIFT round. Each SqDRIFT circuit applies to a starting determinant the exponentials of 5 or 10 (in alternate circuits) off-diagonal terms of the Hamiltonian, drawn at random with probabilities proportional to their weights (qDRIFT\cite{Campbell2019}), with a random evolution time. In each round, the scale of this time was chosen among eight values by noise-free simulation of 200 circuits per value, as the value for which the mean probability of leaving the starting determinant is closest to 0.45. In the first round, the starting determinant is the reference determinant of the LUCJ circuits. For \FeS{4}{4}, the first-round circuits instead start from the dominant determinants of the eight heaviest charge distributions over the iron sites in a heat-bath CI state of $3.45\times10^5$ determinants, in proportion to their weights. In later rounds, the circuits start from the 64 determinants of largest weight in the final state of the previous round, in proportion to their weights. The circuits were mapped to qubits by the Jordan--Wigner transformation with the modes reordered to shorten the Pauli strings and transpiled with Qiskit\cite{qiskit} at optimization level 3. Each round received $10^6$ shots in 10,000 circuits (\FeS{2}{2}, N$_2$, coronene) or $5\times10^6$ shots in 50,000 circuits (Cr$_2$, \FeS{4}{4}, heptacene), 100 shots per circuit, with median controlled-Z counts of 40 (\FeS{2}{2}, rounds 2 and 3) to 158 (N$_2$ at 4.2~bohr, round 1). The LUCJ runs used 1,317~s and the SqDRIFT runs 2,739~s of processor time. Each circuit was run once per round, so run-to-run variation of the processor was not assessed. Round-by-round results are in Supplementary Table~10.

\textit{Published counts.} We also used the \texttt{ibm\_torino} counts of Ref.~\cite{RobledoMoreno2025}, taken from that study's public data repository. The counts were converted to occupation strings in that study's RHF orbital basis. The integral files (FCIDUMP format) of the repository reproduce the RHF energies. The resulting strings pass through exactly the same configuration recovery and PrOSCI calculation as our measured strings. On \FeS{2}{2}, PrOSCI on these strings is compared with PrOSCI in the full CI space from the same RHF orbitals and starting determinant, with orbital optimization at the same $D$ as in the measurement rounds.

\textit{Configuration recovery.} Measured strings with the wrong electron number are corrected by the self-consistent configuration recovery of Ref.~\cite{RobledoMoreno2025}, run with a port of qiskit-addon-sqd\cite{qiskitaddonsqd} to graphics processing units (GPUs). In each recovery iteration, individual orbital occupations in the strings with the wrong electron number are flipped with probabilities set by the spin-resolved orbital occupations of the previous solution, and the selection is then repeated with the corrected strings. The iterations stop when the variational energy changes by less than 0.1\mEh{} between successive iterations, or at the latest after six iterations. In each measurement round, recovery is applied to the strings measured in that round, in the orbital basis in which they were measured. The string sets $\Su$ and $\Sd$ of a round then contain, from that round and all earlier rounds, both the measured strings with the correct electron number and the recovered strings.

\textit{Further rounds.} The circuits are measured again when determinants built from the current string sets carry too small a share of the PT2 correction. This share is $f=E^{(2)}_{\mathcal S}/E^{(2)}$, where $E^{(2)}$ is the Epstein--Nesbet correction and $E^{(2)}_{\mathcal S}$ is its part from determinants whose spin-up string lies in $\Su$ and whose spin-down string lies in $\Sd$. The current sets $\Su$ and $\Sd$ hold the measured or recovered strings of all rounds so far, used as occupation strings of the current orbitals (Supplementary Note~3). If $f<0.95$, a further round measures the circuits in the optimized orbitals, up to three rounds in all.

\textit{Calculations compared.} Besides PrOSCI on the measured strings, we run the following calculations. PrOSCI in the full CI space sets $\Su$ and $\Sd$ to all strings of the active space. Dice\cite{Dice,Li2018Dice} runs heat-bath selection\cite{Holmes2016} with semistochastic PT2\cite{Sharma2017}. Its selection threshold $\epsilon_1$ is lowered in steps from $10^{-4}$\Eh{} to $10^{-5}$\Eh{} on \FeS{2}{2} and N$_2$, to $2\times10^{-5}$\Eh{} on Cr$_2$, \FeS{4}{4} and coronene and to $3\times10^{-5}$\Eh{} on heptacene. On every system, the last step holds at least 2.6 times as many determinants as the comparison at equal $D$. Dice's variational convergence threshold is set to $10^{-8}$\Eh{} so that its selection iterations reach the final $\epsilon_1$. In the PT2, the perturbative threshold is $\epsilon_2=10^{-8}$\Eh, and the target statistical error of the stochastic PT2 is $10^{-5}$\Eh, or $5\times10^{-5}$\Eh{} for Cr$_2$, \FeS{4}{4}, coronene and heptacene. Dice's $E+E^{(2)}$ is extrapolated linearly against $E^{(2)}$ over the last three values of $\epsilon_1$. Stand-alone Dice runs in the starting orbitals, without the orbital optimization of heat-bath CI self-consistent field (HCISCF)\cite{Smith2017}. Dice uses the 48 cores of the node's central processing units (CPUs), whereas our code runs its selection, Hamiltonian applications and correction on the eight GPUs. In PrOSCI with Dice selection, Dice reruns its selection in the orbitals of each macroiteration. Dice's wavefunction is truncated to its leading $D$ determinants, and our solver re-diagonalizes the Hamiltonian in these determinants (on the same determinants, our solver's energy reproduces Dice's variational energy to $10^{-10}$\Eh).

TrimCI\cite{Zhang2026TrimCI} (version 0.2.0) runs from the same starting orbitals as stand-alone Dice and applies its default orbital optimization, core-optimized orbitals\cite{ZhangOtten2026COO}. This optimization runs ten cycles of 64 random starts on a 100-determinant core, followed by further orbital rotations while the space grows. TrimCI reports $E+E^{(2)}$. Within PrOSCI, TrimCI's final strings become $\Su$ and $\Sd$, and TrimCI's final determinants are also re-diagonalized with our solver and passed through spin projection and the spin-projected correction. Further settings of Dice and TrimCI are given in Supplementary Note~8.

Product-space SQD is the baseline calculation on our measured strings. After the same configuration recovery as in PrOSCI, it diagonalizes the Hamiltonian in the product space of the $\lfloor\sqrt D\rfloor$ most frequent recovered strings per spin. It is a simplified form of the procedure of Ref.~\cite{RobledoMoreno2025}, without batches or subsampling. Its $D$ counts only those determinants of this product space that the selection of the next subsection can reach from its starting determinant, that is, those with the spatial symmetry of the starting determinant. On the iron--sulfur clusters and the $\pi$ systems, whose localized orbitals are not symmetry-adapted, this $D$ is within 1.2$\times$ of the $D$ of PrOSCI. On N$_2$ and Cr$_2$, only a quarter to an eighth of the determinants of the product space share this symmetry, so product-space SQD runs at 4--8$\times$ smaller $D$ (Table~\ref{tab:quantum}).

\subsection*{Selection restricted to string sets}
Each selection run grows a space $\mathcal V$ of determinants from one starting determinant. For measured data, this is the determinant formed by the most frequent sampled spin-up and spin-down strings. Otherwise, it is the RHF determinant or, for the iron--sulfur clusters, the broken-symmetry determinant of the chosen spin-coupling pattern in the starting orbitals. In each iteration, the GPUs compute the residual $r_a=\sum_bH_{ab}c_b$ for every determinant $a$ outside the current space $\mathcal V$ whose spin-up string lies in $\Su$ and whose spin-down string lies in $\Sd$. Here $c_b$ are the coefficients of the current state in $\mathcal V$. Terms of these sums with $|H_{ab}c_b|$ below a screening threshold are skipped. This threshold starts at $10^{-4}$\Eh{} and is then tightened to a quarter of the smallest $|r_a|$ among the selected determinants, but not below $10^{-7}$\Eh. The determinants with the largest Epstein--Nesbet contributions $|e_a|$, $e_a=r_a^2/(E-H_{aa})$ with $E$ the variational energy of the current state, are added to $\mathcal V$. Each iteration thereby doubles the number of determinants in $\mathcal V$, except the last, which adds only as many determinants as the target $D$ allows. The lowest eigenpair in the enlarged space is then found with the eigensolver PRIMME\cite{Stathopoulos2010}, applied to the distributed Hamiltonian operator of Fulqrum\cite{fulqrum} and started from the eigenvector of the previous iteration. The states of one selection run lie in nested spaces and form the series used for extrapolation (Supplementary Note~4).

\subsection*{Orbital optimization}
With the selected set $\mathcal V$ fixed, Broyden--Fletcher--Goldfarb--Shanno (BFGS) iterations minimize $E(\kappa)=\min_{\mathbf c}\mathbf c^{\mathsf T}H_{\mathcal V}(\kappa)\mathbf c/\mathbf c^{\mathsf T}\mathbf c$ over real antisymmetric orbital rotations $\kappa$, where $H_{\mathcal V}(\kappa)$ is the Hamiltonian matrix in $\mathcal V$ in the rotated orbitals. The analytic gradient is obtained from the one- and two-body reduced density matrices\cite{Yao2021}, and the eigenproblem that defines $E(\kappa)$ is re-solved at every BFGS iteration. The BFGS iterations stop after three consecutive iterations that each lower $E$ by less than $10^{-5}$\Eh. Selection is then repeated in the new orbitals. Selection and orbital optimization together form one macroiteration, and the macroiterations stop when a macroiteration lowers $E$ by less than 0.1\mEh. The macroiteration with the lowest $E$ is kept. Outside the measurement rounds, the orbitals are optimized first at $D/4$ and then at $D$, which on \FeS{4}{4} lowers $\Delta E$ by 0.14\mEh{} relative to optimization at $D$ alone (Supplementary Table~6). In the measurement rounds, the orbitals are optimized at $D$, starting from the state of the last iteration of configuration recovery.

The number of macroiterations is limited to 10 to 14 outside the measurement rounds (40 for coronene and heptacene), to 10 in each measurement round, and to 40 for a run continued from its last state. Every reported optimization met the 0.1\mEh{} stopping criterion within its limit, except two heptacene measurement rounds, which reached the limit of 10 macroiterations and were continued until they met the criterion (Supplementary Table~10). To test the 0.1\mEh{} stopping criterion, we repeated the optimization with a 10$\times$ smaller threshold (0.01\mEh). The tighter threshold lowers $\Delta E$ by only 0.03\mEh{} on N$_2$ and 0.02\mEh{} on \FeS{2}{2} and changes $\Delta(\EP+\EtwoP)$ by at most 0.003\mEh. The optimization is therefore converged under the 0.1\mEh{} criterion. The orbital optimization, however, finds a local minimum, and which minimum it finds depends on the starting orbitals. Started from TrimCI's final orbitals, the same optimization settles in a lower minimum on N$_2$ and \FeS{2}{2} ($\Delta E=0.88$ against 1.23\mEh{} on \FeS{2}{2}), in line with the lower variational energies of TrimCI on these two systems.

The dependence on the starting orbitals noted above is also seen for the two $\pi$ systems, coronene and heptacene. From canonical RHF orbitals, their optimization ends with about twice the variational error that it reaches from split-localized RHF orbitals ($\Delta E=12.3$ instead of 6.7\mEh{} on coronene and 41.4 instead of 21.8\mEh{} on heptacene, at the $D$ of Table~\ref{tab:steps}). This is why these two systems start from split-localized orbitals. The minimum reached can also depend on the path the optimization takes. On heptacene, the calculation on sampled strings of Table~\ref{tab:quantum} and the calculation in the full CI space of the same table started from the same orbitals and the same determinant. The calculation on sampled strings, however, ended in orbitals in which a single selection in the full CI space at $D=10^6$ gives $\Delta E=19.7$\mEh. The variational energy of this selection lies 2.2\mEh{} below that of the calculation in the full CI space of Table~\ref{tab:quantum} and 2.1\mEh{} below that of the heptacene calculation of Table~\ref{tab:steps}. Every calculation is variational, so a lower energy is the better approximation. We nevertheless report each calculation as run and do not transfer orbitals between calculations.

\subsection*{Spin projection}
Let $\psi=\sum_bc_b|b\rangle$ be the normalized selected state and $\hat P_S$ the L\"owdin projector onto total spin $S$. Because $\hat S^2$ conserves orbital occupations, $\hat P_S$ couples only determinants of the same spatial configuration $K$, the pattern of empty, singly and doubly occupied orbitals. The weight $w=\langle\psi|\hat P_S|\psi\rangle$ and the numerator $\langle\psi|\hat H\hat P_S|\psi\rangle$ of $\EP$ are therefore evaluated configuration by configuration. For the weight,
\begin{equation*}
\langle\psi|\hat P_S|\psi\rangle=\sum_K\sum_{b,b'\in K}c_bc_{b'}\langle b|\hat P_S|b'\rangle,
\end{equation*}
where the matrix elements $\langle b|\hat P_S|b'\rangle$ of the L\"owdin projector\cite{Lowdin1955} are the Sanibel coefficients\cite{Manne1966}. These coefficients depend only on the number of open shells (singly occupied orbitals) of $K$ and on the number of open shells that carry the same spin in $b$ and $b'$. We compute them for any $S$ and any $z$ component $M_S$ of the total spin from two Clebsch--Gordan coefficients (Supplementary Note~5).

PrOSCI projects after variation: the coefficients $c_b$ are optimized for $\psi$, not for the spin-projected state. To estimate what projection after variation leaves out, we also optimized the coefficients of the spin-projected state in the same space (variation after projection). With 15 Hamiltonian applications, variation after projection lowers $\EP$ of \FeS{2}{2} states by a further 0.13--0.15\mEh{} relative to projection after variation. The lowering amounts to most of the remaining error in $\EP$ against $E_\mathrm{FCI}$. Two-point extrapolations of the spin-projected energy, however, lie $+0.013$\mEh{} (projection after variation) and $-0.002$\mEh{} (variation after projection) from $E_\mathrm{FCI}$ (Supplementary Note~6).

\subsection*{Spin-projected second-order correction}
As in the previous subsection, $\psi$ is the normalized selected state. We write $\hat P\equiv\hat P_S$ for the L\"owdin projector onto total spin $S$ in the sector $M_S=(N_\uparrow-N_\downarrow)/2$, where $N_\uparrow$ and $N_\downarrow$ are the numbers of spin-up and spin-down electrons. We assume that the weight is positive, $w=\langle\psi|\hat P|\psi\rangle>0$, and define the normalized spin-projected state $\Phi=\hat P\psi/\sqrt w$. Because $[\hat H,\hat P]=0$ and $\hat P^2=\hat P$, the spin-projected energy is the Rayleigh quotient of $\Phi$, $\EP=\langle\psi|\hat H\hat P|\psi\rangle/w=\langle\Phi|\hat H|\Phi\rangle$. Let $\hat\Pi_K$ project onto the determinants of spatial configuration $K$. Since $\hat S^2$ conserves orbital occupations, $[\hat P,\hat\Pi_K]=0$. Let further $\tilde\sigma=(\hat H-\EP)\psi$ and $N_K=\langle\tilde\sigma|\hat\Pi_K\hat P\hat\Pi_K|\tilde\sigma\rangle= \|\hat P\hat\Pi_K\tilde\sigma\|^2\ge0$. In terms of these quantities, $\EtwoP$ and $\sigma_\mathrm P^2$ are defined by Eq.~(\ref{eq:e2p}), with the sums running over all configurations $K$.

The denominators of $\EtwoP$ contain the mean diagonal energy of the spin-$S$ functions of $K$, $E_{S,K}=\mathrm{Tr}(\hat P\hat\Pi_K\hat H)/\mathrm{Tr}(\hat P\hat\Pi_K)$. Let $K$ have $n$ open shells, and let $\hat{\bm s}_p$ be the spin operator of open shell $p$. Averaged over the spin-$S$ functions of $K$, $\langle\hat{\bm s}_p\cdot\hat{\bm s}_q\rangle=[S(S+1)-3n/4]/[n(n-1)]$ for every pair of open shells, so
\begin{equation}
E_{S,K}=E_\mathrm{sf}(K)-\frac{n(n-4)+4S(S+1)}{2n(n-1)}\sum_{p<q\in\mathrm{open}}X_{pq},
\end{equation}
where $E_\mathrm{sf}$ is the diagonal energy without open-shell exchange and $X_{pq}=v_{pqqp}$ is the exchange integral, with $v_{pqrs}=\langle pq|rs\rangle$ the two-electron integrals in physicists' notation. For $S=0$ the coefficient of the exchange sum is $(n-4)/[2(n-1)]$. For $S=n/2$, including $n=2$, $S=1$, it is 1. For $n<2$ the exchange sum is empty and $E_{S,K}=E_\mathrm{sf}(K)$. We checked the closed form for $E_{S,K}$ against $\mathrm{Tr}(\hat P\hat H)/\mathrm{Tr}(\hat P)$ for $S\le2$ and $|M_S|\le1$ and found agreement to within $7\times10^{-15}$\Eh{}.

\textit{Properties.} (i) The projectors $\hat\Pi_K$ are complete and mutually orthogonal and, as shown above, commute with $\hat P$. Since $[\hat H,\hat P]=0$, also $\hat P\tilde\sigma=(\hat H-\EP)\hat P\psi$. Hence the sum over configurations collapses, and $\sigma_\mathrm P^2=\|(\hat H-\EP)\Phi\|^2= \langle\Phi|\hat H^2|\Phi\rangle-\EP^2$ is the energy variance of $\Phi$, which vanishes if and only if $\Phi$ is an eigenstate. (ii) If every denominator with $N_K>0$ is negative, all terms of $\EtwoP$ have the same sign. Then $\EtwoP=0$ if and only if every $N_K=0$, which by (i) holds if and only if $\Phi$ is an eigenstate. A sufficient condition for negative denominators is $\EP<\min_KE_{S,K}$. Over all states of each series, the largest (least negative) denominator with $N_K>0$, $\delta_{\max}=\max_{K:N_K>0}(\EP-E_{S,K})$, is $-0.438$ and $-0.425$ (\FeS{2}{2}, $S=0$ and $S=1$), $-0.326$ and $-0.573$ (N$_2$ at 2.118 and 4.2~bohr), $-0.804$ (Cr$_2$), $-0.813$, $-0.810$ and $-0.797$ (\FeS{4}{4} BS1--BS3), $-0.260$ (coronene) and $-0.343$\Eh{} (heptacene). All of these values are negative, so every denominator with $N_K>0$ is negative for every state of these series. The largest denominator is set by the configurations of lowest mean diagonal energy $E_{S,K}$, so each $\delta_{\max}$ is approximately the correlation energy measured from the leading configuration. In magnitude, each $\delta_{\max}$ is far larger than any change of $\EP$ along a series.

(iii) For a spin-pure Ritz vector ($\hat P\psi=\psi$, with $\psi$ an eigenvector of $\hat H$ in the space of the selected determinants), $\tilde\sigma$ vanishes on the selected determinants. In this case $\EtwoP$ differs from the Epstein--Nesbet correction only in its denominators, which contain the configuration averages $E_{S,K}$ instead of the determinant diagonal elements $H_{aa}$. In general, however, a spin-projected selected state is not a Ritz vector of the determinant space that supports it. With $E$ the variational energy of $\psi$ and $c_b$ its coefficient on selected determinant $b$, $\tilde\sigma_b=(E-\EP)c_b$ on the selected determinants, which is nonzero whenever spin projection changes the energy. Taken alone, this component lies along $\Phi$ after spin projection and contributes at most $(E-\EP)^2/\min_K|\EP-E_{S,K}|$ to $\EtwoP$. This bound is 0.003\mEh{} on \FeS{2}{2} and 0.0005\mEh{} on Cr$_2$ at the $D$ of Table~\ref{tab:steps}. Most of the contribution of the selected configurations to $\EtwoP$ comes instead from the ordinary residual on their unselected determinants. The external-only correction $E^{(2)}_\mathrm{P,ext}$, restricted to configurations without a selected determinant, omits both parts: the component on the selected determinants and the residual on the unselected determinants of selected configurations. This correction still vanishes when $\Phi$ is an eigenstate, but it can also vanish when $\Phi$ is not one, so it lacks the converse direction of property (ii). (iv) The resolvent $\sum_K\hat\Pi_K/(\EP-E_{S,K})$ is not projected onto the complement of $\Phi$. Property (ii) does not require this projection.

\textit{Special cases.} If $\Phi$ is a closed-shell single determinant, or is the only spin-$S$ function of its configuration $K$, then $N_K=0$ and $\EP=E_{S,K}$. The term of $K$ then has a zero numerator over a zero denominator, and such a term is set to zero. A nonzero $N_K$ over a zero denominator, by contrast, is reported as a divergence. If $\psi$ is an open-shell single determinant, the determinant-based Epstein--Nesbet correction $E^{(2)}$ diverges, because the term of the determinant's spin-flip partner has a zero denominator, whereas $\EtwoP$ stays finite (Supplementary Note~7).

\textit{Evaluation.} $\Phi$ is never stored: on \FeS{4}{4} it spans 7,000--19,000$\times$ as many determinants as $\psi$ ($3.8\times10^{10}$ at $D=3\times10^6$, Supplementary Fig.~1). Instead, all quantities are evaluated from $\psi$ and its configurations. The weight $w$ and the spin-projected energy $\EP$ are evaluated exactly, without screening. The components of $\tilde\sigma$ on selected (internal) determinants $b$ are also exact, $(H_{\mathcal V}\mathbf c)_b-\EP c_b$, where $\mathbf c$ holds the coefficients of $\psi$ and $H_{\mathcal V}$ is the Hamiltonian matrix on the selected determinants. The components on unselected (external) determinants $a$ come from the residual of the final state, recomputed with the selection kernel. This kernel keeps only terms with $|H_{ab}c_b|\ge\epsilon$, where $\epsilon=0$ for \FeS{2}{2} and N$_2$, and $\epsilon=10^{-7}$\Eh{} for Cr$_2$, \FeS{4}{4}, coronene and heptacene. Each configuration $K$ is assigned to one GPU by a hash of its occupation pattern, and each component of $\tilde\sigma$ is sent to the GPU that owns its configuration. That GPU evaluates $N_K$ as a sum over pairs of determinants of $K$, weighted by Sanibel coefficients. No linear system is solved.

Properties (i)--(iii) hold for the unscreened sum ($\epsilon=0$). For $\epsilon>0$ the external components are truncated, and the following tests measure the effect. Halving $\epsilon$ to $5\times10^{-8}$\Eh{} changes the extrapolated energy of Cr$_2$ by 0.005\mEh{} and the extrapolated energies of \FeS{4}{4} by $-0.18$ to $-0.20$\mEh. For \FeS{4}{4}, a third value, $2.5\times10^{-8}$\Eh, applied to the two smaller of the last three states, shows the changes shrinking geometrically, and the $\epsilon\to0$ limit of the extrapolated energy lies 0.23--0.27\mEh{} ($\pm0.1$\mEh) below its value at $\epsilon=10^{-7}$\Eh.

The evaluation agrees with full-space evaluations to $10^{-14}$\Eh{} in a (6e,6o) model, for four combinations of $S$ and $M_S$, and to $2.4\times10^{-17}$\Eh{} for \FeS{2}{2} states. For exact eigenstates the evaluation gives $\EtwoP=0$ to $4\times10^{-16}$\Eh. It also agrees with a full-space PySCF evaluation on N$_2$/6-31G that shares no code with our implementation: $w$, $\EP$, $\sigma_\mathrm P^2$, $\EtwoP$ and $\delta_{\max}$ agree within a relative difference of $3\times10^{-13}$ for four states (Supplementary Table~8).

\subsection*{Series, extrapolation and convergence test}
For each final orbital basis, the states of one selection run form a series. Each state is spin-projected and corrected, and $\EP$ is fitted linearly against $|\EtwoP|$ over the last three states (three-point fit) and over the last five (five-point fit). The extrapolated energy of a fit is its value at zero correction, and the reported extrapolated energy is that of the three-point fit. A series passes the convergence test when (i) the last local slopes $d\EP/d|\EtwoP|$ agree within 5\%, (ii) the extrapolated energies of the three- and five-point fits agree within 0.2\mEh{} and (iii) the extrapolated energy of the three-point fit changes by less than 0.05\mEh{} per doubling of $D$.

If a series does not pass, the selection run continues to double $D$, up to a largest $D$ set by the resources of one node. For \FeS{4}{4} this limit is $4.8\times10^7$ determinants, the largest $D$ at which the Hamiltonian fits in the memory of the node's eight GPUs. For heptacene the limit is $4\times10^6$, set by the cost of spin projection with the spin-projected correction. Series that reach this largest $D$ without passing are reported as not converged, together with the change of the extrapolated energy of their three-point fit at the last doubling (Table~\ref{tab:steps}). One \FeS{4}{4} series (BS2) was extended to $9.6\times10^7$ determinants with the Hamiltonian held in host memory (Implementation and validation). This extension moved the extrapolated energy of its three-point fit by $+0.10$\mEh. On \FeS{4}{4}, two of the three series from different broken-symmetry determinants passed the test at $3\times10^6$ determinants, but the extrapolated energies of their three-point fits rose by about 0.5\mEh{} at larger $D$ (Supplementary Table~11).

To test the extrapolation where $E_\mathrm{FCI}$ or accurate published energies are known (Fig.~\ref{fig:pt2}b,c), each series is also fitted over four windows chosen without using these energies: its first three, first four, last three and all states. The same series are also fitted with competing forms: $E$ against $E^{(2)}$, $\EP$ against the external-only correction, renormalized PT2\cite{Garniron2019} applied to $\EP$, $\EP$ against $\sigma_\mathrm P^2$\cite{Kashima2001}, $\EP=E_\infty+a\exp(-b\ln^2D)$\cite{Kumar2026} and $\EP=E_\infty+aD^{-\alpha}$, with fit parameters $E_\infty$, $a$, $b$ and $\alpha$ (Supplementary Table~5).

\subsection*{Benchmark protocol}
All calculations are compared at equal $D$. The exceptions are stand-alone Dice, which is compared at the value of its selection threshold $\epsilon_1$ whose $D$ is nearest to that common $D$, and product-space SQD, whose $D$ is set by its product space. The calculations all ran on nodes of one type, each with 48 cores, eight V100-32GB GPUs and 628~GB of memory. The cost of a calculation is its total wall time up to its final energy estimate, given in node-hours of these nodes (Supplementary Table~1). Processor time on the quantum computer is listed separately.

\begin{figure}[p]
\centering
\includegraphics[width=\textwidth]{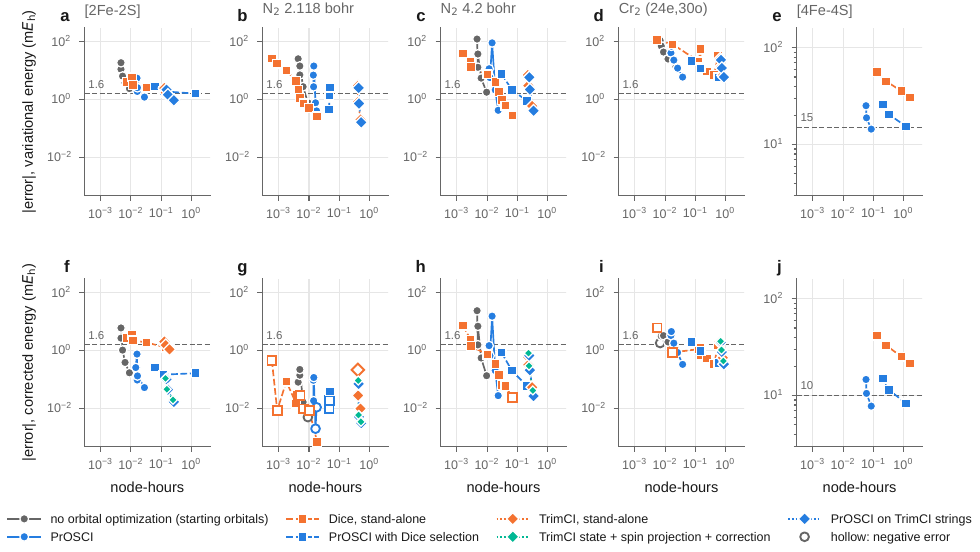}
\caption{\textbf{Cost to a fixed error.} Absolute error in the variational energy (\textbf{a--e}) and in the corrected energy (\textbf{f--j}) against the most accurate energy of each system (Table~\ref{tab:steps}), plotted versus wall time in node-hours. Columns: \FeS{2}{2} (\textbf{a, f}), N$_2$ at 2.118~bohr (\textbf{b, g}) and 4.2~bohr (\textbf{c, h}), Cr$_2$ (\textbf{d, i}) and \FeS{4}{4} (\textbf{e, j}). Coronene and heptacene are not included, because only PrOSCI and stand-alone Dice were run on them (Fig.~\ref{fig:engines}f,g). The wall time is the time that each point needs on one node (48 cores and eight V100 GPUs), and each curve follows one calculation over a series of sizes. Stand-alone Dice uses the node's CPU cores and our code uses its GPUs (Methods). Color gives the calculation: stand-alone calculation (orange), PrOSCI (blue) and PrOSCI without orbital optimization (gray). Green marks TrimCI's state after spin projection and the spin-projected correction, which is shown only for the corrected energy. Marker and line style give the selection criterion or string set: full CI space (circles), Dice's heat-bath selection (squares) and TrimCI's state or strings (diamonds). The corrected energy is $\EP+\EtwoP$ for the PrOSCI curves and the green curves, and the code's own $E+E^{(2)}$ for the stand-alone curves. Dashed horizontal lines mark the error thresholds of Supplementary Table~12. They are 1.6\mEh{} (chemical accuracy) in \textbf{a--d} and \textbf{f--i}, 15\mEh{} for the variational energy $E$ of \FeS{4}{4} (\textbf{e}) and 10\mEh{} for the corrected energy of \FeS{4}{4} (\textbf{j}). Hollow markers denote negative errors. On \FeS{4}{4}, the calculation without orbital optimization and the three TrimCI calculations were not run at a series of sizes and have no curve. These calculations all remain above both \FeS{4}{4} thresholds (Fig.~\ref{fig:engines}b). The calculation without orbital optimization stays above them up to $4.8\times10^7$ determinants ($\Delta E=19.5$\mEh{} and $\Delta(\EP+\EtwoP)=11.6$\mEh{} there), and the three TrimCI calculations stay above them at $3\times10^6$ determinants.}
\label{fig:cost}
\end{figure}

\textit{Cost to a fixed error.} Besides the comparison at equal $D$, each calculation was run at a series of sizes. PrOSCI and the same calculation without orbital optimization were run at $D$, $D/4$, $D/16$, $D/64$ and $D/256$. On \FeS{4}{4}, PrOSCI was run at $D$, $D/4$ and $D/16$, and the calculation without orbital optimization and the TrimCI calculations are not part of this comparison (Fig.~\ref{fig:cost}). TrimCI was run at $D/4$ and $D/16$, with its first phase limited to the final size of the run, since by default this phase grows to $10^6$ determinants whatever the final size. PrOSCI with Dice selection was run at $D/4$ and $D/16$, and stand-alone Dice at its sequence of thresholds $\epsilon_1$, which on N$_2$ and Cr$_2$ was extended to larger thresholds, from $2\times10^{-3}$\Eh. Each point is assigned the wall time that its energy needs on its own. A stand-alone Dice point is assigned the wall time of one Dice run, which includes its stochastic PT2. A Dice extrapolation uses three consecutive thresholds $\epsilon_1$ and is assigned the sum of the three run times. A TrimCI point is assigned the wall time of the TrimCI run. When the calculation also spin-projects and corrects the TrimCI state, or runs PrOSCI on the TrimCI strings, the wall time of that step is added. A PrOSCI point is assigned the wall time of the orbital optimization (all macroiterations, including their selections) with the subsequent spin projection and spin-projected correction. An extrapolated PrOSCI energy is in addition assigned the wall time of the series it is fitted to.

From these points, the cost to reach an error threshold is the wall time assigned to the smallest point from which every larger point of the same calculation stays within the threshold. This rule keeps a point whose error crosses zero by chance at a small size from setting the cost. When the smallest point tried already lies within the threshold, the cost is an upper bound. The thresholds on the errors of the variational and corrected energies are 1.6\mEh{} for \FeS{2}{2}, N$_2$ at both bond lengths and Cr$_2$. No calculation on \FeS{4}{4} reaches an error within 1.6\mEh{}, so there the thresholds are 15\mEh{} on the error in the variational energy and 10\mEh{} on that in the corrected energy.

\textit{Nodes.} The calculations of Fig.~\ref{fig:cost} ran on two nodes of the same type. TrimCI ran on all 48 cores. Its multi-start phase ran as eight worker processes of six threads each, and its expansion phases ran with 48 threads. Timings of the GPU calculations agree between the two nodes within 2\%, and those of TrimCI and Dice within 20\%.

\textit{Reproduction of published results.} Before the comparison, we reproduced results reported for each competing code (Supplementary Table~9). For TrimCI, we used the \FeS{4}{4} Hamiltonian of Ref.~\cite{Zhang2026TrimCI} at 1,006 and 13,625 determinants with three seeds, and the reported energies lie inside the spread over our three seeds. For Dice, the extrapolated energy of Cr$_2$ differs from the published SHCI energy by $-0.030$\mEh{}, and the extrapolated energies of N$_2$ at 2.118 and 4.2~bohr differ from the published full CI energies by $+0.005$ and $-0.049$\mEh. On the \FeS{4}{4} Hamiltonian studied here, published TrimCI runs with core-optimized orbitals, started from localized orbitals, reach $\Delta E=19.87$ and $\Delta(E+E^{(2)})=13.64$\mEh{} at $10^6$ determinants\cite{ZhangOtten2026COO}. We therefore also ran stand-alone TrimCI on \FeS{4}{4} from the same localized orbitals at $3\times10^6$ determinants (0.79 node-hours). This run reaches $\Delta E=15.42$ and $\Delta(E+E^{(2)})=11.06$\mEh, whereas stand-alone TrimCI from the common starting orbitals reaches $\Delta E=20.87$ and $\Delta(E+E^{(2)})=15.3$\mEh. PrOSCI at the same size reaches $\Delta E=14.5$ and $\Delta(\EP+\EtwoP)=7.8$\mEh. Passing the TrimCI state from the localized orbitals through spin projection and the spin-projected correction gives $\Delta(\EP+\EtwoP)=8.45$\mEh, and PrOSCI on the strings of that state reaches $\Delta E=14.37$ and $\Delta(\EP+\EtwoP)=7.75$\mEh.

\textit{Sensitivity to settings.} Supplementary Table~6 reports the sensitivity of the results to the chosen thresholds, seeds and fit windows. The following bounds do not cover the spin-coupling pattern of the starting determinant or, on \FeS{4}{4}, the screening threshold and the largest $D$. Changing any one of the other settings from its chosen value shifts the variational energies by at most 0.14\mEh{}, except the configuration-recovery seed on \FeS{2}{2}, which shifts them by up to 0.15\mEh. The spin-projected and the extrapolated energies shift by at most 0.11\mEh{} each.

\subsection*{Implementation and validation}
Our implementation runs one process of the message-passing interface (MPI) on each GPU. Within an orbital basis, the Hamiltonian matrix in the selected space is built once, held on the GPUs and extended as the space grows. For $D\approx10^8$ the matrix is instead held in host memory and copied to the GPUs in 16 slices. The residual kernel that drives selection also supplies the external part of the spin-projected correction. The connected-string lists are generated and merged on the GPUs as well. On one node, the largest calculation, $9.6\times10^7$ determinants of \FeS{4}{4}, takes 9~min for selection and 2.4~min for spin projection and the spin-projected correction.

The connected-string lists generated on the GPUs are bitwise identical to those of Fulqrum's CPU implementation. Residuals computed on the GPUs agree with a CPU computation of the residual to $2\times10^{-18}$\Eh. The energy evaluated from the density matrices agrees with the eigenvalue of the Hamiltonian matrix to $6\times10^{-14}$\Eh, and the analytic orbital gradient agrees with finite differences to a relative deviation of $3\times10^{-7}$. Configuration recovery on the GPUs reproduces the exactly enumerated distribution of recovered strings, with total-variation distances of 0.0003--0.0020 for $10^6$ samples. The spin-projected energy agrees with that from exact application of $\hat P_0$ in the full CI space of \FeS{2}{2} to $10^{-7}$\Eh. Details of the implementation and of these tests are in Supplementary Note~1.


\section*{Data availability}
Measured bitstring counts with IBM job identifiers, FCIDUMP files, selected states, series and fits, and the data behind every figure and table are deposited at Zenodo (DOI 10.5281/zenodo.25339478, \url{https://doi.org/10.5281/zenodo.25339478}).

\section*{Code availability}
The PrOSCI code (configuration recovery, selection restricted to string pools, orbital optimization, spin projection, spin-projected second-order correction and extrapolation, on GPUs) is released under the Apache License 2.0 at \url{https://github.com/matrixlabiisc/PrOSCI} (version 1.4, tag \texttt{v1.4}). The release includes the tested package versions and an installation script, unit tests, and a worked example on the measured \FeS{2}{2} bitstrings with its expected output. It builds on Fulqrum\cite{fulqrum}.

\section*{Acknowledgements}
The research used the quantum computers \texttt{ibm\_kingston} and \texttt{ibm\_phoenix} for our experiments. P.M and N.K acknowledges the funding support from the National Quantum Mission, an initiative of the Department of Science and Technology, India.  The support provided by the foundation of QC Innovation (FQCI), DST-NQM T-hub at IISc, in facilitating this project is also acknowledged. P.M acknowledges the financial support from IBM through IISc-IBM Frontier Computing Lab hosted at IISc and financial support from the Google India Research Award 2023 and ARG MATRICS (Grant No: ANRF/ARGM/2025/002824/TS) from Anusandhan National Research Foundation (ANRF) during the course of this work. The
authors acknowledge the use of AI tools (Claude and Google Antigravity) for software development, running and monitoring the calculations, data analysis and proofreading for text rewriting to improve flow. After using these tools, the authors reviewed and edited the content as needed and take full responsibility for the content of the manuscript.



\section*{Figures}

\clearpage
\bibliographystyle{naturemag}
\bibliography{refs}

\begin{thebibliography}{10}
\expandafter\ifx\csname url\endcsname\relax
  \def\url#1{\texttt{#1}}\fi
\expandafter\ifx\csname urlprefix\endcsname\relax\def\urlprefix{URL }\fi
\providecommand{\bibinfo}[2]{#2}
\providecommand{\eprint}[2][]{\url{#2}}

\bibitem{Sharma2014}
\bibinfo{author}{Sharma, S.}, \bibinfo{author}{Sivalingam, K.}, \bibinfo{author}{Neese, F.} \& \bibinfo{author}{Chan, G. K.-L.}
\newblock \bibinfo{title}{Low-energy spectrum of iron--sulfur clusters directly from many-particle quantum mechanics}.
\newblock \emph{\bibinfo{journal}{Nat. Chem.}} \textbf{\bibinfo{volume}{6}}, \bibinfo{pages}{927--933} (\bibinfo{year}{2014}).

\bibitem{OlivaresAmaya2015}
\bibinfo{author}{Olivares-Amaya, R.} \emph{et~al.}
\newblock \bibinfo{title}{The ab-initio density matrix renormalization group in practice}.
\newblock \emph{\bibinfo{journal}{J. Chem. Phys.}} \textbf{\bibinfo{volume}{142}}, \bibinfo{pages}{034102} (\bibinfo{year}{2015}).

\bibitem{Zhai2026}
\bibinfo{author}{Zhai, H.} \emph{et~al.}
\newblock \bibinfo{title}{Classical quantum chemical solution of the {FeMo}-cofactor model to chemical accuracy and its implications}.
\newblock \emph{\bibinfo{journal}{Sci. Adv.}} \textbf{\bibinfo{volume}{12}}, \bibinfo{pages}{eaeg7106} (\bibinfo{year}{2026}).
\newblock \eprint{2601.04621}.

\bibitem{Booth2009}
\bibinfo{author}{Booth, G.~H.}, \bibinfo{author}{Thom, A. J.~W.} \& \bibinfo{author}{Alavi, A.}
\newblock \bibinfo{title}{Fermion {M}onte {C}arlo without fixed nodes: a game of life, death, and annihilation in {S}later determinant space}.
\newblock \emph{\bibinfo{journal}{J. Chem. Phys.}} \textbf{\bibinfo{volume}{131}}, \bibinfo{pages}{054106} (\bibinfo{year}{2009}).

\bibitem{Cleland2012}
\bibinfo{author}{Cleland, D.}, \bibinfo{author}{Booth, G.~H.}, \bibinfo{author}{Overy, C.} \& \bibinfo{author}{Alavi, A.}
\newblock \bibinfo{title}{Taming the first-row diatomics: A full configuration interaction quantum {M}onte {C}arlo study}.
\newblock \emph{\bibinfo{journal}{J. Chem. Theory Comput.}} \textbf{\bibinfo{volume}{8}}, \bibinfo{pages}{4138--4152} (\bibinfo{year}{2012}).

\bibitem{Eriksen2020}
\bibinfo{author}{Eriksen, J.~J.} \emph{et~al.}
\newblock \bibinfo{title}{The ground state electronic energy of benzene}.
\newblock \emph{\bibinfo{journal}{J. Phys. Chem. Lett.}} \textbf{\bibinfo{volume}{11}}, \bibinfo{pages}{8922--8929} (\bibinfo{year}{2020}).

\bibitem{Tubman2016}
\bibinfo{author}{Tubman, N.~M.}, \bibinfo{author}{Lee, J.}, \bibinfo{author}{Takeshita, T.~Y.}, \bibinfo{author}{Head-Gordon, M.} \& \bibinfo{author}{Whaley, K.~B.}
\newblock \bibinfo{title}{A deterministic alternative to the full configuration interaction quantum {M}onte {C}arlo method}.
\newblock \emph{\bibinfo{journal}{J. Chem. Phys.}} \textbf{\bibinfo{volume}{145}}, \bibinfo{pages}{044112} (\bibinfo{year}{2016}).

\bibitem{Smith2017}
\bibinfo{author}{Smith, J. E.~T.}, \bibinfo{author}{Mussard, B.}, \bibinfo{author}{Holmes, A.~A.} \& \bibinfo{author}{Sharma, S.}
\newblock \bibinfo{title}{Cheap and near exact {CASSCF} with large active spaces}.
\newblock \emph{\bibinfo{journal}{J. Chem. Theory Comput.}} \textbf{\bibinfo{volume}{13}}, \bibinfo{pages}{5468--5478} (\bibinfo{year}{2017}).

\bibitem{Levine2020}
\bibinfo{author}{Levine, D.~S.} \emph{et~al.}
\newblock \bibinfo{title}{{CASSCF} with extremely large active spaces using the adaptive sampling configuration interaction method}.
\newblock \emph{\bibinfo{journal}{J. Chem. Theory Comput.}} \textbf{\bibinfo{volume}{16}}, \bibinfo{pages}{2340--2354} (\bibinfo{year}{2020}).

\bibitem{Kanno2026}
\bibinfo{author}{Kanno, K.} \emph{et~al.}
\newblock \bibinfo{title}{Quantum-selected configuration interaction: Classical diagonalization of {H}amiltonians in subspaces selected by quantum computers}.
\newblock \emph{\bibinfo{journal}{Phys. Rev. Res.}} \textbf{\bibinfo{volume}{8}}, \bibinfo{pages}{023268} (\bibinfo{year}{2026}).

\bibitem{RobledoMoreno2025}
\bibinfo{author}{Robledo-Moreno, J.} \emph{et~al.}
\newblock \bibinfo{title}{Chemistry beyond the scale of exact diagonalization on a quantum-centric supercomputer}.
\newblock \emph{\bibinfo{journal}{Sci. Adv.}} \textbf{\bibinfo{volume}{11}}, \bibinfo{pages}{eadu9991} (\bibinfo{year}{2025}).

\bibitem{Yu2025SKQD}
\bibinfo{author}{Yu, J.} \emph{et~al.}
\newblock \bibinfo{title}{Quantum-centric algorithm for sample-based {K}rylov diagonalization} (\bibinfo{year}{2025}).
\newblock \eprint{2501.09702}.

\bibitem{Piccinelli2025}
\bibinfo{author}{Piccinelli, S.} \emph{et~al.}
\newblock \bibinfo{title}{Quantum chemistry with provable convergence via randomized sample-based {K}rylov quantum diagonalization} (\bibinfo{year}{2025}).
\newblock \eprint{2508.02578}.

\bibitem{Reinholdt2025}
\bibinfo{author}{Reinholdt, P.} \emph{et~al.}
\newblock \bibinfo{title}{Critical limitations in quantum-selected configuration interaction methods}.
\newblock \emph{\bibinfo{journal}{J. Chem. Theory Comput.}} \textbf{\bibinfo{volume}{21}}, \bibinfo{pages}{6811--6822} (\bibinfo{year}{2025}).

\bibitem{Zhang2026TrimCI}
\bibinfo{author}{Zhang, H.} \& \bibinfo{author}{Otten, M.}
\newblock \bibinfo{title}{An auto-initializing algorithm to determine electronic ground states from random {S}later determinants}.
\newblock \emph{\bibinfo{journal}{Nat. Commun.}} \textbf{\bibinfo{volume}{17}}, \bibinfo{pages}{11225} (\bibinfo{year}{2026}).
\newblock \eprint{2511.14734}.

\bibitem{Weaving2025}
\bibinfo{author}{Weaving, T.}, \bibinfo{author}{Mingare, A.}, \bibinfo{author}{Ralli, A.} \& \bibinfo{author}{Coveney, P.~V.}
\newblock \bibinfo{title}{Selected configuration interaction using time-evolved population statistics}.
\newblock \emph{\bibinfo{journal}{J. Chem. Theory Comput.}} \textbf{\bibinfo{volume}{22}}, \bibinfo{pages}{4315--4328} (\bibinfo{year}{2026}).
\newblock \eprint{2509.02525}.

\bibitem{Huron1973}
\bibinfo{author}{Huron, B.}, \bibinfo{author}{Malrieu, J.~P.} \& \bibinfo{author}{Rancurel, P.}
\newblock \bibinfo{title}{Iterative perturbation calculations of ground and excited state energies from multiconfigurational zeroth-order wavefunctions}.
\newblock \emph{\bibinfo{journal}{J. Chem. Phys.}} \textbf{\bibinfo{volume}{58}}, \bibinfo{pages}{5745--5759} (\bibinfo{year}{1973}).

\bibitem{Holmes2016}
\bibinfo{author}{Holmes, A.~A.}, \bibinfo{author}{Tubman, N.~M.} \& \bibinfo{author}{Umrigar, C.~J.}
\newblock \bibinfo{title}{Heat-bath configuration interaction: An efficient selected configuration interaction algorithm inspired by heat-bath sampling}.
\newblock \emph{\bibinfo{journal}{J. Chem. Theory Comput.}} \textbf{\bibinfo{volume}{12}}, \bibinfo{pages}{3674--3680} (\bibinfo{year}{2016}).

\bibitem{Sharma2017}
\bibinfo{author}{Sharma, S.}, \bibinfo{author}{Holmes, A.~A.}, \bibinfo{author}{Jeanmairet, G.}, \bibinfo{author}{Alavi, A.} \& \bibinfo{author}{Umrigar, C.~J.}
\newblock \bibinfo{title}{Semistochastic heat-bath configuration interaction method: Selected configuration interaction with semistochastic perturbation theory}.
\newblock \emph{\bibinfo{journal}{J. Chem. Theory Comput.}} \textbf{\bibinfo{volume}{13}}, \bibinfo{pages}{1595--1604} (\bibinfo{year}{2017}).

\bibitem{Li2018Dice}
\bibinfo{author}{Li, J.}, \bibinfo{author}{Otten, M.}, \bibinfo{author}{Holmes, A.~A.}, \bibinfo{author}{Sharma, S.} \& \bibinfo{author}{Umrigar, C.~J.}
\newblock \bibinfo{title}{Fast semistochastic heat-bath configuration interaction}.
\newblock \emph{\bibinfo{journal}{J. Chem. Phys.}} \textbf{\bibinfo{volume}{149}}, \bibinfo{pages}{214110} (\bibinfo{year}{2018}).

\bibitem{Schriber2016}
\bibinfo{author}{Schriber, J.~B.} \& \bibinfo{author}{Evangelista, F.~A.}
\newblock \bibinfo{title}{Communication: An adaptive configuration interaction approach for strongly correlated electrons with tunable accuracy}.
\newblock \emph{\bibinfo{journal}{J. Chem. Phys.}} \textbf{\bibinfo{volume}{144}}, \bibinfo{pages}{161106} (\bibinfo{year}{2016}).

\bibitem{Zhang2020iCIPT2}
\bibinfo{author}{Zhang, N.}, \bibinfo{author}{Liu, W.} \& \bibinfo{author}{Hoffmann, M.~R.}
\newblock \bibinfo{title}{Iterative configuration interaction with selection}.
\newblock \emph{\bibinfo{journal}{J. Chem. Theory Comput.}} \textbf{\bibinfo{volume}{16}}, \bibinfo{pages}{2296--2316} (\bibinfo{year}{2020}).

\bibitem{Holmes2017}
\bibinfo{author}{Holmes, A.~A.}, \bibinfo{author}{Umrigar, C.~J.} \& \bibinfo{author}{Sharma, S.}
\newblock \bibinfo{title}{Excited states using semistochastic heat-bath configuration interaction}.
\newblock \emph{\bibinfo{journal}{J. Chem. Phys.}} \textbf{\bibinfo{volume}{147}}, \bibinfo{pages}{164111} (\bibinfo{year}{2017}).

\bibitem{Burton2024}
\bibinfo{author}{Burton, H. G.~A.} \& \bibinfo{author}{Loos, P.-F.}
\newblock \bibinfo{title}{Rationale for the extrapolation procedure in selected configuration interaction}.
\newblock \emph{\bibinfo{journal}{J. Chem. Phys.}} \textbf{\bibinfo{volume}{160}}, \bibinfo{pages}{104102} (\bibinfo{year}{2024}).

\bibitem{Yao2021}
\bibinfo{author}{Yao, Y.} \& \bibinfo{author}{Umrigar, C.~J.}
\newblock \bibinfo{title}{Orbital optimization in selected configuration interaction methods}.
\newblock \emph{\bibinfo{journal}{J. Chem. Theory Comput.}} \textbf{\bibinfo{volume}{17}}, \bibinfo{pages}{4183--4194} (\bibinfo{year}{2021}).

\bibitem{Damour2021}
\bibinfo{author}{Damour, Y.} \emph{et~al.}
\newblock \bibinfo{title}{Accurate full configuration interaction correlation energy estimates for five- and six-membered rings}.
\newblock \emph{\bibinfo{journal}{J. Chem. Phys.}} \textbf{\bibinfo{volume}{155}}, \bibinfo{pages}{134104} (\bibinfo{year}{2021}).

\bibitem{Garniron2019}
\bibinfo{author}{Garniron, Y.} \emph{et~al.}
\newblock \bibinfo{title}{Quantum {P}ackage 2.0: An open-source determinant-driven suite of programs}.
\newblock \emph{\bibinfo{journal}{J. Chem. Theory Comput.}} \textbf{\bibinfo{volume}{15}}, \bibinfo{pages}{3591--3609} (\bibinfo{year}{2019}).

\bibitem{Chilkuri2021}
\bibinfo{author}{Chilkuri, V.~G.}, \bibinfo{author}{Applencourt, T.}, \bibinfo{author}{Gasperich, K.}, \bibinfo{author}{Loos, P.-F.} \& \bibinfo{author}{Scemama, A.}
\newblock \bibinfo{title}{Spin-adapted selected configuration interaction in a determinant basis}.
\newblock \emph{\bibinfo{journal}{Adv. Quantum Chem.}} \textbf{\bibinfo{volume}{83}}, \bibinfo{pages}{65--81} (\bibinfo{year}{2021}).

\bibitem{MejutoZaera2022}
\bibinfo{author}{Mejuto-Zaera, C.} \emph{et~al.}
\newblock \bibinfo{title}{The effect of geometry, spin, and orbital optimization in achieving accurate, correlated results for iron--sulfur cubanes}.
\newblock \emph{\bibinfo{journal}{J. Chem. Theory Comput.}} \textbf{\bibinfo{volume}{18}}, \bibinfo{pages}{687--702} (\bibinfo{year}{2022}).

\bibitem{Li2019}
\bibinfo{author}{Li, Z.}, \bibinfo{author}{Guo, S.}, \bibinfo{author}{Sun, Q.} \& \bibinfo{author}{Chan, G. K.-L.}
\newblock \bibinfo{title}{Electronic landscape of the {P}-cluster of nitrogenase as revealed through many-electron quantum wavefunction simulations}.
\newblock \emph{\bibinfo{journal}{Nat. Chem.}} \textbf{\bibinfo{volume}{11}}, \bibinfo{pages}{1026--1033} (\bibinfo{year}{2019}).

\bibitem{LiManni2021}
\bibinfo{author}{Li~Manni, G.}, \bibinfo{author}{Dobrautz, W.}, \bibinfo{author}{Bogdanov, N.~A.}, \bibinfo{author}{Guther, K.} \& \bibinfo{author}{Alavi, A.}
\newblock \bibinfo{title}{Resolution of low-energy states in spin-exchange transition-metal clusters: case study of singlet states in {[Fe(III)$_4$S$_4$]} cubanes}.
\newblock \emph{\bibinfo{journal}{J. Phys. Chem. A}} \textbf{\bibinfo{volume}{125}}, \bibinfo{pages}{4727--4740} (\bibinfo{year}{2021}).

\bibitem{Kjonstad2026}
\bibinfo{author}{Kj{\o}nstad, E.~F.}, \bibinfo{author}{Zhai, H.}, \bibinfo{author}{Shee, J.}, \bibinfo{author}{Sharma, S.} \& \bibinfo{author}{Chan, G. K.-L.}
\newblock \bibinfo{title}{Can phaseless auxiliary-field quantum {M}onte {C}arlo with broken symmetry trials describe iron--sulfur clusters?}
\newblock \emph{\bibinfo{journal}{J. Chem. Theory Comput.}} \textbf{\bibinfo{volume}{22}}, \bibinfo{pages}{12021--12033} (\bibinfo{year}{2026}).
\newblock \eprint{2605.03270}.

\bibitem{Lowdin1955}
\bibinfo{author}{L{\"o}wdin, P.-O.}
\newblock \bibinfo{title}{Quantum theory of many-particle systems. {III}. {E}xtension of the {H}artree--{F}ock scheme to include degenerate systems and correlation effects}.
\newblock \emph{\bibinfo{journal}{Phys. Rev.}} \textbf{\bibinfo{volume}{97}}, \bibinfo{pages}{1509--1520} (\bibinfo{year}{1955}).

\bibitem{Schlegel1986}
\bibinfo{author}{Schlegel, H.~B.}
\newblock \bibinfo{title}{Potential energy curves using unrestricted {M}{\o}ller--{P}lesset perturbation theory with spin annihilation}.
\newblock \emph{\bibinfo{journal}{J. Chem. Phys.}} \textbf{\bibinfo{volume}{84}}, \bibinfo{pages}{4530--4534} (\bibinfo{year}{1986}).

\bibitem{KnowlesHandy1988}
\bibinfo{author}{Knowles, P.~J.} \& \bibinfo{author}{Handy, N.~C.}
\newblock \bibinfo{title}{Projected unrestricted {M}{\o}ller--{P}lesset second-order energies}.
\newblock \emph{\bibinfo{journal}{J. Chem. Phys.}} \textbf{\bibinfo{volume}{88}}, \bibinfo{pages}{6991--6998} (\bibinfo{year}{1988}).

\bibitem{JimenezHoyos2012}
\bibinfo{author}{Jim{\'e}nez-Hoyos, C.~A.}, \bibinfo{author}{Henderson, T.~M.}, \bibinfo{author}{Tsuchimochi, T.} \& \bibinfo{author}{Scuseria, G.~E.}
\newblock \bibinfo{title}{Projected {H}artree--{F}ock theory}.
\newblock \emph{\bibinfo{journal}{J. Chem. Phys.}} \textbf{\bibinfo{volume}{136}}, \bibinfo{pages}{164109} (\bibinfo{year}{2012}).

\bibitem{Tsuchimochi2019}
\bibinfo{author}{Tsuchimochi, T.} \& \bibinfo{author}{Ten-no, S.~L.}
\newblock \bibinfo{title}{Second-order perturbation theory with spin-symmetry-projected {H}artree--{F}ock}.
\newblock \emph{\bibinfo{journal}{J. Chem. Theory Comput.}} \textbf{\bibinfo{volume}{15}}, \bibinfo{pages}{6688--6702} (\bibinfo{year}{2019}).
\newblock \eprint{1909.00644}.

\bibitem{LiChan2017}
\bibinfo{author}{Li, Z.} \& \bibinfo{author}{Chan, G. K.-L.}
\newblock \bibinfo{title}{Spin-projected matrix product states: Versatile tool for strongly correlated systems}.
\newblock \emph{\bibinfo{journal}{J. Chem. Theory Comput.}} \textbf{\bibinfo{volume}{13}}, \bibinfo{pages}{2681--2695} (\bibinfo{year}{2017}).
\newblock \bibinfo{note}{Active-space integrals: \url{https://github.com/zhendongli2008/Active-space-model-for-Iron-Sulfur-Clusters}}.

\bibitem{Guo2018}
\bibinfo{author}{Guo, S.}, \bibinfo{author}{Li, Z.} \& \bibinfo{author}{Chan, G. K.-L.}
\newblock \bibinfo{title}{A perturbative density matrix renormalization group algorithm for large active spaces}.
\newblock \emph{\bibinfo{journal}{J. Chem. Theory Comput.}} \textbf{\bibinfo{volume}{14}}, \bibinfo{pages}{4063--4071} (\bibinfo{year}{2018}).
\newblock \eprint{1803.07150}.

\bibitem{Davidson1979}
\bibinfo{author}{Davidson, E.~R.}, \bibinfo{author}{Nitzsche, L.~E.} \& \bibinfo{author}{McMurchie, L.~E.}
\newblock \bibinfo{title}{A modified {$H_0$} for {E}pstein--{N}esbet {R}ayleigh--{S}chr{\"o}dinger perturbation theory}.
\newblock \emph{\bibinfo{journal}{Chem. Phys. Lett.}} \textbf{\bibinfo{volume}{62}}, \bibinfo{pages}{467--468} (\bibinfo{year}{1979}).

\bibitem{Barison2026}
\bibinfo{author}{Barison, S.}, \bibinfo{author}{Piccinelli, S.}, \bibinfo{author}{Baiardi, A.}, \bibinfo{author}{Tacchino, F.} \& \bibinfo{author}{Tavernelli, I.}
\newblock \bibinfo{title}{Spin-adapted sample-based quantum diagonalization with randomized time evolution} (\bibinfo{year}{2026}).
\newblock \eprint{2611.18071}.

\bibitem{Agarwal2026}
\bibinfo{author}{Agarwal, K.} \& \bibinfo{author}{Ray, A.}
\newblock \bibinfo{title}{{DF-SQD}: Deterministic fields for sampling-based quantum diagonalization} (\bibinfo{year}{2026}).
\newblock \eprint{2609.01264}.

\bibitem{Shirakawa2027}
\bibinfo{author}{Shirakawa, T.} \emph{et~al.}
\newblock \bibinfo{title}{Closed-loop calculations of electronic structure on a quantum processor and a classical supercomputer at full scale}.
\newblock \emph{\bibinfo{journal}{Future Gener. Comput. Syst.}} \textbf{\bibinfo{volume}{186}}, \bibinfo{pages}{108731} (\bibinfo{year}{2027}).
\newblock \eprint{2511.00224}.

\bibitem{Kumar2026}
\bibinfo{author}{Kumar, K.} \emph{et~al.}
\newblock \bibinfo{title}{Broken-symmetry reference states for sample-based quantum diagonalization with near-{DMRG} accuracy} (\bibinfo{year}{2026}).
\newblock \eprint{2611.04496}.

\bibitem{Yoo2026}
\bibinfo{author}{Yoo, P.} \emph{et~al.}
\newblock \bibinfo{title}{Extending the handover-iterative {VQE} to challenging strongly correlated systems: {N}$_2$ and {Fe-S} cluster} (\bibinfo{year}{2026}).
\newblock \eprint{2601.06935}.

\bibitem{vanRossum2026}
\bibinfo{author}{van Rossum, C.}, \bibinfo{author}{Cohn, J.}, \bibinfo{author}{Shrapnel, S.} \& \bibinfo{author}{Gupta, R.}
\newblock \bibinfo{title}{Improved quantum sampling methods for molecular simulations} (\bibinfo{year}{2026}).
\newblock \eprint{2608.11569}.

\bibitem{Liepuoniute2025}
\bibinfo{author}{Liepuoniute, I.} \emph{et~al.}
\newblock \bibinfo{title}{Quantum-centric computational study of methylene singlet and triplet states}.
\newblock \emph{\bibinfo{journal}{J. Chem. Theory Comput.}} \textbf{\bibinfo{volume}{21}}, \bibinfo{pages}{5062--5070} (\bibinfo{year}{2025}).

\bibitem{ZhangOtten2026COO}
\bibinfo{author}{Zhang, H.} \& \bibinfo{author}{Otten, M.}
\newblock \bibinfo{title}{Absorbing many-body correlations into core-optimized orbitals} (\bibinfo{year}{2026}).
\newblock \eprint{2605.22977}.

\bibitem{Sharma2012}
\bibinfo{author}{Sharma, S.} \& \bibinfo{author}{Chan, G. K.-L.}
\newblock \bibinfo{title}{Spin-adapted density matrix renormalization group algorithms for quantum chemistry}.
\newblock \emph{\bibinfo{journal}{J. Chem. Phys.}} \textbf{\bibinfo{volume}{136}}, \bibinfo{pages}{124121} (\bibinfo{year}{2012}).

\bibitem{Zhai2023block2}
\bibinfo{author}{Zhai, H.} \emph{et~al.}
\newblock \bibinfo{title}{{Block2}: A comprehensive open source framework to develop and apply state-of-the-art {DMRG} algorithms in electronic structure and beyond}.
\newblock \emph{\bibinfo{journal}{J. Chem. Phys.}} \textbf{\bibinfo{volume}{159}}, \bibinfo{pages}{234801} (\bibinfo{year}{2023}).

\bibitem{Kashima2001}
\bibinfo{author}{Kashima, T.} \& \bibinfo{author}{Imada, M.}
\newblock \bibinfo{title}{Path-integral renormalization group method for numerical study on ground states of strongly correlated electronic systems}.
\newblock \emph{\bibinfo{journal}{J. Phys. Soc. Jpn.}} \textbf{\bibinfo{volume}{70}}, \bibinfo{pages}{2287--2299} (\bibinfo{year}{2001}).

\bibitem{Noodleman1981}
\bibinfo{author}{Noodleman, L.}
\newblock \bibinfo{title}{Valence bond description of antiferromagnetic coupling in transition metal dimers}.
\newblock \emph{\bibinfo{journal}{J. Chem. Phys.}} \textbf{\bibinfo{volume}{74}}, \bibinfo{pages}{5737--5743} (\bibinfo{year}{1981}).

\bibitem{Motta2023}
\bibinfo{author}{Motta, M.}, \bibinfo{author}{Sung, K.~J.}, \bibinfo{author}{Whaley, K.~B.}, \bibinfo{author}{Head-Gordon, M.} \& \bibinfo{author}{Shee, J.}
\newblock \bibinfo{title}{Bridging physical intuition and hardware efficiency for correlated electronic states: the local unitary cluster {J}astrow ansatz for electronic structure}.
\newblock \emph{\bibinfo{journal}{Chem. Sci.}} \textbf{\bibinfo{volume}{14}}, \bibinfo{pages}{11213--11227} (\bibinfo{year}{2023}).

\bibitem{Reiher2017}
\bibinfo{author}{Reiher, M.}, \bibinfo{author}{Wiebe, N.}, \bibinfo{author}{Svore, K.~M.}, \bibinfo{author}{Wecker, D.} \& \bibinfo{author}{Troyer, M.}
\newblock \bibinfo{title}{Elucidating reaction mechanisms on quantum computers}.
\newblock \emph{\bibinfo{journal}{Proc. Natl Acad. Sci. USA}} \textbf{\bibinfo{volume}{114}}, \bibinfo{pages}{7555--7560} (\bibinfo{year}{2017}).

\bibitem{Li2019FeMoco}
\bibinfo{author}{Li, Z.}, \bibinfo{author}{Li, J.}, \bibinfo{author}{Dattani, N.~S.}, \bibinfo{author}{Umrigar, C.~J.} \& \bibinfo{author}{Chan, G. K.-L.}
\newblock \bibinfo{title}{The electronic complexity of the ground-state of the {FeMo} cofactor of nitrogenase as relevant to quantum simulations}.
\newblock \emph{\bibinfo{journal}{J. Chem. Phys.}} \textbf{\bibinfo{volume}{150}}, \bibinfo{pages}{024302} (\bibinfo{year}{2019}).

\bibitem{Chan2004}
\bibinfo{author}{Chan, G. K.-L.}, \bibinfo{author}{K{\'a}llay, M.} \& \bibinfo{author}{Gauss, J.}
\newblock \bibinfo{title}{State-of-the-art density matrix renormalization group and coupled cluster theory studies of the nitrogen binding curve}.
\newblock \emph{\bibinfo{journal}{J. Chem. Phys.}} \textbf{\bibinfo{volume}{121}}, \bibinfo{pages}{6110--6116} (\bibinfo{year}{2004}).

\bibitem{Li2020Cr2}
\bibinfo{author}{Li, J.} \emph{et~al.}
\newblock \bibinfo{title}{Accurate many-body electronic structure near the basis set limit: Application to the chromium dimer}.
\newblock \emph{\bibinfo{journal}{Phys. Rev. Res.}} \textbf{\bibinfo{volume}{2}}, \bibinfo{pages}{012015} (\bibinfo{year}{2020}).
\newblock \eprint{1909.12319}.

\bibitem{Tubman2020}
\bibinfo{author}{Tubman, N.~M.} \emph{et~al.}
\newblock \bibinfo{title}{Modern approaches to exact diagonalization and selected configuration interaction with the adaptive sampling {CI} method}.
\newblock \emph{\bibinfo{journal}{J. Chem. Theory Comput.}} \textbf{\bibinfo{volume}{16}}, \bibinfo{pages}{2139--2159} (\bibinfo{year}{2020}).

\bibitem{Booth2014}
\bibinfo{author}{Booth, G.~H.}, \bibinfo{author}{Smart, S.~D.} \& \bibinfo{author}{Alavi, A.}
\newblock \bibinfo{title}{Linear-scaling and parallelisable algorithms for stochastic quantum chemistry}.
\newblock \emph{\bibinfo{journal}{Mol. Phys.}} \textbf{\bibinfo{volume}{112}}, \bibinfo{pages}{1855--1869} (\bibinfo{year}{2014}).
\newblock \eprint{1305.6981}.

\bibitem{Sayfutyarova2017}
\bibinfo{author}{Sayfutyarova, E.~R.}, \bibinfo{author}{Sun, Q.}, \bibinfo{author}{Chan, G. K.-L.} \& \bibinfo{author}{Knizia, G.}
\newblock \bibinfo{title}{Automated construction of molecular active spaces from atomic valence orbitals}.
\newblock \emph{\bibinfo{journal}{J. Chem. Theory Comput.}} \textbf{\bibinfo{volume}{13}}, \bibinfo{pages}{4063--4078} (\bibinfo{year}{2017}).

\bibitem{Hachmann2007}
\bibinfo{author}{Hachmann, J.}, \bibinfo{author}{Dorando, J.~J.}, \bibinfo{author}{Avil{\'e}s, M.} \& \bibinfo{author}{Chan, G. K.-L.}
\newblock \bibinfo{title}{The radical character of the acenes: A density matrix renormalization group study}.
\newblock \emph{\bibinfo{journal}{J. Chem. Phys.}} \textbf{\bibinfo{volume}{127}}, \bibinfo{pages}{134309} (\bibinfo{year}{2007}).

\bibitem{Legeza2025OO}
\bibinfo{author}{Legeza, {\"O}.} \emph{et~al.}
\newblock \bibinfo{title}{Orbital optimization of large active spaces via {AI}-accelerators}.
\newblock \emph{\bibinfo{journal}{J. Chem. Theory Comput.}} \textbf{\bibinfo{volume}{21}}, \bibinfo{pages}{6545--6558} (\bibinfo{year}{2025}).

\bibitem{Santona2026VIME}
\bibinfo{author}{Santona, F.} \emph{et~al.}
\newblock \bibinfo{title}{Hardware-efficient ground-state preparation using variational imaginary-time {M}ajorana evolution} (\bibinfo{year}{2026}).
\newblock \eprint{2610.01954}.

\bibitem{Nakagawa2026QSCIDMRG}
\bibinfo{author}{Nakagawa, Y.~O.}, \bibinfo{author}{Nishio, S.} \& \bibinfo{author}{Mizukami, W.}
\newblock \bibinfo{title}{{QSCI}-seeded {DMRG}: Initializing density matrix renormalization group calculations with quantum-selected configuration interaction wave functions} (\bibinfo{year}{2026}).
\newblock \eprint{2612.03802}.

\bibitem{PipekMezey1989}
\bibinfo{author}{Pipek, J.} \& \bibinfo{author}{Mezey, P.~G.}
\newblock \bibinfo{title}{A fast intrinsic localization procedure applicable for ab initio and semiempirical linear combination of atomic orbital wave functions}.
\newblock \emph{\bibinfo{journal}{J. Chem. Phys.}} \textbf{\bibinfo{volume}{90}}, \bibinfo{pages}{4916--4926} (\bibinfo{year}{1989}).

\bibitem{Pulay1988}
\bibinfo{author}{Pulay, P.} \& \bibinfo{author}{Hamilton, T.~P.}
\newblock \bibinfo{title}{{UHF} natural orbitals for defining and starting {MC-SCF} calculations}.
\newblock \emph{\bibinfo{journal}{J. Chem. Phys.}} \textbf{\bibinfo{volume}{88}}, \bibinfo{pages}{4926--4933} (\bibinfo{year}{1988}).

\bibitem{Edmiston1963}
\bibinfo{author}{Edmiston, C.} \& \bibinfo{author}{Ruedenberg, K.}
\newblock \bibinfo{title}{Localized atomic and molecular orbitals}.
\newblock \emph{\bibinfo{journal}{Rev. Mod. Phys.}} \textbf{\bibinfo{volume}{35}}, \bibinfo{pages}{457--464} (\bibinfo{year}{1963}).

\bibitem{pyscf}
\bibinfo{author}{Sun, Q.} \emph{et~al.}
\newblock \bibinfo{title}{Recent developments in the {PySCF} program package}.
\newblock \emph{\bibinfo{journal}{J. Chem. Phys.}} \textbf{\bibinfo{volume}{153}}, \bibinfo{pages}{024109} (\bibinfo{year}{2020}).

\bibitem{ffsim}
\bibinfo{author}{Sung, K.~J.} \emph{et~al.}
\newblock \bibinfo{title}{ffsim: faster simulation of fermionic quantum circuits}.
\newblock \emph{\bibinfo{journal}{Quantum}} \textbf{\bibinfo{volume}{10}}, \bibinfo{pages}{2287} (\bibinfo{year}{2026}).

\bibitem{Campbell2019}
\bibinfo{author}{Campbell, E.}
\newblock \bibinfo{title}{Random compiler for fast {H}amiltonian simulation}.
\newblock \emph{\bibinfo{journal}{Phys. Rev. Lett.}} \textbf{\bibinfo{volume}{123}}, \bibinfo{pages}{070503} (\bibinfo{year}{2019}).

\bibitem{qiskit}
\bibinfo{author}{Javadi-Abhari, A.} \emph{et~al.}
\newblock \bibinfo{title}{Quantum computing with {Q}iskit} (\bibinfo{year}{2024}).
\newblock \eprint{2405.08810}.

\bibitem{qiskitaddonsqd}
\bibinfo{title}{Qiskit addon: Sample-based quantum diagonalization}.
\newblock \bibinfo{howpublished}{\url{https://github.com/Qiskit/qiskit-addon-sqd}} (\bibinfo{year}{2026}).
\newblock \bibinfo{note}{Version 0.13.1}.

\bibitem{Dice}
\bibinfo{title}{Dice}.
\newblock \bibinfo{howpublished}{\url{https://github.com/sanshar/Dice}}.
\newblock \bibinfo{note}{GitHub repository sanshar/Dice (SHCI and other methods); accessed 4 Dec 2026}.

\bibitem{Stathopoulos2010}
\bibinfo{author}{Stathopoulos, A.} \& \bibinfo{author}{McCombs, J.~R.}
\newblock \bibinfo{title}{{PRIMME}: {PReconditioned Iterative MultiMethod Eigensolver}---methods and software description}.
\newblock \emph{\bibinfo{journal}{ACM Trans. Math. Softw.}} \textbf{\bibinfo{volume}{37}}, \bibinfo{pages}{21:1--21:30} (\bibinfo{year}{2010}).

\bibitem{fulqrum}
\bibinfo{author}{Nation, P.~D.}, \bibinfo{author}{Saki, A.~A.} \& \bibinfo{author}{Kang, H.}
\newblock \bibinfo{title}{Fulqrum: a generalized framework for quantum subspace diagonalization} (\bibinfo{year}{2026}).
\newblock \bibinfo{note}{Software: \url{https://github.com/Qiskit/qiskit-fulqrum}, version 1.0.0}, \eprint{2603.18731}.

\bibitem{Manne1966}
\bibinfo{author}{Manne, R.}
\newblock \bibinfo{title}{Table of {S}anibel (spin projection) coefficients}.
\newblock \emph{\bibinfo{journal}{Theor. Chim. Acta}} \textbf{\bibinfo{volume}{6}}, \bibinfo{pages}{116--121} (\bibinfo{year}{1966}).

\end{thebibliography}
\end{document}


\maketitle

\noindent The tables and the figure below support the results of the main text, and the notes that follow describe the implementation and further tests. Energies are given in \Eh{} and errors in m$E_\mathrm h$. As in the main text, an error is the difference between one of our energies and the reference energy of the system (Methods). One node-hour is one hour on one node with 48 cores and eight V100-32GB GPUs. All PrOSCI results were computed with the released code (Code availability) in one software environment on nodes of the same type. Dice and TrimCI were run as described in Supplementary Note~8, and block2 as described in Methods. The data behind every figure and table are available in the data deposit (Data availability).

\tableofcontents

\clearpage
\begin{figure}[t]
\centering
\includegraphics[width=89mm]{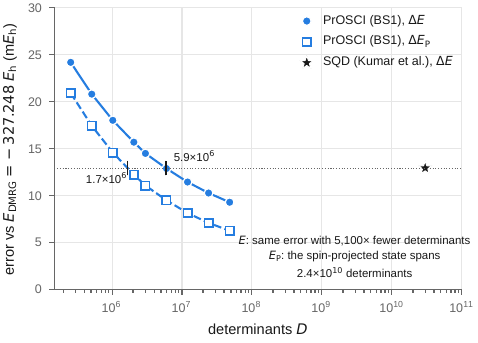}
\caption{\textbf{\FeS{4}{4} against a $3\times10^{10}$-determinant SQD calculation.} Errors $\Delta E$ (filled circles) and $\Delta\EP$ (open squares) of the variational and spin-projected energies of the PrOSCI BS1 series against $E_\mathrm{DMRG}=-327.248$\Eh, as a function of $D$ (full CI space, orbitals optimized at $D=3\times10^6$, screening threshold $\epsilon=10^{-7}$\Eh). Star: $\Delta E$ of SQD with $3\times10^{10}$ determinants on the same Hamiltonian\cite{Kumar2026}. The dotted line marks this SQD error. Ticks mark the $D$ at which $\EP$ and $E$ of the BS1 series reach the SQD energy. $E$ is the energy of the variational state of $D$ determinants. $\EP$ is the energy of the spin-projected state, which spans every determinant of the spatial configurations of the selected determinants. This spin-projected state has $1.6\times10^{10}$ determinants at $D=10^6$, about $2.4\times10^{10}$ where $\EP$ reaches the SQD energy, and $3.4\times10^{11}$ at $D=4.8\times10^7$ (7,000--19,000$\times$ $D$ over the series).}
\label{fig:s1}\phantomsection\addcontentsline{toc}{section}{Supplementary Figure}
\end{figure}
\clearpage

\begin{table}[p]
\captionsetup{font=footnotesize}\renewcommand{\arraystretch}{0.79}
\caption{\textbf{Calculations at equal $D$, with cost.} Each method is run in its own code (stand-alone) and combined with PrOSCI. Errors are against the reference energy named in each block heading. $\Delta E$ and $\Delta\EP$: errors of the variational energy $E$ and of the spin-projected energy $\EP$. Node-h: wall time of the whole calculation up to its final estimate, taken from the job logs. This wall time covers orbital optimization, the extrapolation series, spin projection and corrections, and for Dice all thresholds $\epsilon_1$. Processor time on the quantum computer is not included. TrimCI ran on all 48 cores. Corrected: error of the spin-projected energy plus its second-order correction, $\EP+\EtwoP$, or $^a$~of the variational energy plus its Epstein--Nesbet correction, $E+E^{(2)}$, for stand-alone Dice and TrimCI. Final: error of the calculation's own final estimate. For PrOSCI and for the same calculation without orbital optimization, this estimate is the extrapolated $\EP$ from the three-point fit, with the convergence test. For Dice, it is the linear extrapolation of $E+E^{(2)}$ against $E^{(2)}$ over the last three thresholds $\epsilon_1$. For TrimCI, it is $E+E^{(2)}$. A dash (--) in the Final column marks a calculation that stops at the equal-$D$ state, or a calculation without orbital optimization whose series does not meet the convergence test at the largest $D$ (\FeS{4}{4} and heptacene). $^b$~Not converged: the convergence test is not met at the largest $D$. This is $4D$ for PrOSCI with Dice selection on Cr$_2$, $4\times10^6$ on heptacene (Methods) and $4.8\times10^7$ on \FeS{4}{4}, the largest $D$ whose Hamiltonian fits in the memory of the eight GPUs. Dice, stand-alone in PrOSCI orbitals: Dice's own sequence of thresholds $\epsilon_1$ in the final orbitals of PrOSCI with Dice selection, listed at the threshold nearest the equal $D$. Its node-hours include the orbital optimization that produced these orbitals. On \FeS{2}{2}, its extrapolated $E+E^{(2)}$ over all five points has error $+0.541$, so the three-point and five-point fits disagree. $^c$~Started from the localized orbitals of the published TrimCI runs\cite{ZhangOtten2026COO} instead of the common starting orbitals. Rows on measured strings: product-space SQD on the $\lfloor\sqrt{D}\rfloor$ most frequent recovered strings per spin of the round-1 LUCJ counts from \texttt{ibm\_phoenix}, and PrOSCI on the strings of all measurement rounds, as in Table~2 of the main text (Supplementary Table~10). Its node-hours are the sum over the rounds. For product-space SQD, the $D$ column gives the number of determinants of the product that share the spatial symmetry of the starting determinant (one quarter to one eighth of the product on N$_2$ and Cr$_2$). The Dice extrapolation of $E+E^{(2)}$ on \FeS{4}{4} (error $-13.1$) uses a curved series. At $D=9.7\times10^6$ (1.61 node-h for that run, 2.82 node-h for the four runs of the threshold sequence), the errors of the Dice energies $E$ and $E+E^{(2)}$ are 30.63 and 21.60\mEh.}
\label{tab:s1}\phantomsection\addcontentsline{toc}{section}{Supplementary Tables}
\centering\scriptsize
\begin{tabular}{lrrrrrr}
\toprule
Calculation & Node-h & $D$ & $\Delta E$ & $\Delta\EP$ & Corrected & Final \\
\midrule
\tabinput{si_tables/s1_pipelines_a.tex}
\bottomrule
\end{tabular}
\end{table}

\begin{table}[p]
\ContinuedFloat
\captionsetup{font=footnotesize}\renewcommand{\arraystretch}{0.79}
\caption[]{\textbf{Calculations at equal $D$, with cost (continued).}}
\centering\scriptsize
\begin{tabular}{lrrrrrr}
\toprule
Calculation & Node-h & $D$ & $\Delta E$ & $\Delta\EP$ & Corrected & Final \\
\midrule
\tabinput{si_tables/s1_pipelines_b.tex}
\bottomrule
\end{tabular}
\end{table}

\begin{table}[t]
\caption{\textbf{Effect of orbital optimization at equal $D$.} Selection in the full CI space in the starting orbitals without orbital optimization (baseline) is compared with PrOSCI. $\Delta E$ and $\Delta\EP$: errors of the variational and spin-projected energies against the reference energy of each system (Methods). Both calculations are followed by spin projection, the second-order correction $\EtwoP$ to the spin-projected energy, the series and the convergence test. Extrap.: error in $\EP$ extrapolated linearly in $|\EtwoP|$ over the last three states (three-point fit). $^b$~not converged: convergence test not met at the largest $D$ ($4.8\times10^7$, the largest $D$ whose Hamiltonian fits in GPU memory). The value listed is the three-point fit at this $D$. The \FeS{4}{4} baseline series is not converged either, and its linear fits give extrapolated errors from $-2.7$ to $-21.7$\mEh{} up to $D=4.8\times10^7$. No single value is therefore listed for it.}
\label{tab:s2}
\centering\small
\begin{tabular}{lr rrr rrr}
\toprule
 & & \multicolumn{3}{c}{No orbital optimization (baseline)} & \multicolumn{3}{c}{PrOSCI} \\
\cmidrule(lr){3-5}\cmidrule(lr){6-8}
System & $D$ & $\Delta E$ & $\Delta\EP$ & Extrap. & $\Delta E$ & $\Delta\EP$ & Extrap. \\
\midrule
\tabinput{si_tables/s2_ablation.tex}
\bottomrule
\end{tabular}
\end{table}

\begin{table}[t]
\caption{\textbf{Measured against classically simulated strings} (round~1 on \texttt{ibm\_phoenix}, same configuration recovery and PrOSCI calculation, equal $D$). Selected state + matched bit flips: strings sampled with probability $|c|^2$ ($c$: determinant coefficient) from a state selected in the full CI space in the starting orbitals ($1.1\times10^6$ determinants for \FeS{2}{2}, $10^5$ for \FeS{4}{4}). Each orbital is then flipped at the rate that reproduces its measured occupation, and as many shots are drawn as were measured. The two entries (draws 1 / 2) are two independent random draws. Uncorrelated bits: each orbital occupied independently with probability equal to its measured occupation. Last row: PrOSCI in the full CI space from the same starting determinant. All entries are errors of the final optimized state against $E_\mathrm{FCI}$ (\FeS{2}{2}) and $E_\mathrm{DMRG}$ (\FeS{4}{4}): $\Delta E$ of the variational energy, $\Delta\EP$ of the spin-projected energy and Corrected of $\EP+\EtwoP$.}
\label{tab:s3}
\centering\scriptsize\setlength{\tabcolsep}{2pt}
\resizebox{\textwidth}{!}{\begin{tabular}{ll rrr rrr}
\toprule
 & & \multicolumn{3}{c}{\FeS{2}{2}, $D=1.1\times10^6$} & \multicolumn{3}{c}{\FeS{4}{4}, $D=3\times10^6$} \\
\cmidrule(lr){3-5}\cmidrule(lr){6-8}
Circuit & Strings & $\Delta E$ & $\Delta\EP$ & Corrected & $\Delta E$ & $\Delta\EP$ & Corrected \\
\midrule
\tabinput{si_tables/s3_synthetic.tex}
\bottomrule
\end{tabular}}
\end{table}

\begin{table}[t]
\caption{\textbf{Extrapolation windows chosen without using $E_\mathrm{FCI}$ or published energies.} Error (m$E_\mathrm h$) of the extrapolated $\EP$ for linear fits in $|\EtwoP|$ over the first three, first four, last three and all states of a series. The parentheses after each row label give the range of $D$ and the number of states (points) in the series. (a) \FeS{2}{2} series ($\epsilon=0$) with the spin-projected correction, against $E_\mathrm{FCI}$. The series in the full CI space use orbital optimization at $D$ (as in the measurement rounds), orbital optimization first at $D/4$ and then at $D$ (as in PrOSCI), or no orbital optimization. The remaining series is PrOSCI with Dice selection. (b) The same fits with the external-only correction $|E^{(2)}_\mathrm{P,ext}|$ in place of $|\EtwoP|$. (c) PrOSCI series on systems with exact or published references, against the energy named in parentheses. For Cr$_2$, the published estimates lie between $E_\mathrm{SHCI}$ and 0.27\mEh{} below it (spread 0.27). The \FeS{4}{4} rows (no exact reference, $\epsilon=10^{-7}$\Eh) are listed for completeness. The \FeS{2}{2} triplet ($S=1$) is compared with the singlet FCI energy, so its expected error is the DMRG triplet--singlet gap, $1.367\pm0.002$\mEh. $^b$~Not converged: the convergence test is not met at the largest $D$.}
\label{tab:s4}
\centering\scriptsize\setlength{\tabcolsep}{3pt}
\begin{tabular}{lrrrr}
\toprule
\tabinput{si_tables/s4_windows.tex}
\bottomrule
\end{tabular}
\end{table}

\begin{table}[t]
\caption{\textbf{Competing extrapolations of the same series.} Errors (m$E_\mathrm h$) of the extrapolated energies against the same energies as in Supplementary Table~\ref{tab:s4}c. Linear forms use the last three states: $\EP$ against $|\EtwoP|$ (this work), $\EP$ against the external-only correction $|E^{(2)}_\mathrm{P,ext}|$, $E$ against $|E^{(2)}|$, renormalized PT2 (rPT2)\cite{Garniron2019} for $E$ and for $\EP$, and $\EP$ against $\sigma_\mathrm P^2$\cite{Kashima2001}. Renormalized PT2 uses $E+ZE^{(2)}$, with $Z=1/(1+n_1)$ and $n_1$ the squared norm of the first-order wavefunction, and the spin-projected analogue of $E+ZE^{(2)}$ for $\EP$. Non-linear forms use all states: $E_\infty+a\exp(-b\ln^2D)$\cite{Kumar2026} and $E_\infty+aD^{-\alpha}$, both for $\EP$, with fit parameters $E_\infty$, $a$, $b$ and $\alpha$. Expected values are 0, except for the \FeS{2}{2} triplet ($+1.367$) and \FeS{4}{4} (the DMRG estimates for each spin-coupling pattern, Supplementary Note~10). The \FeS{2}{2} row in the full CI space is the series with orbital optimization at $D$ of Supplementary Table~\ref{tab:s4}a ($D=6.4\times10^4$ to $1.1\times10^6$, $\epsilon=0$). The other rows are the series of Supplementary Table~\ref{tab:s4}c.}
\label{tab:s5}
\centering\scriptsize\setlength{\tabcolsep}{2.5pt}
\begin{tabular}{lrrrrrrrr}
\toprule
Series & $\EP$ vs $\EtwoP$ & $\EP$ vs $E^{(2)}_\mathrm{P,ext}$ & $E$ vs $E^{(2)}$ & rPT2 $E$ & rPT2 $\EP$ & $\EP$ vs $\sigma^2_\mathrm P$ & $\exp(-b\ln^2D)$ & $D^{-\alpha}$ \\
\midrule
\tabinput{si_tables/s5_forms.tex}
\bottomrule
\end{tabular}
\end{table}

\begin{table}[p]
\caption{\textbf{Sensitivity to settings.} Each row gives the setting, the alternative tested, the system on which it was tested and, under Change, the named quantity for the setting and for the alternative, or its difference or spread (energies in m$E_\mathrm h$). $\Delta E$ and $\Delta\EP$: errors of the variational and spin-projected energies against the reference energy of the system (Methods). The row ``Recovery seed'' is not a setting: the random seed of configuration recovery measures run-to-run variation. Two settings are excluded from the bounds that follow: the screening threshold on \FeS{4}{4} and the largest $D$ of the \FeS{4}{4} series. The spin-coupling patterns of \FeS{4}{4} are compared in Supplementary Table~\ref{tab:s11}, and measured with simulated strings in Supplementary Table~\ref{tab:s3}. Replacing any other setting by an alternative changes the variational energies by at most 0.14\mEh, the spin-projected energies by at most 0.11\mEh{} and the extrapolated energies by at most 0.12\mEh.}
\label{tab:s6}
\centering\footnotesize
\begin{tabular}{p{3.6cm}p{3.3cm}p{3.0cm}p{5.6cm}}
\toprule
Setting & Alternative & System & Change \\
\midrule
Orbital optimization: first at $D/4$, then at $D$ & all macroiterations at $D$ (as in the measurement rounds) & \FeS{4}{4} BS1 start, $D=3\times10^6$ & $\Delta E$ 14.475 ($D/4$, then $D$) against 14.614 (at $D$), $\Delta\EP$ 11.053 against 11.161; wall 303 against 466~s \\
Kept state: macroiteration with lowest $E$ & last macroiteration & \FeS{2}{2}, PrOSCI with Dice selection & $\Delta E$ 1.625 (best) $\to$ 1.679 (last) \\
Fit window & first 3 / first 4 / last 3 / all & \FeS{2}{2}, N$_2$, Cr$_2$ & spread $\le$0.04 for PrOSCI (\FeS{2}{2}, N$_2$), 0.060 for \FeS{2}{2} without orbital optimization, 0.11 for PrOSCI on Cr$_2$ \\
Convergence test: slopes 5\%, three- vs five-point fit 0.2, change of the three-point fit $\le0.05$ per doubling & without criterion (iii) & Cr$_2$ & stop at $6\times10^6$ (extrapolation error $-0.123$) $\to$ $3\times10^6$ ($-0.081$) \\
Screening $\epsilon=10^{-7}$\Eh & $5\times10^{-8}$; $\epsilon\to0$ (geometric, three values) & Cr$_2$; \FeS{4}{4} BS1/2/3, $4.8\times10^7$ & $+0.005$; $-0.18$ to $-0.20$ ($5\times10^{-8}$), $-0.23$ to $-0.27$ ($\epsilon\to0$, $\pm0.1$) \\
Recovery seed & two other seeds & \FeS{2}{2}, \FeS{4}{4} LUCJ round 1 & spread in $\Delta E$ / $\Delta\EP$ / corrected over three seeds: 0.149 / 0.021 / 0.006 (\FeS{2}{2}), 0.060 / 0.058 / 0.029 (\FeS{4}{4}) \\
Largest $D$ ($4.8\times10^7$, GPU memory) & $9.6\times10^7$ (Hamiltonian in host memory) & \FeS{4}{4} BS2 & three-point fit $+2.85\to+2.95$; five-point fit $+2.76\to+2.85$ \\
\bottomrule
\end{tabular}
\end{table}

\begin{table}[t]
\caption{\textbf{Sign of the denominators and screening.} (a) Largest denominator $\delta_{\max}=\max_{K:N_K>0}(\EP-E_{S,K})$ (\Eh), over all states of each series. All values in (a) are negative, so $\EtwoP=0$ only at an eigenstate for every state of these series (property (ii) of Methods). (b) Screening of the external residual: error in the extrapolated energy, against the reference energy of the system (Methods), from a three-point fit at $\epsilon=10^{-7}$\Eh, its change when $\epsilon$ is halved for the last three states, and the error at $\epsilon\to0$ obtained from three values of $\epsilon$, the smallest applied to the two smaller states only (geometric convergence, $\pm0.1$\mEh, Methods). \FeS{2}{2} and N$_2$ are computed without screening ($\epsilon=0$). (c) Single determinants in a (6e,6o) model solved by full diagonalization: $\EtwoP$ against the Epstein--Nesbet correction $E^{(2)}$ of the determinant, both checked by direct evaluation (Supplementary Note~7).}
\label{tab:s7}
\centering\scriptsize\setlength{\tabcolsep}{2pt}
\resizebox{\textwidth}{!}{\begin{tabular}{lrrrr}
\toprule
\tabinput{si_tables/s7_margins.tex}
\midrule
\multicolumn{5}{l}{(c) single determinants, (6e,6o)} \\
State & $w$ & $\EtwoP$ (m$E_\mathrm h$) & $E^{(2)}$ (m$E_\mathrm h$) & $\delta_{\max}$ (\Eh) \\
\midrule
closed shell & 1 & $-2167.24$ & $-3547.26$ & $-0.601$ \\
two open shells & 0.5 & $-1502.21$ & $-4.6\times10^{16}$ (zero denominator) & $+0.601$ \\
\bottomrule
\end{tabular}}
\end{table}

\begin{table}[t]
\caption{\textbf{Independent check on N$_2$/6-31G} (16 orbitals, 10 electrons, full CI space of $1.9\times10^7$ determinants). The states are selected with the PrOSCI code, starting from the RHF determinant. Our GPU values are compared with a full-space PySCF evaluation that applies $\hat P_0$ to the full CI vector and shares no code with ours. The largest relative difference between the two, over $w$, $\EP$, $\sigma_\mathrm P^2$, $\EtwoP$, the external part $E^{(2)}_\mathrm{P,ext}$, the Epstein--Nesbet correction $E^{(2)}$ and $\delta_{\max}$ for all four states, is $3\times10^{-13}$, set by the printed precision.}
\label{tab:s8}
\centering\small
\begin{tabular}{rrrrrrrr}
\toprule
$R$ (bohr) & $D$ & $1-w$ & $\sigma^2_\mathrm P$ ($E_\mathrm h^2$) & $\EtwoP$ (m$E_\mathrm h$) & $E^{(2)}_\mathrm{P,ext}$ (m$E_\mathrm h$) & $E^{(2)}$ (m$E_\mathrm h$) & $\delta_{\max}$ (\Eh) \\
\midrule
\tabinput{si_tables/s8_n2check.tex}
\bottomrule
\end{tabular}
\end{table}

\begin{table}[t]
\caption{\textbf{Reproductions of published stand-alone results} with our installations and settings. TrimCI (upper block): total energies, in \Eh, for the \FeS{4}{4} Hamiltonian of Ref.~\cite{Zhang2026TrimCI} (byte-identical FCIDUMP), with no orbital optimization and the best of 100 core searches. The column Ours gives one value for each of three seeds. Dice (lower block): stand-alone SHCI calculations. Errors, in m$E_\mathrm h$, of the energies extrapolated from the last three / all points against the published SHCI (Cr$_2$) or full CI (N$_2$) energy.}
\label{tab:s9}
\centering\small
\begin{tabular}{llll}
\toprule
Code, case & Quantity & Ours (three seeds) & Published \\
\midrule
TrimCI, 1,006 determinants & $E$ & $-326.8165$ / $-326.8006$ / $-326.8238$ & $-326.8099$ \\
TrimCI, 13,625 determinants & $E$ & $-326.9302$ / $-326.9397$ / $-326.8939$ & $-326.9127$ \\
\midrule
Code, case & Quantity & Ours (last 3 / all) & Reference \\
\midrule
Dice, Cr$_2$ (24e,30o) & extrapolated $E$ & $-0.030$ / $+0.001$ & SHCI\cite{Li2020Cr2} \\
Dice, N$_2$ 2.118 bohr & extrapolated $E$ & $+0.005$ / $-0.001$ & FCI\cite{Chan2004} \\
Dice, N$_2$ 4.2 bohr & extrapolated $E$ & $-0.049$ / $-0.029$ & FCI\cite{Chan2004} \\
\bottomrule
\end{tabular}
\end{table}

\begin{table}[p]
\caption{\textbf{Measurement rounds} (LUCJ and SqDRIFT on \texttt{ibm\_phoenix}), computed with PrOSCI on the measured counts of each round, in the orbital basis in which the round was measured. $\Delta E$, $\Delta(E+E^{(2)})$, $\Delta\EP$ and $\Delta(\EP+\EtwoP)$: errors of the variational energy, of the variational energy plus its Epstein--Nesbet correction, of the spin-projected energy and of the spin-projected energy plus its second-order correction, against the reference energy named in each block heading. They refer to the final state of the round, after configuration recovery and orbital optimization (screening threshold $\epsilon=0$ for \FeS{2}{2} and N$_2$, $10^{-7}$\Eh{} for the other systems). $f$: share of the PT2 correction carried by determinants built from the sampled strings. Macro.: macroiterations of orbital optimization. Wall: wall time of the whole round on one node. QPU: processor time reported by IBM Quantum up to the end of the round. Each LUCJ round measures one \FeS{2}{2} circuit with $10^6$ shots, or six \FeS{4}{4} circuits with $5\times10^6$ shots in total. For the other systems, each LUCJ round measures one circuit with $10^6$ shots (N$_2$, coronene) or $5\times10^6$ shots (Cr$_2$, heptacene), and further rounds are measured only if $f<0.95$ (at most three rounds). Orbital optimization in a measurement round stops after at most 10 macroiterations. The first heptacene LUCJ round and the second heptacene SqDRIFT round reached this limit and were continued until the criterion was met. Their macroiteration counts and wall times include the continuation. SqDRIFT rows: three rounds on every Hamiltonian, because $f$ stayed below 0.95 after the second round. Circuits, shots and starting determinants as in Methods. Last row of each block: PrOSCI in the full CI space with the same number of rounds as the LUCJ rows, from the LUCJ starting determinant (each round restarts orbital optimization in the previous round's orbitals).}
\label{tab:s10}
\centering\scriptsize\setlength{\tabcolsep}{4pt}
\begin{tabular}{lrrrrrrrrl}
\toprule
 & round & $\Delta E$ & $\Delta(E+E^{(2)})$ & $\Delta\EP$ & $\Delta(\EP+\EtwoP)$ & $f$ & macro. & wall (s) & QPU \\
\midrule
\tabinput{si_tables/s10_hw_a.tex}
\bottomrule
\end{tabular}
\end{table}

\begin{table}[p]
\ContinuedFloat
\caption[]{\textbf{Measurement rounds (continued).}}
\centering\scriptsize\setlength{\tabcolsep}{4pt}
\begin{tabular}{lrrrrrrrrl}
\toprule
 & round & $\Delta E$ & $\Delta(E+E^{(2)})$ & $\Delta\EP$ & $\Delta(\EP+\EtwoP)$ & $f$ & macro. & wall (s) & QPU \\
\midrule
\tabinput{si_tables/s10_hw_b.tex}
\bottomrule
\end{tabular}

\vspace{2mm}
\raggedright\footnotesize For a series of PrOSCI states on the same measured strings (five states of one selection run up to $D$), the spin-projected energy extrapolated to $\EtwoP=0$ has an error of +0.009\mEh{} against $E_\mathrm{FCI}$ for \FeS{2}{2} and +3.03\mEh{} against $E_\mathrm{DMRG}$ for \FeS{4}{4}. PrOSCI in the full CI space over the same range of $D$, from the same starting determinant, gives extrapolated energies with errors of +0.009\mEh{} (\FeS{2}{2}) and +3.11\mEh{} (\FeS{4}{4}).
\end{table}

\begin{table}[p]
\caption{\textbf{\FeS{4}{4} series in $D$ for the three spin-coupling patterns} (BS1, BS2 and BS3, Methods). Each series is run in the full CI space with screening threshold $\epsilon=10^{-7}$\Eh{} and fixed orbitals from the orbital optimization of its pattern, first at $D/4$ and then at $D=3\times10^6$. All errors are against $E_\mathrm{DMRG}=-327.248$\Eh. $\Delta E$ and $\Delta\EP$: errors of the variational and spin-projected energies (m$E_\mathrm h$). $|\EtwoP|$: magnitude of the second-order correction to the spin-projected energy (m$E_\mathrm h$). 3-point / 5-point: error in the extrapolated energy obtained from the last three and the last five points of the series up to that $D$, respectively. Both columns start at the first $D$ at which the convergence test is evaluated. No series meets criterion (iii) of the convergence test (Methods) at the largest $D$. Every three-point extrapolated error rises with $D$, so these extrapolated energies are not converged. The BS2 point at $D=9.6\times10^7$ held the Hamiltonian in host memory.}
\label{tab:s11}
\centering\small
\begin{tabular}{lrrrrl}
\toprule
Pattern & $D$ & $\Delta E$ & $\Delta\EP$ & $|\EtwoP|$ & 3-point / 5-point \\
\midrule
\tabinput{si_tables/s11_families.tex}
\bottomrule
\end{tabular}
\end{table}

\begin{table}[p]
\caption{\textbf{Cost to reach a fixed error threshold} (node-hours on one node with 48 cores and eight V100 GPUs, see Fig.~4). Errors are against the energy named in each block heading ($E_\mathrm{FCI}$, $E_\mathrm{SHCI}$ or $E_\mathrm{DMRG}$). Each entry is the cost of the smallest point of a calculation from which every larger point stays within the error threshold. $\le$: the smallest point tried already lies within the threshold, so the cost is an upper bound. n.r.: not reached at the sizes tried. The number in parentheses is then the smallest absolute error reached (m$E_\mathrm h$). --: no extrapolated energy reported. $E$: variational energy. Corrected: $\EP+\EtwoP$ for the PrOSCI rows and for TrimCI's state after spin projection and the spin-projected correction, and $E+E^{(2)}$ for the stand-alone rows. Extrapolated: for PrOSCI, a three-point fit of the series, whose cost is that of the orbital optimization plus the series. For Dice, an extrapolation from three consecutive selection thresholds $\epsilon_1$, whose cost is the sum of the costs at the three thresholds. The error threshold is 1.6\mEh{} for \FeS{2}{2}, N$_2$ and Cr$_2$. For \FeS{4}{4}, where no calculation reaches 1.6\mEh, the thresholds are 15\mEh{} ($E$) and 10\mEh{} (corrected and extrapolated). The cost comparison ran on two nodes of the same type (Methods). Stand-alone TrimCI on \FeS{2}{2} at $D=1.1\times10^{6}$ ran again for this comparison. TrimCI's multithreaded selection does not repeat exactly, so the error of its variational energy is 1.220\mEh{} in this run and 1.207\mEh{} in the run of Supplementary Table~\ref{tab:s1}. The \FeS{2}{2} rows that start from TrimCI's state at this $D$ use the run of Supplementary Table~\ref{tab:s1}.}
\label{tab:s12}
\centering\small
\begin{tabular}{lrrr}
\toprule
Calculation & $E$ & Corrected & Extrapolated \\
\midrule
\tabinput{si_tables/s12_scan_reach.tex}
\bottomrule
\end{tabular}
\end{table}

\clearpage
\snote{1: GPU implementation and validation}
The PrOSCI code runs one MPI rank on each of the eight V100 GPUs (32~GB) of a node. The released code is an optimized form of a reference implementation whose components were validated one by one on \FeS{2}{2} and \FeS{4}{4} cases, as described below. For every calculation of this paper that both versions can run with the same orbital-optimization settings, the optimized code reproduces the energies of the reference implementation to within 0.004\mEh{} at up to 9$\times$ lower wall time. These calculations are the series and orbital optimizations of \FeS{2}{2} $S=0$ and $S=1$, N$_2$, Cr$_2$, \FeS{4}{4} and TrimCI strings. The tests released with the code pass: comparison with dense linear algebra for general $S$ and $M_S$, single determinants, and comparison with stored results for small model states. The worked example released with the code (one sampling round on the measured \FeS{2}{2} bitstrings and its series, at $D=10^5$) reproduces its stored output.

\textit{Configuration recovery.} The implementation is a GPU port of the procedure in qiskit-addon-sqd\cite{qiskitaddonsqd}. For each distinct bitstring whose spin-up or spin-down string has the wrong electron number, orbitals of that string are switched on or off one at a time. The probabilities of these switches are set by the orbital occupations of the previous solution. The orbital weights computed by the port agree with those of qiskit-addon-sqd to $4\times10^{-16}$. For each of three test bitstrings, $10^6$ recoveries on the GPUs reproduce the exactly enumerated distribution of recovered strings, with no weight outside the support of the exact distribution. The total variation distances, 0.0003--0.0020, lie below the bound $\frac12\sqrt{m/n}=0.003$--0.008 on their expected value for $n=10^6$ samples over $m=28$--280 outcomes. A timing test uses $2\times10^7$ \FeS{4}{4} bitstrings, four times the number in a round of the present runs. Of these, $1.9\times10^7$ have the wrong electron number. One iteration of configuration recovery takes 0.5~s on the GPUs against about 950~s for qiskit-addon-sqd on 48 CPU processes.

\textit{Hamiltonian and eigensolver.} The Hamiltonian in the selected space is the distributed operator of Fulqrum\cite{fulqrum}. Its lowest eigenpair is computed with PRIMME\cite{Stathopoulos2010}, with the previous eigenvector as the initial guess. The lists of connected strings are generated and merged on the GPUs, and the result is bitwise identical to that of Fulqrum's CPU implementation. Within one orbital basis the operator is built once and extended as the space grows. The Hamiltonian needs about 14~GiB per rank at $D=4.8\times10^7$ and 28--30~GiB at $D=9.6\times10^7$. Together with the vectors of the selection and the eigensolver, the latter exceeds the memory of a GPU, so at $D=9.6\times10^7$ the Hamiltonian is held in host memory.

\textit{Selection.} Each rank computes, from its share of the current vector, the contributions $H_{ab}c_b$ to the residuals $r_a$ of determinants $a$ in $\Su\times\Sd$ outside the selected space. Contributions below the screening threshold (Methods) are skipped. The contributions to each $r_a$ are summed on the rank that owns determinant $a$. The Epstein--Nesbet contributions $e_a=r_a^2/(E-H_{aa})$ are then compared across ranks by a bisection on a common threshold. The GPU residual finds the same candidate sets as Fulqrum's CPU residual: $7.3\times10^4$ candidates for a \FeS{2}{2} space of 5,000 determinants and $9.1\times10^6$ for a \FeS{4}{4} space of $2\times10^5$ determinants. The residuals agree to $2\times10^{-18}$\Eh{} and the diagonal elements to $5\times10^{-12}$\Eh.

\textit{Density matrices and orbital gradient.} The one- and two-body reduced density matrices are computed on the GPUs. At every orbital-optimization step, the energy evaluated from these density matrices is checked against the eigenvalue with a tolerance of $10^{-6}$\Eh{}. For a \FeS{4}{4} space of $2.7\times10^6$ determinants the difference is $6\times10^{-14}$\Eh. The analytic orbital gradient, which uses the derivative of the matrix exponential, agrees with finite differences to within a relative deviation of $3\times10^{-7}$.

\textit{Spin projection.} The following checks validate the evaluator of the spin-projected energy. (i) For five \FeS{2}{2} states with $10^4$ to $8\times10^6$ determinants, the evaluator reproduces to $10^{-7}$\Eh{} the spin-projected energies obtained by applying $\hat P_0=\prod_{S'=1}^{5}[\hat S^2-S'(S'+1)]/[-S'(S'+1)]$ in the full CI space ($2.4\times10^8$ determinants) with PySCF\cite{pyscf}. (ii) The GPU and CPU implementations of the evaluator agree to $6\times10^{-14}$\Eh{} for a \FeS{2}{2} state of $2\times10^5$ determinants and to $3\times10^{-12}$\Eh{} for a \FeS{4}{4} state of $2.7\times10^6$ determinants ($1.9\times10^6$ configurations, up to 18 open shells). (iii) Replacing $(\hat P_0\psi)_a$ by $c_a$ in the evaluator reproduces the variational energy to $10^{-13}$\Eh.

\textit{Spin-projected second-order correction.} The internal components of $\tilde\sigma$, on determinants $b$ of the selected space $\mathcal V$, are $(H_{\mathcal V}\mathbf c)_b-\EP c_b$. The external components, on determinants outside $\mathcal V$, come from the residual kernel of the selection, evaluated over the full CI space rather than over $\Su\times\Sd$ only. $N_K$ is a sum over pairs of determinants of $K$ with Sanibel coefficients. At $9.6\times10^7$ determinants the external sum has $1.9\times10^{10}$ contributions, and spin projection together with the spin-projected correction takes 145~s.

The implementation was validated as follows. For the (6e,6o) model, with $(S,M_S)=(0,0)$, $(1,0)$, $(1,1)$ and $(2,1)$, the quantities $\EtwoP$, $\sigma^2_\mathrm P$, the external part, $w$ and $\EP$ are reproduced to $10^{-11}$\mEh. For exact eigenstates, $\EtwoP=0$ holds to $4\times10^{-16}$\Eh. The relation $E_{S,K}=\mathrm{Tr}(\hat P\hat\Pi_K\hat H)/\mathrm{Tr}(\hat P\hat\Pi_K)$ holds to $7\times10^{-15}$\Eh. A comparison with the full $2.4\times10^8$-determinant \FeS{2}{2} vector at $D=6.9\times10^4$ and $1.1\times10^6$ ($\epsilon=0$) gives differences $\le1.1\times10^{-16}$\,$E_\mathrm h^2$ in $\sigma^2_\mathrm P$ and $\le2.4\times10^{-14}$\mEh{} in the corrections. Finally, Supplementary Table~\ref{tab:s8} gives an independent N$_2$ check.

\snote{2: LUCJ circuits on \texttt{ibm\_phoenix}}
\textit{LUCJ.} For each broken-symmetry UHF determinant, a one-layer LUCJ circuit is built from its unrestricted CCSD amplitudes with ffsim\cite{ffsim}. The opposite-spin Jastrow matrix is added to the same-spin matrix of each spin, so no gates connect the spin-up and spin-down registers. \FeS{4}{4} has six such circuits, which act on nine occupied and nine virtual orbitals per spin chosen by a singular-value decomposition of the amplitudes. In a noiseless simulation with $5\times10^6$ shots, the six circuits together sample 45,670 spin-up and 32,063 spin-down strings, against 38,458 and 26,348 for the circuit of the determinant with the largest weight alone.

Compiled for \texttt{ibm\_phoenix} (square lattice), the six \FeS{4}{4} circuits have 2,872--2,897 controlled-Z gates at two-qubit depth 104--108 and an estimated success probability per shot of 0.55--0.57\% (from the reported gate and readout errors). The \FeS{2}{2} circuit has 1,092 controlled-Z gates at two-qubit depth 80 and an estimated success probability per shot of 20\%. The remaining Hamiltonians use one circuit each: N$_2$ at 2.118~bohr (1,594 controlled-Z gates), N$_2$ at 4.2~bohr (1,716), coronene (1,772), Cr$_2$ (2,614) and heptacene (2,716). These circuits have two-qubit depths of 98--118 and, in the same order, estimated success probabilities per shot of 6.5, 4.9, 5.1, 1.2 and 0.15\% in the first round.

\textit{Execution.} For \FeS{2}{2}, an exact simulation of the transpiled hardware circuit reproduces the noiseless string distribution of each register to a total variation distance of $3.5\times10^{-12}$. All jobs used the SamplerV2 primitive with XX dynamical decoupling and measurement twirling (repetition delay 1~$\mu$s). On \FeS{2}{2}, 28 and 36\% of the measured spin-up and spin-down strings, respectively, have the correct electron number. On \FeS{4}{4}, these shares are 6.1 and 11.1\%. After configuration recovery, the \FeS{2}{2} strings cover 98 and 96\% of all 15,504 spin strings, whereas the strings of one \FeS{4}{4} round cover 2.1 and 1.9\% of all $9.4\times10^7$ spin strings. In the first \FeS{4}{4} round, configuration recovery supplies 89 and 80\% of the distinct spin-up and spin-down strings, respectively.

\snote{3: Sampled strings after orbital rotation}
Orbital optimization reuses strings sampled in one orbital basis (the measured basis) as occupation strings of rotated orbitals. Two quantities, recorded for every round, show how useful the sampled strings remain after the rotation. The first is the share $f$ of the PT2 correction carried by determinants built from the sampled strings (Supplementary Table~\ref{tab:s10}). The second is the weight that the 20 leading determinants of the final state keep on their occupation strings in the measured basis. In the first round on \FeS{4}{4} the orbitals rotate far, and the 20 leading determinants keep only 3.9\% of their weight on their occupation strings in the measured basis. Yet determinants built from the sampled strings still carry 82\% of the PT2 correction. The second round is measured in the orbitals of the first round and raises $f$ to 0.95. The 20 leading determinants of its final state keep 99.9\% of their weight on their occupation strings in the measured basis. No further round is measured once $f\ge0.95$. On \FeS{2}{2} the recovered strings cover almost all spin strings, and $f=0.98$ after one round.

\snote{4: Series from a single selection run}
The extrapolation of $\EP$ uses a series of states of increasing $D$. Selection doubles $D$ at every iteration, except that the last iteration stops at the target $D$. The states at successive doublings of one run are therefore nested and form such a series without additional selection runs. Separate runs to different target $D$ are not combined in one series. Round-off in sums evaluated in parallel can change which determinants are selected near the threshold, so the states of separate runs need not be nested. The doubling is repeated until the series passes the convergence test. Each calculation to a larger target $D$ continues from the saved state of the previous one rather than starting a new selection run.

\snote{5: Sanibel coefficients for any \texorpdfstring{$S$ and $M_S$}{S and MS}}
For a spatial configuration with $n$ open shells, write $n_\uparrow=n/2+M_S$ and $n_\downarrow=n/2-M_S$, and let $|\sigma_0\rangle$ place spin up on the first $n_\uparrow$ open shells (group $a$) and spin down on the remaining $n_\downarrow$ (group $b$). Let $|\sigma_k\rangle$ be a determinant obtained from $|\sigma_0\rangle$ by flipping $k$ of the up spins (group $a$) down and $k$ of the down spins (group $b$) up. Because $\hat P_S$ commutes with permutations within each group, $|\sigma_k\rangle$ can be replaced in $\langle\sigma_k|\hat P_S|\sigma_0\rangle$ by its symmetrized form $|s_a,s_a-k\rangle|s_b,-s_b+k\rangle/\sqrt{\binom{n_\uparrow}{k}\binom{n_\downarrow}{k}}$. Here $s_a=n_\uparrow/2$ and $s_b=n_\downarrow/2$, and $|s,m\rangle$ are the totally symmetric spin states of each group. Within the space of fixed group spins $s_a$ and $s_b$, $\hat P_S=\sum_M|S\,M\rangle\langle S\,M|$ in the basis of states $|S\,M\rangle$ coupled from $s_a$ and $s_b$, so the Sanibel coefficients are
\begin{equation}
\langle\sigma_k|\hat P_S|\sigma_0\rangle=\frac{\langle s_a,s_a-k;\,s_b,k-s_b|S\,M_S\rangle\,
\langle s_a,s_a;\,s_b,-s_b|S\,M_S\rangle}{\sqrt{\binom{n_\uparrow}{k}\binom{n_\downarrow}{k}}},
\end{equation}
with the Clebsch--Gordan coefficients evaluated by the Racah formula in exact rational arithmetic (the prefactor alone overflows double precision near $n=64$). For $S=M_S=0$, with $m=n/2$, this coefficient reduces to the classic result\cite{Manne1966} $(-1)^k/[(m+1)\binom{m}{k}]$. All matrix elements $\langle b|\hat P_S|b'\rangle$ between determinants $|b\rangle$ and $|b'\rangle$ of one configuration follow from these coefficients by the fermionic sign of the open-shell ordering. These coefficients agree with explicit $\hat S^2$ projection to $2.5\times10^{-14}$ for $n\le14$.

\snote{6: Variation after projection}
Projection after variation (PAV), used throughout this work, projects the selected state. Variation after projection (VAP) instead minimizes $\EP$ over the coefficients in the same determinant space. The comparison uses the \FeS{2}{2} states selected in the full CI space (orbital optimization at $D$) at $D=5.1\times10^5$ and $1.1\times10^6$ ($\epsilon=0$). Relative to PAV, VAP lowers $\EP$ by 0.150 and 0.128\mEh{} at these two sizes, respectively, in 15 Hamiltonian applications (6 and 15\,s on eight GPUs). Under VAP the residual of $\Phi$ on the determinants of the space vanishes to the eigensolver tolerance. The part of $\EtwoP$ from the selected configurations therefore shrinks from $-0.132$ and $-0.104$\mEh{} with PAV to $-0.025$ and $-0.015$\mEh{} with VAP. What remains comes from determinants of these configurations that lie outside the space. The error of the corrected energy $\EP+\EtwoP$ against $E_\mathrm{FCI}$ is 0.074 and 0.057\mEh{} with PAV and 0.018 and 0.009\mEh{} with VAP. At fixed $D$, VAP thus brings the corrected energy four to six times closer to $E_\mathrm{FCI}$. Two-point extrapolations of $\EP$ in $|\EtwoP|$, however, give extrapolated energies with errors of $+0.013$ (PAV) and $-0.002$\mEh{} (VAP) against $E_\mathrm{FCI}$, so PAV and VAP reach the same limit to within 0.016\mEh. PrOSCI keeps PAV, which needs no spin-projected eigensolver. VAP was tested only on \FeS{2}{2}, where the errors in the corrected energies with PAV and with VAP are already far below chemical accuracy (1.6\mEh).

\snote{7: Spin-projected correction for single determinants}
This note compares the spin-projected correction $\EtwoP$ with the determinant-based Epstein--Nesbet correction for single determinants in a (6e,6o) model solved by full diagonalization (Supplementary Table~\ref{tab:s7}c). For a closed-shell determinant, $\tilde\sigma$ vanishes on the determinant itself and $\EP=E_{S,K}$ for its configuration, so the term of this configuration in $\EtwoP$ is 0/0 and is set to zero. This follows a general convention: terms with $N_K=0$ contribute nothing, and a nonzero $N_K$ over a zero denominator is reported as a divergence. For this determinant, $\EtwoP$ differs from the determinant-based Epstein--Nesbet correction because of the configuration-averaged denominators of $\EtwoP$. For a determinant with two open shells ($w=0.5$), the determinant-based correction diverges because the spin-flip partner, which lies in the same configuration, has a zero denominator. The spin-projected correction, in contrast, remains finite, because the spin-flip partner is part of $\Phi$, not of the correction. Here $\delta_{\max}$ is positive, so property (ii) of Methods is not guaranteed for such a state. For every state of the series in Supplementary Table~\ref{tab:s7}a and of the series on measured strings, however, $\delta_{\max}$ is negative. For both determinants, the results agree with direct evaluation to within a relative deviation of $1.2\times10^{-14}$.

\snote{8: Settings of the external codes and their use in PrOSCI}
\textit{Selection criterion within PrOSCI (Dice).} In each orbital basis, Dice reruns its own selection from the same starting determinant. Our eigensolver re-solves the leading $D$ determinants of this selection (the resulting energy reproduces the Dice energy to $10^{-10}$\Eh), and the orbital-optimization step then proceeds as it does with the selection of PrOSCI. For Dice on \FeS{4}{4}, the variational iterations were limited to 14 per orbital basis.

\textit{Final strings (TrimCI).} The spin-up strings of TrimCI's final state become $\Su$ and its spin-down strings become $\Sd$, and PrOSCI runs on them as on sampled strings. TrimCI's own state is also spin-projected, and the spin-projected correction is evaluated for it (``TrimCI state + spin projection + correction'' in the figures).

\textit{Dice} (stand-alone). Dice runs in the starting orbitals. Its heat-bath selection uses a sequence of thresholds $\epsilon_1$ from $10^{-4}$\Eh{} to $10^{-5}$\Eh{} for \FeS{2}{2} and N$_2$ (five points), to $2\times10^{-5}$\Eh{} for Cr$_2$, \FeS{4}{4} and coronene (four points) and to $3\times10^{-5}$\Eh{} for heptacene (three points). For the cost comparison, the sequences for N$_2$ and Cr$_2$ start at $2\times10^{-3}$\Eh. The variational convergence threshold is $10^{-8}$\Eh, so that the variational iterations reach the final $\epsilon_1$. A looser threshold stops the variational iterations before the final $\epsilon_1$ is reached. The PT2 correction is semistochastic, with the PT2 threshold $\epsilon_2=10^{-8}$\Eh{} and a target error of $10^{-5}$\Eh{} ($5\times10^{-5}$\Eh{} for Cr$_2$, \FeS{4}{4}, coronene and heptacene). The corrected energy $E+E^{(2)}$ is extrapolated linearly against $E^{(2)}$, once over the last three points and once over all points. Dice runs on 48 MPI ranks.

\textit{TrimCI} (stand-alone). We run TrimCI version 0.2.0 from the same starting orbitals, with its default settings. These settings comprise core-optimized orbitals\cite{ZhangOtten2026COO} (ten cycles, each with 64 random starts that grow and trim a 100-determinant core followed by an orbital optimization of that core, then further orbital rotations while the space grows) and TrimCI's own PT2. TrimCI runs on all 48 cores: its multi-start phase runs as eight worker processes of six OpenMP threads each, and its expansion phases run with 48 threads.

\textit{Product-space SQD}. Configuration recovery is applied as for PrOSCI on sampled strings, followed by diagonalization in the product of the leading $\lfloor\sqrt D\rfloor$ strings per spin, without selection or orbital optimization.

\textit{No orbital optimization}. This variant uses all strings in the starting orbitals, followed by spin projection, the spin-projected correction, and the same series and convergence test as PrOSCI.

\snote{9: DMRG singlet--triplet gap of \FeS{2}{2}}
We computed the singlet ($S=0$) and triplet ($S=1$) energies of \FeS{2}{2} with SU(2) DMRG (block2\cite{Zhai2023block2}) at bond dimensions 500, 1,000, 1,500 and 2,000. At bond dimension 2,000, the DMRG singlet energy lies $+0.0008$\mEh{} relative to the singlet FCI energy $E_\mathrm{FCI}$ (discarded weight $1.8\times10^{-7}$, extrapolated $-0.0016$\mEh), and the DMRG triplet energy lies $+1.369$\mEh{} relative to $E_\mathrm{FCI}$ (discarded weight $4.3\times10^{-7}$, extrapolated $+1.362$\mEh). We calibrated the triplet energy in two ways, with the DMRG singlet error per discarded weight or with the singlet's extrapolation overshoot scaled by the ratio of discarded weights. The two calibrations put the DMRG-based estimate of the triplet energy at $+1.366$ and $+1.367$\mEh{} relative to $E_\mathrm{FCI}$. We take the gap as $1.367\pm0.002$\mEh, with the spread of the two calibrations, rounded up, as the uncertainty.

For comparison, we ran PrOSCI (orbital optimization first at $2.75\times10^5$ and then at $1.1\times10^6$ determinants, full CI space, $\epsilon=0$, triplet selected in $M_S=1$ with 16 spin-up and 14 spin-down electrons, $1.88\times10^8$ determinants). The triplet run in $M_S=1$ used the general-$S$ denominator and Sanibel coefficients of Methods and Supplementary Note~5. With the three-point fit, the extrapolated energies relative to $E_\mathrm{FCI}$ are $-0.004$\mEh{} for the singlet and $+1.359$\mEh{} for the triplet, a gap of 1.363\mEh{} (five-point fit: 1.359\mEh).

\snote{10: \FeS{4}{4} spin-coupling patterns}
The \FeS{4}{4} ground state is a spin-coupled combination of broken-symmetry structures that differ in which iron pairs couple ferromagnetically\cite{Noodleman1981}. We ran PrOSCI from each of three such spin-coupling patterns, BS1, BS2 and BS3 (labeled as in Ref.~\cite{Zhai2026}), in which the iron pairs (1,2), (1,3) and (1,4), respectively, couple ferromagnetically. Each run has its own orbital optimization (first at $D/4$, then at $D$) and a series to $4.8\times10^7$ determinants, extended to $9.6\times10^7$ for BS2 (Supplementary Table~\ref{tab:s11}). After orbital optimization, at $3\times10^6$ determinants, the errors of the spin-projected energy against $E_\mathrm{DMRG}=-327.248$\Eh{} are 11.05 (BS1), 10.67 (BS2) and 13.96\mEh{} (BS3). With the external residual screened at $\epsilon=10^{-7}$\Eh, the extrapolated energies at this size lie at $+3.64$, $+2.85$ and $+4.11$\mEh{} relative to $-327.248$\Eh. Without screening ($\epsilon\to0$) the extrapolated energies lie 0.23--0.27 ($\pm0.1$)\mEh{} lower (Supplementary Table~\ref{tab:s7}b), at $+3.39$, $+2.62$ and $+3.84$\mEh. The main-text tables list the screened values.

The extrapolated energies still rise by about 0.1\mEh{} per doubling of $D$ (BS2: $+2.95$ at $9.6\times10^7$ before the $\epsilon\to0$ correction). The series have therefore not yet reached the regime in which a linear extrapolation in the correction is reliable. The convergence test alone does not detect that the series are still outside this regime. At $3\times10^6$ determinants the BS1 and BS2 series met all three of its criteria (three-point extrapolations $+3.13$ and $+2.35$\mEh, changing by 0.039 and 0.029\mEh{} per doubling, respectively). Their three-point extrapolations nevertheless rose by 0.5\mEh{} from there up to $4.8\times10^7$ determinants (BS2: 0.6\mEh{} at $9.6\times10^7$). On \FeS{4}{4} we therefore continued every series to the largest $D$ that fits on one node and report all values as not converged.

PrOSCI started from an equal-weight combination of a BS2 and a BS3 determinant ends on BS3 at every $D$ (error in the extrapolated energy $+4.111$\mEh{} at $4.8\times10^7$, as for BS3 alone), because the Hamiltonian does not couple the two starting determinants and the first diagonalization picks one pattern. To test whether a selected space can combine patterns, we took the final orbitals of the BS2 optimization and those of the BS3 optimization, selected in each orbital set $3\times10^6$ determinants of the other pattern, and diagonalized the union of the two selected spaces. In both orbital sets the two spaces share no determinant, and the ground state in the union of $6\times10^6$ determinants has the energy of the better space alone. In the BS2 orbitals, the error of the variational energy is 14.218\mEh{} both for the union and for BS2 alone, and in the BS3 orbitals it is 18.825\mEh{} both for the union and for BS3 alone. The Hamiltonian couples no determinant of one space to any determinant of the other. The patterns differ in the spin orientation of whole iron sites, that is in many orbitals at once, whereas the Hamiltonian connects only determinants that differ by at most a double excitation. With the same number of determinants, $6\times10^6$, the BS2 series alone reaches errors of 12.53\mEh{} in the variational energy and 9.03\mEh{} in the spin-projected energy, so determinants of a second pattern do not lower the energy. A space that mixes the patterns would need the intermediate determinants that connect them, and none of the selections here reaches these determinants.

We also started each pattern from the UHF solution that Ref.~\cite{Zhai2026} identifies as the best correlated reference for that pattern (labeled BS1-4, BS2-8 and BS3-0 there) instead of from our own starts. After orbital optimization, at $3\times10^6$ determinants, the errors of the spin-projected energy are 10.93 (BS1), 12.40 (BS2) and 13.98\mEh{} (BS3), against 11.05, 10.67 and 13.96\mEh{}, respectively, from our starts. Compared with our starts, their choice is slightly better for BS1, clearly worse for BS2 and equivalent for BS3, and it does not lower the error of the best pattern (BS2).

In Ref.~\cite{Zhai2026}, the extrapolated DMRG energies for the three patterns lie $+1.3$ to $+3.7$ (BS1), $-0.8$ to $+2.5$ (BS2) and $-2.0$ to $-0.5$\mEh{} (BS3) relative to $-327.248$\Eh, depending on the DMRG variant (spin-adapted DMRG with and without entanglement-minimized orbitals, and unrestricted DMRG). In the spin-adapted DMRG of that work, the BS2 and BS3 starts converge to the same state, which mixes the two patterns, so the spin-adapted BS2 and BS3 values describe one state. The composite estimates of the same work from unrestricted coupled cluster and unrestricted DMRG, $+1.8$ (BS1), $+2.2$ (BS2) and $-1.4$\mEh{} (BS3), lie inside these ranges. The lowest variational DMRG energies of that work, obtained with entanglement-minimized orbitals at bond dimension 20,000, lie $+3.27$ (BS1), $+1.15$ (BS2) and $+0.96$\mEh{} (BS3) above $-327.248$\Eh. Without screening, our BS1 extrapolated energy ($+3.39$\mEh) lies inside the BS1 range, our BS2 extrapolated energy ($+2.62$\mEh) lies 0.2\mEh{} above the upper end of its range, and our BS3 extrapolated energy ($+3.84$\mEh) lies 4.4\mEh{} above the upper end of its range. All three of our extrapolated energies lie at least 1.6\mEh{} above the lowest variational DMRG energy, which bounds the exact energy from above, so they are not estimates of the exact energy.

Our BS2 series lies below our BS1 series, in the same order as the spin-adapted DMRG of Ref.~\cite{Zhai2026}, in which the state shared by BS2 and BS3 lies below the BS1 state. Our BS3 series stays in the BS3 pattern of its starting determinant, which has no separate spin-adapted counterpart in that work. The broken-symmetry estimates of that work (unrestricted coupled cluster and unrestricted DMRG), in which BS3 is lowest, describe broken-symmetry states rather than spin-adapted ones. Of our three series, the BS3 series is the most curved. Up to $3\times10^6$ determinants its local slope falls from 3.5 to 2.9 and the extrapolated energies of its fits through the last three and the last five points differ by 1.35\mEh. The convergence test flags this series. The DMRG reference itself is uncertain by about $\pm2$\mEh{} and depends on the pattern, so we call no \FeS{4}{4} value converged. The differences between our extrapolated energies and the per-pattern DMRG estimates remain unexplained.

The SQD study of Ref.~\cite{Kumar2026} builds on broken-symmetry references and extrapolates to $+3.5$\mEh{} relative to $-327.248$\Eh. This value is close to our BS1 extrapolated energy ($+3.4$\mEh{} without screening) and, like our extrapolated energies, lies above the lowest variational DMRG energy. The \texttt{ibm\_torino} strings of Ref.~\cite{RobledoMoreno2025}, by contrast, come from circuits built on a restricted reference. The product-space SQD energy reported in that work lies 603.2\mEh{} above $-327.248$\Eh{} at $10^8$ determinants. PrOSCI on the same strings at $3\times10^6$ determinants gives errors of 354.8\mEh{} in the variational energy, 536.9\mEh{} in the spin-projected energy and 335.4\mEh{} in the corrected energy $\EP+\EtwoP$. The selected state has singlet weight $w=0.02$, and the energy of its singlet part lies above the variational energy: these strings do not lead to the broken-symmetry patterns that dominate the ground state. Nor did selection connect different spin-coupling patterns in our calculations (see the union of selected spaces above).

\bibliographystyle{naturemag}
\bibliography{refs}